\documentclass[aps,pra,twocolumn,superscriptaddress,floatfix,
nofootinbib,showpacs,longbibliography]{revtex4-2} 
\usepackage[utf8]{inputenc}  
\usepackage[T1]{fontenc}     
\usepackage[british]{babel}  
\usepackage[sc,osf]{mathpazo}
\usepackage[scaled=0.86]{berasans}  
\usepackage{graphicx}
\usepackage[babel]{microtype}  
\usepackage{amsmath,amssymb,amsthm,bm,amsfonts,mathrsfs,bbm} 

\usepackage{xspace}  
\usepackage{pgf,tikz}
\usepackage{xcolor}
\usepackage{multirow}
\usepackage{array}
\usepackage{bigstrut}
\usepackage{braket}
\usepackage{color}
\usepackage{natbib}
\usepackage{multirow}
\usepackage{mathtools}
\usepackage{float}
\usepackage{xcolor,colortbl}
\usepackage{physics}
\usepackage{amsmath}
\usepackage{color}
\usepackage[justification=justified, format=plain]{subcaption}
\usepackage[justification=raggedright]{caption}
\usepackage{silence}
\usepackage[colorlinks=true, citecolor=blue, urlcolor=blue]{hyperref}

\newcommand{\be}{\begin{equation}}
\newcommand{\ee}{\end{equation}}
\newcommand{\ba}{\begin{eqnarray}}
\newcommand{\ea}{\end{eqnarray}}
\newcommand{\proj}[1]{\ket{#1}\bra{#1}}

\newtheorem{theorem}{Theorem}

\newtheorem{definition}{Definition}
\newtheorem{proposition}{Proposition}

\def\>{\rangle}
\def\<{\langle}

\newtheorem{cor}{Corollary}

\begin{document}
	
\title{
Towards bosonic encrypted quantum cloning: recovery and concealment under physical imperfections}

\author{Neha Bag}
\email{nbag0604@gmail.com}
\affiliation{Department of Mathematics, Presidency University,
Kolkata 700073, India}

\author{Pritam Roy}
\email{roy.pritamphy@gmail.com}
\affiliation{S. N. Bose National Centre for Basic Sciences,
Kolkata 700106, India}

\author{Bivas Mallick}
\email{bivasqic@gmail.com}
\affiliation{Sejong University, 209 Neungdong-ro Gwangjin-gu, Seoul 05006, Republic of Korea}

\author{Avishek Adhikari}
\email{avishek.adh@gmail.com}
\affiliation{Department of Mathematics, Presidency University,
Kolkata 700073, India}

\begin{abstract}

 Encrypted quantum cloning enables the distribution of quantum information among multiple receivers, allowing recovery at any selected location using a common consumable quantum key while concealing the information from individual signals. Physical imperfections, however, can affect recovery and concealment differently. Here, we develop an implementation-independent framework for approximate encrypted quantum cloning and derive exact Choi-based characterizations of worst-case recovery fidelity and diamond-norm concealment error, accounting for leakage outside the logical code space. We establish a universal square-root bound relating intrinsic concealment error to recovery infidelity, together with a recovery-based lower bound on coherent information. To investigate optical implementations, we then develop two optical realizations using finite-energy Gottesman–Kitaev–Preskill (GKP) states for an arbitrary number of receivers. While the direct realization requires non-Gaussian gates, the measurement-based construction enables deterministic execution using Gaussian operations, homodyne measurements and classical feedforward, given preprepared non-Gaussian resources. Under ideal resource preparation and private measurement records, the latter achieves perfect individual-signal concealment at finite energy and asymptotically perfect lossless recovery. Furthermore, our analysis of optical attenuation identifies a
transmission regime in which the measurement-based GKP realization achieves higher recovery
fidelity than a dual-rail benchmark. Our results establish operational guarantees for approximate encrypted quantum cloning and provide a route towards its realization in continuous-variable optical systems.

\end{abstract}

\maketitle

\section{Introduction}
\label{sec:introduction}

The impossibility of perfectly cloning an unknown quantum state
is a fundamental distinction between classical and quantum
information~\cite{WoottersZurek1982,Dieks1982}, motivating
extensive investigations into approximate quantum
cloning~\cite{BuzekHillery1996,GisinMassar1997,Werner1998,Scarani2005}
and its continuous-variable
realizations~\cite{CerfIpeRottenberg2000,AndersenJosseLeuchs2005}.
Related studies have established fundamental limitations on
quantum broadcasting~\cite{Barnum1996,BarnumEtAl2007,LemmWilde2017}
and the broadcasting of genuine multipartite entanglement in
quantum networks~\cite{RoyMunroGupta2026}.
Encrypted quantum cloning provides an alternative means of
distributing quantum information without violating the
no-cloning theorem~\cite{YamaguchiKempf}. An unknown quantum
state is encoded into multiple individually concealed signals,
allowing exact recovery at any selected signal location using
a common consumable quantum key. The signals thus provide
alternative recovery pathways rather than independently
accessible copies. Its recent experimental demonstration on
superconducting hardware~\cite{YamaguchiEtAl2026} motivates
its investigation as a primitive for distributed quantum
information processing~\cite{Kimble2008,Wehner2018}.

Recent studies have extended encrypted quantum cloning to
higher-dimensional systems~\cite{Ceara2026}, established its
connections with quantum secret sharing~\cite{LimLo2026},
and characterized the associated access
structures~\cite{GianiniAccess2026} and multipartite entangled
resources~\cite{RoyGuptaBeyondMaximal}. The information
accessible to unauthorized subsets has been investigated
in Refs.~\cite{GianiniLeak2026,GianiniFull2026,Bai2026},
while applications of encrypted redundancy to quantum
diagnostics~\cite{GianiniDiagnosis2026} and
metrology~\cite{Kandirmaz2026} have also been explored.
The practical utility of encrypted quantum cloning, however,
depends on the extent to which its recovery and concealment
guarantees survive physical imperfections.
\begin{figure*}[t]
\centering
\includegraphics[width=0.75\textwidth]{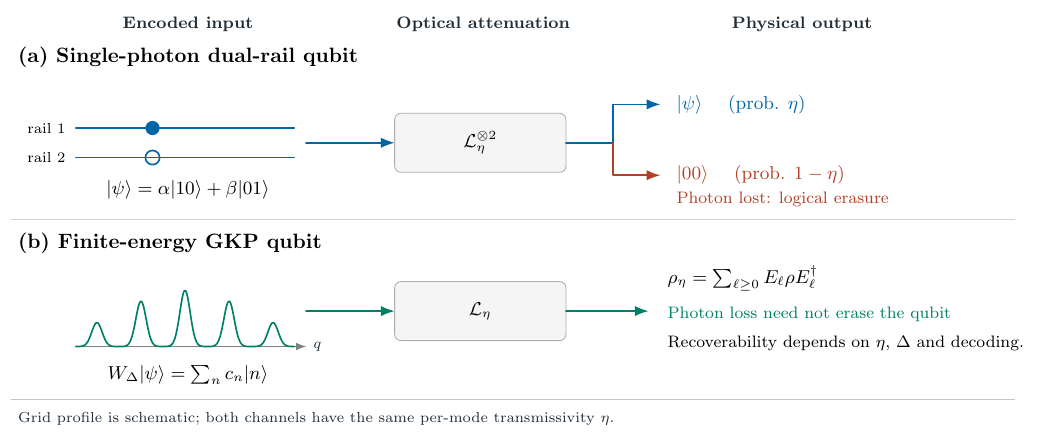}
\caption{\footnotesize Schematic comparison of optical attenuation in dual-rail
and finite-energy Gottesman--Kitaev--Preskill (GKP) encodings.
While loss of the carrier photon erases a dual-rail qubit,
logical information encoded in a GKP state may remain
recoverable following photon loss. The recovery performance
depends on the transmissivity, grid-state energy and decoding
procedure.}
\label{fig:encoding_motivation}
\end{figure*}
Unlike conventional approximate cloning, approximate encrypted
quantum cloning is governed by two distinct operational
requirements: recovery of the encoded information by authorized
receivers and its concealment from unauthorized receivers.
Physical imperfections need not affect these requirements
equally. For instance, noise acting exclusively on the quantum
key after encoding can degrade recovery without compromising
individual-signal concealment. While Li
\textit{et al.}~\cite{LiNoise2026} investigated noise propagation
and effective recovery channels, Gianini
\textit{et al.}~\cite{GianiniConfidentiality2026} examined
the confidentiality of encrypted-cloning implementations.

An effective recovery channel at a selected location
does not, in general, characterize recoverability
across all alternative locations or the information
accessible from individual signals before decoding.
Moreover, translating the ideal logical protocol
into a physical realization introduces additional
challenges. Imperfect resources and physical
operations may transfer population outside the
logical code space, even in the absence of
transmission noise. A unified operational framework
is therefore needed to assess reference-preserving
recovery across all authorized locations and
individual-signal concealment while explicitly
accounting for physical code-space leakage.

These considerations motivate a central operational
question: \textit{To what extent does the
recoverability of quantum information at one
authorized location constrain the information
accessible from other individual signals,
independently of the physical encoding and
noise mechanism?}
This question is closely related to the information--disturbance
relation~\cite{KretschmannSchlingemannWerner2008}, approximate
quantum error correction~\cite{BenyOreshkov2010}, and
approximate quantum secret sharing~\cite{Ouyang2023}.

To address this question, we formulate approximate encrypted
quantum cloning of a logical qubit in terms of quantum channels
acting on arbitrary physical registers, explicitly accounting
for leakage outside the logical code space. We first derive
exact Choi-based characterizations of the worst-case
reference-preserving recovery fidelity and the individual-signal
concealment error. We then establish a quantitative recovery–concealment relation, showing that the intrinsic concealment error of each individual signal is bounded above by the square root of the recovery infidelity at any other authorized location. Furthermore,
we derive a lower bound on the coherent information of an
authorized recovery channel in terms of its worst-case
recovery fidelity. These results provide operational guarantees
without assuming a specific physical realization or noise model.

From the perspective of quantum communication, a further
question arises: \textit{Can encrypted quantum cloning be
realized with finite-energy optical resources and experimentally
accessible operations while retaining its recovery and
concealment guarantees under transmission loss?}
In a dual-rail encoding, loss of the carrier photon results
in complete logical erasure. In contrast, bosonic encodings
such as the Gottesman--Kitaev--Preskill (GKP)
code~\cite{GottesmanKitaevPreskill2001} offer the possibility
of retaining logical information under optical
attenuation~\cite{Albert2018,NohAlbertJiang2019,grimsmo2021gkp,hastrup2023loss}, as illustrated
in Fig.~\ref{fig:encoding_motivation}. Recent advances in the preparation and manipulation of
GKP states~\cite{Fluhmann2019,CampagneIbarcq2020,Matsos2024},
particularly in optical systems~\cite{Konno2024,Larsen2025},
and in the generation of entangled GKP
states~\cite{fontbote2026entangled}, motivate the
investigation of encrypted quantum cloning using
finite-energy grid states~\cite{Matsuura2020}.

We develop two finite-energy GKP realizations for an arbitrary
number of receivers. While the direct realization requires
non-Gaussian gates, the Clifford structure of the ideal protocol
allows us to construct a measurement-based alternative that
enables deterministic execution using Gaussian operations,
homodyne measurements and classical feedforward, given
preprepared non-Gaussian resource states. Both realizations
converge to the ideal protocol in the lossless infinite-energy
limit for any fixed number of receivers. Importantly, the
measurement-based realization achieves perfect individual-signal
concealment at finite energy under ideal embedded resource
preparation and private measurement records, establishing
that imperfect recovery need not entail imperfect concealment.
We further incorporate optical attenuation into the physical
channel description and derive concealment guarantees relative
to loss-matched replacement states. A comparison with a
dual-rail erasure benchmark identifies a transmission regime
in which the measurement-based GKP realization achieves
higher recovery fidelity. Together, these results establish
quantitative operational guarantees for approximate encrypted
quantum cloning and identify a route towards its realization
in continuous-variable optical architectures.

The paper is organized as follows.
Section~\ref{sec:ideal-protocol} reviews the ideal protocol.
Sections~\ref{sec:approximate-framework}--\ref{sec:information-consequences}
develop the general framework and derive its information-theoretic
consequences. Sections~\ref{sec:gkp-realization}
and~\ref{sec:gaussian-optical} present the finite-energy GKP
realizations and investigate the effects of optical attenuation.
Finally, Sec.~\ref{sec:conclusion} concludes the paper.
\section{Ideal encrypted-cloning protocol}
\label{sec:ideal-protocol}

\subsection{Operational task and access structure}
We briefly recapitulate the ideal encrypted quantum cloning
protocol of Yamaguchi and Kempf~\cite{YamaguchiKempf},
using the channel formulation developed in
Ref.~\cite{RoyGuptaBeyondMaximal}, to establish the recovery
and concealment benchmarks for the approximate setting.
The logical qubit $L\simeq\mathbb{C}^{2}$ is identified
with register $A$. Let $S=S_1\cdots S_m$ and
$N=N_1\cdots N_m$ denote the signal and common-key
registers, respectively, with $m\geq 2$ and each
$S_j,N_j$ a qubit. Receiver $i$ accesses the authorized
subsystem $B_i=S_iN$, while $S_{\bar{i}}$ denotes the
remaining signals. Since the authorized subsystems share
the common key $N$, they provide alternative rather than
simultaneous recovery locations. \subsection{Ideal encoding and decoding}
The shared
input-independent resource is

\begin{equation}
 |\Omega_0\rangle_{SN}
 =\bigotimes_{j=1}^{m}|\Phi^+\rangle_{S_jN_j},\quad
 |\Phi^+\rangle=\frac{|00\rangle+|11\rangle}{\sqrt{2}}.
 \label{eq:ideal-resource}
\end{equation}
The encoder acts on $AS$, leaving $N$ untouched:
\begin{equation}
 U_0=e^{-i\pi X^{\otimes(m+1)}/4}
 e^{-i\pi Z^{\otimes(m+1)}/4}.
 \label{eq:ideal-encoder}
\end{equation}
Writing $(\sigma_0,\sigma_1,\sigma_2,\sigma_3)=(I,X,Y,Z)$
and using $Y=iXZ$, we obtain
\begin{align}
 U_0&=\frac12\sum_{\nu=0}^{3}
 \chi_\nu\sigma_\nu^{\otimes(m+1)},
 \label{eq:ideal-pauli-expansion}\\
 (\chi_0,\chi_1,\chi_2,\chi_3)
 &=\bigl(1,-i,-(-i)^{m+1},-i\bigr).
 \label{eq:ideal-phases}
\end{align}

Let $|\Phi_\nu\rangle=(\sigma_\nu\otimes I)|\Phi^+\rangle$
and $\Pi_\nu^{(i)}=|\Phi_\nu\rangle\langle\Phi_\nu|_{S_iN_i}$.
Each Pauli branch in Eq.~\eqref{eq:ideal-pauli-expansion} assigns
the same Bell label to all pairs. The decoder uses the selected
pair to control the corrections on the remaining key registers:

\begin{align}
 V_{i,0}&=\sum_{\nu=0}^{3}\chi_\nu^*\Pi_\nu^{(i)}
 \otimes\bigotimes_{j\ne i}(C_{\nu,0})_{N_j},\nonumber\\
 C_{\nu,0}&=(\sigma_\nu^{\mathsf T})^\dagger.
 \label{eq:ideal-decoder}
\end{align}

Transposition is in the computational basis. Orthogonality and
completeness of the Bell projectors, $|\chi_\nu|=1$, and unitarity
of the corrections imply that $V_{i,0}$ is unitary.
\subsection{Exact recovery and concealment}
The encoding and access channels are
\begin{align}
 \mathcal E_0(M)&=(U_0\otimes I_N)
 (M_A\otimes|\Omega_0\rangle\langle\Omega_0|)
(U_0^\dagger\otimes I_N),
 \label{eq:ideal-encoding-channel}\\
 \mathcal N_{i,0}&=\operatorname{Tr}_{AS_{\bar i}}\circ\mathcal E_0,
 \nonumber\\
 \mathcal S_{i,0}&=\operatorname{Tr}_N\circ\mathcal N_{i,0}.
 \label{eq:ideal-access-channels}
\end{align}
The recovered channel is $\mathcal T_{i,0}=\mathcal D_{i,0}\circ
\mathcal N_{i,0}$, with $\mathcal D_{i,0}(M)=\operatorname{Tr}_N
[V_{i,0}MV_{i,0}^\dagger]$. Let $R\simeq L$ be an untouched
reference. We use the normalized Choi--Jamio{\l}kowski
representation~\cite{Choi1975,jamiolkowski1972linear},

\begin{equation}
 J_{\mathcal M}=(\operatorname{id}_R\otimes\mathcal M)
 (|\Phi^+\rangle\langle\Phi^+|_{RL}).
 \label{eq:choi-convention}
\end{equation}

For a trace-preserving channel, $\operatorname{Tr}_{\rm out}
J_{\mathcal M}=I_R/2$. Substituting
Eqs.~\eqref{eq:ideal-resource} and~\eqref{eq:ideal-pauli-expansion}
into Eq.~\eqref{eq:ideal-encoding-channel} gives
$J_{\mathcal E_0}=|\Gamma_0\rangle\langle\Gamma_0|$, where

\begin{equation}
 |\Gamma_0\rangle=\frac12\sum_{\nu=0}^{3}\chi_\nu
 (I_R\otimes\sigma_\nu)|\Phi^+\rangle_{RA}
 \otimes\bigotimes_{j=1}^{m}|\Phi_\nu\rangle_{S_jN_j}.
 \label{eq:ideal-encoded-state}
\end{equation}

Using $(I\otimes C_{\nu,0})|\Phi_\nu\rangle=|\Phi^+\rangle$
and $\tfrac12\sum_\nu\sigma_\nu\otimes\sigma_\nu=\operatorname{SWAP}$,
Eq.~\eqref{eq:ideal-decoder} yields

\begin{equation}
 V_{i,0}|\Gamma_0\rangle=|\Phi^+\rangle_{RS_i}
 \otimes|\Phi^+\rangle_{AN_i}
 \otimes\bigotimes_{j\ne i}|\Phi^+\rangle_{S_jN_j}.
 \label{eq:ideal-decoded-factorization}
\end{equation}

Here identity actions on registers outside $B_i$ are implicit.
Tracing out the remaining registers establishes exact recovery,

\begin{equation}
 J_{\mathcal T_{i,0}}=|\Phi^+\rangle\langle\Phi^+|_{RS_i},\qquad
 \mathcal T_{i,0}=\operatorname{id}_{L\to S_i}.
 \label{eq:ideal-reference-recovery}
\end{equation}

Equation~\eqref{eq:ideal-decoded-factorization} also shows that
$N_i$ becomes entangled with $A$, while the other authorized
subsystems decouple from $R$. The Bell pairs are restored with
redistributed correlations, but the key cannot decrypt another
signal of the same encoded input without reversing the decoding.

Before decoding, tracing out $AS_{\bar i}N$ in
Eq.~\eqref{eq:ideal-encoded-state} removes all off-diagonal
branches by Bell orthogonality ($m\geq2$), giving

\begin{align}
 J_{\mathcal S_{i,0}}&=\frac{I_R}{2}\otimes\frac{I_{S_i}}{2},
 \nonumber\\
 \mathcal S_{i,0}(M)&=\operatorname{Tr}(M)\frac{I_{S_i}}{2}.
 \label{eq:ideal-signal-replacement}
\end{align}

The key alone is likewise input independent because the encoder
acts on $AS$ only: $\operatorname{Tr}_{AS}\mathcal E_0(M)
=\operatorname{Tr}(M)I_N/2^m$.
For a pure reference--input state with logical marginal $\rho$,
the encoded state on $RB_iE_i$, with $E_i=AS_{\bar i}$, is pure.
Exact recovery and data processing give $I(R:B_i)=2S(\rho)$;
purity then implies

\begin{align}
 I(R:B_i)&=2S(\rho),\nonumber\\
 I_c(\rho,\mathcal N_{i,0})&=S(\rho),\nonumber\\
 I(R:E_i)&=0.
 \label{eq:ideal-information-identities}
\end{align}

Here $S$ is the von Neumann entropy in bits and $I_c$ the coherent
information~\cite{Schumacher1996}; in particular,
$I_c(I_L/2,\mathcal N_{i,0})=1$. Under imperfections, however,
recovery and concealment need not degrade together: noise confined
to the key after encoding can impair recovery without altering the
individual-signal channels. Thus an effective recovery channel alone
does not characterize the approximate task.

\section{General framework for approximate encrypted cloning}
\label{sec:approximate-framework}

The distinct ideal channel identities in Eqs.~\eqref{eq:ideal-reference-recovery} and~\eqref{eq:ideal-signal-replacement} motivate separate operational criteria for imperfect implementations. We retain a logical qubit but allow arbitrary physical register dimensions.
\begin{figure*}[t]
\centering
\includegraphics[width=0.95\textwidth]{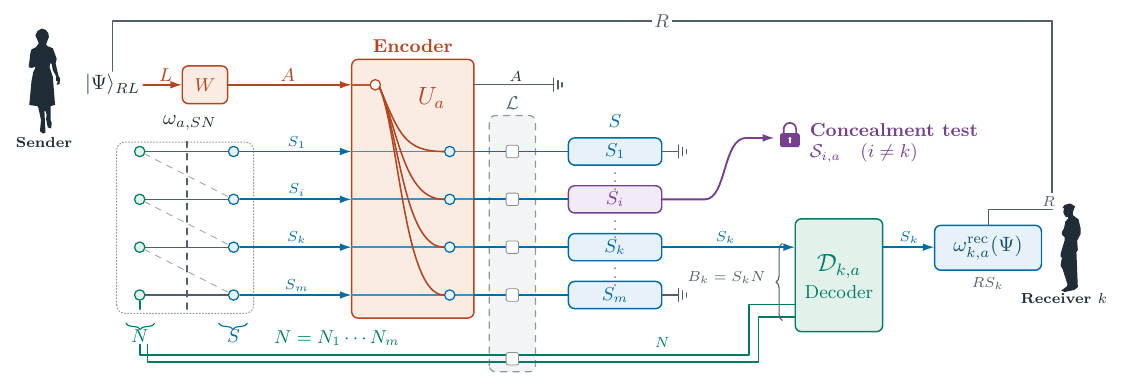}
\caption{\footnotesize
Schematic representation of approximate encrypted quantum
cloning in a physical code-space realization. The logical
input $L$, potentially entangled with an untouched reference
$R$, is embedded into the physical register $A$ through
the isometry $W$ [Eq.~\eqref{eq:approximate-embedding}].
The encoder $U_a$ acts jointly on $AS$ using the
input-independent resource $\omega_{a,SN}$, leaving the
common key $N$ untouched
[Eq.~\eqref{eq:actual-encoded-channel}].
Transmission imperfections are represented by the channel
$\mathcal L$. Receiver $k$ accesses the authorized subsystem
$B_k=S_kN$ and applies the physical decoder $\mathcal D_{k,a}$,
yielding the recovered channel
$\mathcal T_{k,a}=\mathcal D_{k,a}\circ\mathcal N_{k,a}$
[Eq.~\eqref{eq:actual-recovery-channel}].
Recovery is quantified by the reference-preserving physical
fidelity in Eq.~\eqref{eq:physical-recovery-fidelity},
whereas concealment is assessed on an individual signal $S_i$
without access to the common key, using the channel
$\mathcal S_{i,a}$ [Eq.~\eqref{eq:actual-individual-signal-channel}]
and the criterion in Eq.~\eqref{eq:abstract-concealment-error}.
The shared consumable key permits alternative, rather than
simultaneous, recovery at different signal locations.}
\label{fig:approximate_encrypted_cloning}
\end{figure*}
\subsection{General channel formulation}
\label{subsec:approximate-operational-criteria}

Let $\mathcal E:L\to ASN$ be a completely positive trace-preserving
(CPTP) channel describing encoding and transmission. We retain
the access structure of Sec.~\ref{sec:ideal-protocol}, an
input-independent resource and an encoder acting on $AS$.
The access channels are

\begin{equation}
 \mathcal N_i=\operatorname{Tr}_{AS_{\bar i}}\circ\mathcal E,
 \qquad \mathcal S_i=\operatorname{Tr}_N\circ\mathcal N_i.
 \label{eq:general-access-channels}
\end{equation}

A specified CPTP decoder $\mathcal D_i:B_i\to L_i$, with $L_i\simeq L$,
defines $\mathcal T_i=\mathcal D_i\circ\mathcal N_i$.
Each specified decoder is assessed on a separate realization.
\subsection{Operational criteria}
For a signal benchmark $\tau_i$, define the replacement channel
$\mathcal C_{\tau_i}(M)=\operatorname{Tr}(M)\tau_i$.
We quantify deviations from the ideal recovery and replacement
channels by worst-case squared fidelity~\cite{Schumacher1996}
and diamond distance~\cite{Watrous2009,Watrous2013}, respectively:

\begin{align}
 \varepsilon_{\mathrm{rec}}
 &=1-\min_i\inf_{\Psi}\langle\Psi|
 (\operatorname{id}_R\otimes\mathcal T_i)
 (|\Psi\rangle\langle\Psi|)|\Psi\rangle,
 \label{eq:abstract-recovery-error}\\
 \varepsilon_{\mathrm{sec}}
 &=\frac12\max_i\|\mathcal S_i-\mathcal C_{\tau_i}\|_\diamond.
 \label{eq:abstract-concealment-error}
\end{align}

The infimum is over normalized pure states on $RL$, identifying
the target on $RL_i$. Both errors lie in $[0,1]$.

\begin{definition}[Approximate encrypted cloning]
\label{def:approximate-encrypted-cloning}
An encoding channel $\mathcal E:L\rightarrow ASN$
satisfying the assumptions of Sec.~\ref{subsec:approximate-operational-criteria}, together
with the specified decoders
$\{\mathcal D_i\}_{i=1}^{m}$ and replacement states
$\{\tau_i\}_{i=1}^{m}$, realizes
$(\epsilon_{\rm rec},\epsilon_{\rm sec})$-approximate
encrypted cloning if
\begin{equation}
    \varepsilon_{\rm rec}\leq\epsilon_{\rm rec},
    \qquad
    \varepsilon_{\rm sec}\leq\epsilon_{\rm sec},
    \label{eq:approximate-cloning-criteria}
\end{equation}
where $\epsilon_{\rm rec},\epsilon_{\rm sec}\in[0,1]$.
\end{definition}

The parameters $\epsilon_{\mathrm{rec}},\epsilon_{\mathrm{sec}}$
are prescribed tolerances, whereas $\varepsilon_{\mathrm{rec}},
\varepsilon_{\mathrm{sec}}$ characterize the implementation.
For example, complete replacement of the key after ideal encoding
preserves Eq.~\eqref{eq:ideal-signal-replacement} but makes every
authorized channel input independent. Any decoder then has Bell-state
recovery fidelity $1/4$, so $\varepsilon_{\mathrm{rec}}\geq3/4$ despite
$\varepsilon_{\mathrm{sec}}=0$ for the ideal benchmarks.

By the diamond-norm characterization for channel differences
\cite{Watrous2009,Watrous2013}, the concealment condition is equivalent to

\begin{align}
 \frac12\Big\|&(\operatorname{id}_R\otimes\mathcal S_i)
 (|\Psi\rangle\langle\Psi|)-\rho_R\otimes\tau_i\Big\|_1\leq\epsilon_{\mathrm{sec}},
 \label{eq:reference-concealment-condition}
\end{align}

for every $i$ and normalized $|\Psi\rangle_{RL}$, with
$\rho_R=\operatorname{Tr}_L|\Psi\rangle\langle\Psi|$.
This condition concerns individual signals before decoding, not
arbitrary coalitions or access to noise environments. At zero error, the criteria reduce to
\begin{equation}
 \mathcal T_i=\operatorname{id}_{L\to L_i},\qquad
 \mathcal S_i=\mathcal C_{\tau_i},
 \label{eq:general-zero-error-identities}
\end{equation}
or, in the convention of Eq.~\eqref{eq:choi-convention},
\begin{equation}
 J_{\mathcal T_i}=|\Phi^+\rangle\langle\Phi^+|_{RL_i},\qquad
 J_{\mathcal S_i}=\frac{I_R}{2}\otimes\tau_i.
 \label{eq:general-zero-error-choi}
\end{equation}
For qubit signals with $\tau_i=I_{S_i}/2$, these recover the
ideal benchmarks of Sec.~\ref{sec:ideal-protocol}.

\subsection{Physical code-space realizations}
\label{subsec:approximate-physical-implementation}

Definition~\ref{def:approximate-encrypted-cloning} allows arbitrary
signal dimensions, but a logical recovered channel can conceal
physical code-space leakage. To evaluate recovery before logical
extraction, consider $A,S_j,N_j$ as copies of a possibly
infinite-dimensional Hilbert space $\mathcal H$, with the common
isometric embedding

\begin{equation}
 W:L\longrightarrow\mathcal H,\qquad W^\dagger W=I_L,
 \label{eq:approximate-embedding}
\end{equation}

with projector $P=WW^\dagger$. The physical input is $W\rho W^\dagger$,
and the embedded resource in Eq.~\eqref{eq:ideal-resource} is

\begin{equation}
 |\Omega_0^{\mathrm{emb}}\rangle_{SN}
 =\bigotimes_{j=1}^{m}[(W\otimes W)|\Phi^+\rangle]_{S_jN_j}.
 \label{eq:embedded-ideal-resource}
\end{equation}

Let $\omega_{a,SN}$ be an arbitrary input-independent resource
and $U_a,V_{i,a}$ the actual encoding and decoding unitaries on
$AS$ and $S_iN$, respectively. Then

\begin{align}
 \mathcal E_a(X)&=(U_a\otimes I_N)
 (WXW^\dagger\otimes\omega_{a,SN})\nonumber\\
 &\quad\times(U_a^\dagger\otimes I_N).
 \label{eq:actual-encoded-channel}
\end{align}

Equation~\eqref{eq:general-access-channels} gives the physical
access channels,

\begin{align}
 \mathcal N_{i,a}&=\operatorname{Tr}_{AS_{\bar i}}\circ\mathcal E_a,
 \label{eq:actual-authorized-channel}\\
 \mathcal S_{i,a}&=\operatorname{Tr}_N\circ\mathcal N_{i,a}.
 \label{eq:actual-individual-signal-channel}
\end{align}

The physical decoder retains the full signal register:

\begin{align}
 \mathcal D_{i,a}(Y)&=\operatorname{Tr}_N[V_{i,a}YV_{i,a}^\dagger],
 \label{eq:actual-decoding-channel}\\
 \mathcal T_{i,a}&=\mathcal D_{i,a}\circ\mathcal N_{i,a}.
 \label{eq:actual-recovery-channel}
\end{align}

The physical realization of the access structure described
by Eqs.~\eqref{eq:actual-encoded-channel}--\eqref{eq:actual-recovery-channel}
is illustrated in Fig.~\ref{fig:approximate_encrypted_cloning}.
More generally, CPTP maps and auxiliary systems may
implement encoding and decoding, with transmission noise included
before decoding.
A classical frame available to the decoder is
included in its authorized input; if accessible to an unauthorized
party, it must also be included in that party's concealment test.
A physical output need not occupy the same carrier as the selected
signal, provided it has the specified embedding $W$.
Embedding the ideal channels in
Eqs.~\eqref{eq:ideal-reference-recovery} and
\eqref{eq:ideal-signal-replacement} gives

\begin{align}
 \mathcal T_{i,0}^{\mathrm{emb}}(X)&=WXW^\dagger,
 \label{eq:target-recovery-channel}\\
 \mathcal S_{i,0}^{\mathrm{emb}}(X)&=\operatorname{Tr}(X)\tau_i,
 \qquad \tau_i=\frac{P}{2}.
 \label{eq:target-signal-state}
\end{align}

For $|\Psi_W\rangle=(I_R\otimes W)|\Psi\rangle$, the physical
recovery criterion corresponding to Eq.~\eqref{eq:abstract-recovery-error} is

\begin{align}
 F_i(\Psi)&=\langle\Psi_W|
 (\operatorname{id}_R\otimes\mathcal T_{i,a})
 (|\Psi\rangle\langle\Psi|)|\Psi_W\rangle,
 \label{eq:physical-recovery-fidelity}\\
 \varepsilon_{\mathrm{rec}}^{\mathrm{phys}}&=1-\min_i\inf_\Psi F_i(\Psi).
 \label{eq:physical-recovery-error}
\end{align}

Let $f_i=\inf_\Psi F_i(\Psi)$, so that
$\varepsilon_{\mathrm{rec}}^{\mathrm{phys}}=1-\min_i f_i$.
The fidelity is evaluated without postselection, and concealment
is quantified by Eq.~\eqref{eq:abstract-concealment-error} with
$\mathcal S_i=\mathcal S_{i,a}$ and $\tau_i=P/2$. The physical
criteria use the tolerances of
Definition~\ref{def:approximate-encrypted-cloning}, replacing the
logical recovery error by $\varepsilon_{\mathrm{rec}}^{\mathrm{phys}}$.
Their evaluation must therefore account for both the probability of
leaving the code and input dependence anywhere in the signal space.

\subsection{Code-space leakage and logical extraction}
Let $\omega_{i,a}^{\mathrm{rec}}(\Psi)=
(\operatorname{id}_R\otimes\mathcal T_{i,a})(|\Psi\rangle\langle\Psi|)$.
With $P^\perp=I_{S_i}-P$, the leakage probability is

\begin{equation}
 p_{\mathrm{leak},i}(\Psi)=\operatorname{Tr}
 [(I_R\otimes P^\perp)\omega_{i,a}^{\mathrm{rec}}(\Psi)].
 \label{eq:recovery-leakage}
\end{equation}

Since $|\Psi_W\rangle\langle\Psi_W|\preceq I_R\otimes P$,
\begin{equation}
 F_i(\Psi)\leq1-p_{\mathrm{leak},i}(\Psi).
 \label{eq:recovery-leakage-bound}
\end{equation}

To translate physical recovery bounds into guarantees for
Definition~\ref{def:approximate-encrypted-cloning}, introduce the
CPTP extraction channel $\mathcal R:S_i\to L$,
\begin{equation}
 \mathcal R(Y)=W^\dagger YW+\operatorname{Tr}(P^\perp Y)\frac{I_L}{2}.
 \label{eq:info-auxiliary-map}
\end{equation}
Since $\mathcal R(WXW^\dagger)=X$, fidelity monotonicity
\cite{Watrous2018} gives
\begin{align*}
 &\langle\Psi|[\operatorname{id}_R\otimes
 (\mathcal R\circ\mathcal T_{i,a})](|\Psi\rangle\langle\Psi|)
 |\Psi\rangle\geq F_i(\Psi).
\end{align*}
Optimizing as in Eq.~\eqref{eq:physical-recovery-error} gives
\begin{equation}
 \varepsilon_{\mathrm{rec}}\leq\varepsilon_{\mathrm{rec}}^{\mathrm{phys}}
 \label{eq:logical-physical-recovery-bound}
\end{equation}
for $\mathcal D_i=\mathcal R\circ\mathcal D_{i,a}$, without
postselection or alteration of the pre-decoding signal channels.

\section{Choi characterization of recovery and concealment}
\label{sec:choi-characterization}

The optimizations in Eqs.~\eqref{eq:abstract-concealment-error}
and~\eqref{eq:physical-recovery-error} involve a qubit reference
but potentially infinite-dimensional outputs. The normalized Choi
representation separates the code component relevant to recovery
from the full signal operator required for concealment.
Using Eq.~\eqref{eq:choi-convention}, define

\begin{align}
 J_i^{\mathrm{rec}}&=(I_R\otimes W^\dagger)
 J_{\mathcal T_{i,a}}(I_R\otimes W),
 \label{eq:compressed-recovery-choi}\\
 A_i&=J_{\mathcal S_{i,a}}-\frac{I_R}{2}\otimes\tau_i.
 \label{eq:concealment-choi-difference}
\end{align}

The positive operator $J_i^{\mathrm{rec}}$ has trace
$1-p_{\mathrm{leak},i}(\Phi^+)$ and acts on $R\otimes L$.
The Hermitian, traceless operator $A_i$ instead acts on the full
reference--signal space $R\otimes S_i$.

\subsection{Exact optimization over logical inputs}
\label{subsec:recovery-bloch-optimization}

For $\rho\in\mathsf D(L)$, the set of logical density operators,
choose the canonical purification

\begin{equation}
 |\Psi_\rho\rangle=\sqrt{2}(\sqrt{\rho^{\mathsf T}}\otimes I_L)
 |\Phi^+\rangle_{RL}.
 \label{eq:recovery-canonical-purification}
\end{equation}

Purifications of the same $\rho$ on $RL$ differ only by a reference
unitary, under which both criteria are invariant. Define
$\epsilon_i=\tfrac12\|\mathcal S_{i,a}-\mathcal C_{\tau_i}\|_\diamond$ and
\begin{equation*}
 |v_\rho\rangle=(\rho^{\mathsf T}\otimes I_L)|\Phi^+\rangle,
 \qquad B_\rho=\sqrt{\rho^{\mathsf T}}\otimes I_{S_i}.
\end{equation*}
The logical Bloch representation is
\begin{equation}
 \rho(\mathbf r)=\frac12\left(I_L+\sum_{j=1}^3r_j\sigma_j\right),
 \qquad \|\mathbf r\|_2\leq1.
 \label{eq:logical-bloch-state}
\end{equation}
For $|v_j\rangle=(\sigma_j^{\mathsf T}\otimes I_L)|\Phi^+\rangle$
($j=0,\ldots,3$), put
$\mathcal A^{(i)}_{jk}=\langle v_j|J_i^{\mathrm{rec}}|v_k\rangle$ and
\begin{align}
 c_i&=\mathcal A^{(i)}_{00},\quad
 (b_i)_j=\operatorname{Re}\mathcal A^{(i)}_{0j},\nonumber\\
 (Q_i)_{jk}&=\operatorname{Re}\mathcal A^{(i)}_{jk},
 \qquad j,k=1,2,3.
 \label{eq:recovery-quadratic-coefficients}
\end{align}

\begin{theorem}[Exact characterization of approximate encrypted cloning]
\label{thm:choi-characterization}
For any CPTP implementation of the access structure of
Sec.~\ref{sec:approximate-framework}, with a logical qubit, embedding
$W$ and signal benchmarks $\tau_i$, the following identities hold
for each receiver $i$ in arbitrary physical dimension.

\emph{(i) Recovery.} For every $\rho\in\mathsf D(L)$,
\begin{equation}
 F_i(\Psi_\rho)=4\langle v_\rho|J_i^{\mathrm{rec}}|v_\rho\rangle.
 \label{eq:recovery-fidelity-choi}
\end{equation}
In Bloch coordinates this fidelity is a convex quadratic,
\begin{equation}
 F_i(\Psi_{\rho(\mathbf r)})=c_i+2\mathbf b_i^{\mathsf T}\mathbf r
 +\mathbf r^{\mathsf T}Q_i\mathbf r,\qquad Q_i\succeq0.
 \label{eq:quadratic-recovery-fidelity}
\end{equation}
Consequently,
\begin{align}
 f_i&=\min_{\|\mathbf r\|_2\leq1}
 (c_i+2\mathbf b_i^{\mathsf T}\mathbf r+\mathbf r^{\mathsf T}Q_i\mathbf r),
 \nonumber\\
 F_{\mathrm{rec}}^{\mathrm{wc}}&=\min_i f_i.
 \label{eq:exact-recovery-bloch-minimum}
\end{align}

\emph{(ii) Concealment.} The individual-signal concealment error is
\begin{equation}
 \epsilon_i=\max_{\rho\in\mathsf D(L)}\|B_\rho A_iB_\rho\|_1,
 \qquad \varepsilon_{\mathrm{sec}}=\max_i\epsilon_i.
 \label{eq:exact-concealment-choi}
\end{equation}
\end{theorem}

\begin{proof}---
For Eq.~\eqref{eq:recovery-canonical-purification}, the compressed
recovered state is $2C_\rho J_i^{\mathrm{rec}}C_\rho$, where
$C_\rho=\sqrt{\rho^{\mathsf T}}\otimes I_L$. Its overlap with
$|\Psi_\rho\rangle$ gives Eq.~\eqref{eq:recovery-fidelity-choi}.
Substitution of Eq.~\eqref{eq:logical-bloch-state} yields the quadratic
form, with $Q_i\succeq0$ by positivity of $J_i^{\mathrm{rec}}$.
For concealment, the actual and replacement outputs differ by
$2B_\rho A_iB_\rho$. Maximizing half its trace norm over $\rho$ yields
Eq.~\eqref{eq:exact-concealment-choi}~\cite{Watrous2009,Watrous2013}.
\end{proof}

Appendix~\ref{app:recovery-optimization} gives an exact scalar minimization procedure. The recovery optimization in Theorem~\ref{thm:choi-characterization}
is a convex quadratic on the entire Bloch ball, not merely its
boundary. This distinction is explicit in the distributed
depolarization model of Ref.~\cite{LiNoise2026}. For the selected
receiver, their effective channel is $\mathcal T_q(\rho)=q\rho+
(1-q)I_L/2$, where $q=p^m$ for uniform joint depolarization of
the core pair and independent depolarization of the auxiliary key
qubits [Eqs.~(60) and (85) of Ref.~\cite{LiNoise2026}]. For
$0\leq p\leq1$, their pure-state fidelity is $(1+q)/2$, whereas
Eq.~\eqref{eq:recovery-fidelity-choi} gives
\begin{equation}
 F(\Psi_\rho)=q+\frac{1-q}{2}\operatorname{Tr}(\rho^2),
 \qquad f=\frac{1+3q}{4}.
 \label{eq:depolarizing-reference-comparison}
\end{equation}
The pure-state fidelity exceeds the worst-case reference-preserving
fidelity by $(1-p^m)/4$. This comparison concerns the selected
receiver, not the minimum over all alternative recovery locations.

Moreover, even an exact characterization of the recovered channel
at a selected location is insufficient. Replacing $S_j$ by $I_{S_j}/2$
after ideal encoding leaves recovery at every $i\ne j$ unchanged,
but makes $\mathcal N_j$ input independent because the key alone
is input independent. The resulting implementation has
$\varepsilon_{\mathrm{rec}}\geq3/4$ and
$\varepsilon_{\mathrm{sec}}=0$, although the selected recovered
channel is identical to the ideal one. The access structure, rather
than a single effective noise channel, is thus essential to the
operational characterization.

\subsection{Analytical bounds and semidefinite programs}
\label{subsec:concealment-optimization}

The exact optimizations need not be solved to certify the prescribed
tolerances. The following bounds and semidefinite programs provide
such certificates.

\begin{proposition}[Analytical bounds and semidefinite characterization]
\label{prop:choi-performance-bounds}
Under the hypotheses of Theorem~\ref{thm:choi-characterization},
for each receiver $i$ the following hold.

\emph{(i) Analytical bounds.} For arbitrary physical output dimension,
\begin{equation}
 \max\{0,c_i-2\|\mathbf b_i\|_2\}\leq f_i\leq c_i,
 \label{eq:recovery-analytical-bounds}
\end{equation}
\begin{equation}
 \frac12\|A_i\|_1\leq\epsilon_i\leq
 \min\{1,\|\operatorname{Tr}_{S_i}|A_i|\|_\infty\},
 \label{eq:analytical-concealment-interval}
\end{equation}
where $\|\cdot\|_\infty$ is the operator norm.

\emph{(ii) Semidefinite characterization.} If $S_i$ is finite-dimensional,
$\epsilon_i$ equals the common optimal value of
\begin{align}
 \epsilon_i&=\max_{\rho,Z}\operatorname{Tr}(A_iZ),\nonumber\\
 &\text{subject to}\quad\rho\succeq0,\quad\operatorname{Tr}\rho=1,\nonumber\\
 &\qquad -\rho^{\mathsf T}\otimes I_{S_i}\preceq Z
 \preceq\rho^{\mathsf T}\otimes I_{S_i},
 \label{eq:concealment-primal-sdp}
\end{align}
and
\begin{align}
 \epsilon_i&=\min_{Y,\lambda}\lambda,\nonumber\\
 &\text{subject to}\quad Y\succeq A_i,\quad Y\succeq-A_i,\nonumber\\
 &\qquad\operatorname{Tr}_{S_i}Y\preceq\lambda I_R,
 \label{eq:concealment-dual-sdp}
\end{align}
where $Z,Y$ are Hermitian on $R\otimes S_i$ and $\lambda\in\mathbb R$.
\end{proposition}

\begin{proof}---
For $\|\mathbf r\|_2\leq1$, positivity of $Q_i$ and
Cauchy--Schwarz give $F_i(\Psi_{\rho(\mathbf r)})\geq
c_i-2\|\mathbf b_i\|_2$. Non-negativity and evaluation at
$\mathbf r=0$ prove Eq.~\eqref{eq:recovery-analytical-bounds}.
For concealment, $\rho=I_L/2$ gives the lower bound. Decomposing
$A_i$ into its positive and negative parts gives
\begin{align*}
 \|B_\rho A_iB_\rho\|_1&\leq\operatorname{Tr}(B_\rho|A_i|B_\rho)\\
 &=\operatorname{Tr}[\rho^{\mathsf T}\operatorname{Tr}_{S_i}|A_i|]\\
 &\leq\|\operatorname{Tr}_{S_i}|A_i|\|_\infty.
\end{align*}
Maximization and $\epsilon_i\leq1$ give
Eq.~\eqref{eq:analytical-concealment-interval}.
For finite-dimensional signals, trace-norm duality applied to
Eq.~\eqref{eq:exact-concealment-choi} gives the primal by writing
$Z=B_\rho H B_\rho$ with $-I\preceq H\preceq I$. The dual is the
Hermitian diamond-norm SDP in the normalized convention of
Eq.~\eqref{eq:choi-convention}~\cite{Watrous2009,Watrous2013}.
Further details are given in Appendix~\ref{app:concealment-sdp}. Strict primal feasibility at $\rho=I_L/2$ and $Z=0$ ensures strong
duality~\cite{BoydVandenberghe2004}.
\end{proof}

The maximally entangled input gives an upper bound on $f_i$ and a
lower bound on $\epsilon_i$. By
Eq.~\eqref{eq:quadratic-recovery-fidelity}, $f_i=c_i$ if and only if
$\mathbf b_i=0$: otherwise a small displacement along $-\mathbf b_i$
lowers the quadratic. Feasible primal and dual objectives in
Eqs.~\eqref{eq:concealment-primal-sdp} and
\eqref{eq:concealment-dual-sdp} bracket $\epsilon_i$.
Certification of an infinite-dimensional channel from a finite
truncation additionally requires a truncation-error estimate.

\begin{cor}[Certification of approximate encrypted cloning]
\label{cor:approximate-cloning-certification}
Let $L_i^{\mathrm{rec}}\leq f_i$ and $U_i^{\mathrm{sec}}\geq\epsilon_i$
be certified bounds for all $i$. If
\begin{equation}
 \min_i L_i^{\mathrm{rec}}\geq1-\epsilon_{\mathrm{rec}},\qquad
 \max_i U_i^{\mathrm{sec}}\leq\epsilon_{\mathrm{sec}},
 \label{eq:choi-certification-tolerances}
\end{equation}
then $\mathcal E_a$, with logical decoders
$\mathcal R\circ\mathcal D_{i,a}$ and replacement states $\tau_i$,
realizes $(\epsilon_{\mathrm{rec}},\epsilon_{\mathrm{sec}})$ approximate
encrypted cloning.
\end{cor}

This follows from Eqs.~\eqref{eq:abstract-concealment-error},
\eqref{eq:physical-recovery-error} and
\eqref{eq:logical-physical-recovery-bound}.


\section{Information-theoretic consequences}
\label{sec:information-consequences}

The Choi characterization in Sec.~\ref{sec:choi-characterization}
provides two distinct operational tests. Their relation,
however, is constrained by the access structure: every individual
signal lies outside at least one authorized subsystem. We first
establish the resulting recovery--concealment bound and then quantify
the stability of the ideal information identities in
Eq.~\eqref{eq:ideal-information-identities}.

\subsection{Recovery-induced concealment}
To separate
intrinsic input dependence from benchmark mismatch, define
\begin{equation}
 \varepsilon_{\mathrm{sec}}^\star
 =\max_i\inf_{\sigma_i}\frac12
 \|\mathcal S_i-\mathcal C_{\sigma_i}\|_\diamond
 \leq\varepsilon_{\mathrm{sec}},
 \label{eq:intrinsic-concealment-error}
\end{equation}
where $\sigma_i$ ranges over signal states. A replacement channel
can have zero intrinsic error yet differ from the prescribed benchmark.

For $k\ne i$, decoding on the authorized subsystem $B_k=S_kN$
leaves the marginal on $RS_i$ unchanged
[see Fig.~\ref{fig:approximate_encrypted_cloning}].
The signal $S_i$ therefore forms part of the complementary
output of the recovered channel $\mathcal T_{k,a}$.
The information--disturbance principle
~\cite{KretschmannSchlingemannWerner2008,BenyOreshkov2010}
then constrains the input dependence of $\mathcal S_{i,a}$.

\begin{proposition}[Recovery-induced concealment]
\label{prop:individual_concealment}
Under the access structure of Sec.~\ref{sec:approximate-framework},
with $m\geq2$, for every signal $S_i$ there exists an input-independent
state $\tau_i^\star$ such that
\begin{equation}
 \begin{aligned}
 \frac12\|\mathcal S_{i,a}-\mathcal C_{\tau_i^\star}\|_\diamond
 &\leq\min_{k\ne i}\sqrt{1-f_k}\\
 &\leq\sqrt{\varepsilon_{\mathrm{rec}}^{\mathrm{phys}}}.
 \end{aligned}
 \label{eq:individual_concealment}
\end{equation}
Consequently, the intrinsic concealment error in
Eq.~\eqref{eq:intrinsic-concealment-error} satisfies
$\varepsilon_{\mathrm{sec}}^\star\leq
\sqrt{\varepsilon_{\mathrm{rec}}^{\mathrm{phys}}}$.
\end{proposition}

The proof is given in Appendix~\ref{app:individual_concealment}.

This bound requires neither a Pauli noise model nor a particular
encoder or decoder. It guarantees intrinsic concealment, not
proximity to the prescribed benchmark $\tau_i$ in
Definition~\ref{def:approximate-encrypted-cloning}. By the triangle
inequality, the latter error obeys
\begin{equation*}
 \epsilon_i\leq\min_{k\ne i}\sqrt{1-f_k}
 +\frac12\|\tau_i^\star-\tau_i\|_1.
\end{equation*}

\begin{cor}[Concealment of signal coalitions]
Let $C\subseteq\{1,\ldots,m\}$ omit at least one index $k$, and let $\mathcal S_C$ be the marginal encoding channel to $S_C=\bigotimes_{j\in C}S_j$. Then
\begin{equation}
\inf_{\sigma_C}\tfrac12\|\mathcal S_C-\mathcal C_{\sigma_C}\|_\diamond
\leq\min_{k\notin C}\sqrt{1-f_k}.
\end{equation}
\end{cor}
Indeed, $S_C$ lies in the environment of the recovered channel at every omitted location $k$. The same input-independent environment state constructed in Appendix~\ref{app:individual_concealment}, reduced to $S_C$, gives the bound by contractivity. This extends the individual-signal statement to proper signal coalitions, connecting it to informative-subset classifications~\cite{GianiniLeak2026,GianiniFull2026,Bai2026}. It does not cover coalitions containing the common key or arbitrary accessible noise environments. The square-root bound need not be tight: key replacement can impair recovery without introducing any signal dependence. Saturation within the present physical constructions is not established.

For a finite-dimensional signal model, the intrinsic error can be evaluated by minimizing the dual SDP in Eq.~\eqref{eq:concealment-dual-sdp} jointly over the replacement state, replacing $A_i$ by $J_{\mathcal S_i}-I_R\otimes\sigma_i/2$ and imposing $\sigma_i\succeq0$, $\operatorname{Tr}\sigma_i=1$. This remains an SDP. The existing fixed-benchmark witness upper bounds also upper-bound the intrinsic error, but do not determine it. In particular, for the direct lossless $m=2$, $\Delta=0.20$ example, the fixed-benchmark estimate is approximately $0.0125$, compared with the recovery-induced upper bound of approximately $0.184$. No independent optimized intrinsic-error values are inferred from these estimates.

\subsection{Coherent information and complementary correlations}

The preceding bound constrains information outside the recovered
subsystem. To quantify the quantum information retained within it,
let $\omega_{RB}=(\operatorname{id}_R\otimes\mathcal M)
(|\Psi_\rho\rangle\langle\Psi_\rho|)$ for a channel $\mathcal M:L\to B$.
We use
\begin{equation}
 \begin{aligned}
 I_c(\rho,\mathcal M)&=I(R:B)_\omega-S(\rho),\\
 I(R:B)_\omega&=D(\omega_{RB}\|\omega_R\otimes\omega_B),
 \end{aligned}
 \label{eq:coherent-information-definition}
\end{equation}
where $D$ is the quantum relative entropy and logarithms are base
 two~\cite{Schumacher1996,Watrous2018}. Since $R$ is a qubit,
$I(R:B)_\omega\leq2S(\rho)$; hence $I_c$ and the conditional entropy
$S(R|B)_\omega=S(\rho)-I(R:B)_\omega$ remain well defined for
infinite-dimensional outputs~\cite{Winter2016}.

Let $h_2$ be the binary entropy and define the nondecreasing function
\begin{equation}
 \kappa(e)=
 \begin{cases}
 h_2(e)+e\log_2 3,&0\leq e\leq3/4,\\
 2,&3/4<e\leq1.
 \end{cases}
 \label{eq:info-kappa}
\end{equation}
For the extracted channel $\Lambda_i=\mathcal R\circ\mathcal T_{i,a}$,
with $\mathcal R$ from Eq.~\eqref{eq:info-auxiliary-map}, put
\begin{equation}
 e_i^{\mathrm B}=1-c_i-\frac14p_{\mathrm{leak},i}(\Phi^+),
 \label{eq:info-bell-error}
\end{equation}
where $c_i=F_i(\Phi^+)$ and $p_{\mathrm{leak},i}(\Phi^+)$ is defined
in Eq.~\eqref{eq:recovery-leakage}.

\begin{proposition}[Coherent information from recovery]
\label{prop:recovery-coherent-information}
Under the hypotheses of Theorem~\ref{thm:choi-characterization},
$e_i^{\mathrm B}$ is the Bell-state infidelity of $\Lambda_i$ and
$0\leq e_i^{\mathrm B}\leq1-f_i\leq\varepsilon_{\mathrm{rec}}^{\mathrm{phys}}$.
For every receiver $i$,
\begin{align}
 I_c(I_L/2,\mathcal N_{i,a})
 &\geq I_c(I_L/2,\mathcal T_{i,a})\nonumber\\
 &\geq 1-\kappa(e_i^{\mathrm B})\nonumber\\
 &\geq 1-\kappa(\varepsilon_{\mathrm{rec}}^{\mathrm{phys}}).
 \label{eq:info-stronger-coherent}
\end{align}
\end{proposition}

The proof is given in Appendix~\ref{A4}.

Let $e_\star\simeq0.1893$ solve $h_2(e_\star)+e_\star\log_2 3=1$
in $[0,3/4]$. Positive coherent information at every authorized
and recovered channel is guaranteed if
$F_{\mathrm{rec}}^{\mathrm{wc}}>1-e_\star\simeq0.8107$.
For the distributed depolarization model of Ref.~\cite{LiNoise2026},
Eq.~\eqref{eq:depolarizing-reference-comparison} gives
$e_m=3(1-p^m)/4$. The recovered Choi state is Bell diagonal with
probabilities $(1-e_m,e_m/3,e_m/3,e_m/3)$; hence
\begin{equation}
 I_c(I_L/2,\mathcal T_{p^m})=1-h_2(e_m)-e_m\log_2 3.
 \label{eq:depolarizing-coherent-information}
\end{equation}
Here the lower bound $1-\kappa(e_m)$ is attained by the recovered
channel. Positive coherent information at this input holds precisely
when $p>(1-4e_\star/3)^{1/m}$, sufficient for positive quantum capacity
under memoryless uses~\cite{Lloyd1997,Devetak2005}. This conclusion
concerns the selected receiver of Ref.~\cite{LiNoise2026}, whereas
Eq.~\eqref{eq:info-stronger-coherent} holds for each receiver under
arbitrary CPTP imperfections.

For the Bell input, let $E_i^{\mathrm{auth}}$ denote the Stinespring
complement of $\mathcal N_{i,a}$, including the noise environments.
Since $I(R:B_i)+I(R:E_i^{\mathrm{auth}})=2$, the same bound yields
\begin{align}
 I(R:B_i)&\geq2-\kappa(e_i^{\mathrm B}),\nonumber\\
 I(R:E_i^{\mathrm{auth}})&\leq\kappa(e_i^{\mathrm B}).
 \label{eq:info-decoupling-bound}
\end{align}

\subsection{Reference--signal correlations and key independence}

While Eq.~\eqref{eq:info-decoupling-bound} concerns the Bell input,
Proposition~\ref{prop:individual_concealment} also constrains the
reference--signal correlations for arbitrary logical inputs.
Let $\omega_{RS_i}^{\mathrm{sig}}=(\operatorname{id}_R\otimes\mathcal S_{i,a})
(|\Psi_\rho\rangle\langle\Psi_\rho|)$,
$d_i=\min_{k\ne i}\sqrt{1-f_k}$, and
\begin{equation}
 g(e)=2e+(1+e)h_2\!\left(\frac{e}{1+e}\right),
 \qquad 0\leq e\leq1.
 \label{eq:info-continuity-function}
\end{equation}
The distances from $\omega_{RS_i}^{\mathrm{sig}}$ to
$\rho^{\mathsf T}\otimes\tau_i$ and $\rho^{\mathsf T}\otimes\tau_i^\star$
are at most $\epsilon_i$ and $d_i$, respectively, by
Eqs.~\eqref{eq:exact-concealment-choi} and~\eqref{eq:individual_concealment}.
Both product states have conditional entropy $S(\rho)$. Applying the
conditional-entropy continuity bound~\cite{Winter2016} gives
\begin{align}
 I(R:S_i)_{\omega^{\mathrm{sig}}}
 &\leq\min\{2S(\rho),g(\epsilon_i),g(d_i)\}\nonumber\\
 &\leq\min\bigl\{2S(\rho),g(\varepsilon_{\mathrm{sec}}),\nonumber\\
 &\hspace{3.5em}g(\sqrt{\varepsilon_{\mathrm{rec}}^{\mathrm{phys}}})\bigr\}.
 \label{eq:info-signal-mutual-bound}
\end{align}
In contrast to these accuracy-dependent bounds, the key in the
local-encoder architecture of Eq.~\eqref{eq:actual-encoded-channel}
remains exactly input independent. Before transmission, tracing out $AS$
in Eq.~\eqref{eq:actual-encoded-channel} gives
\begin{equation}
 \omega_{RN}^{\mathrm{key}}=\rho^{\mathsf T}\otimes
 \operatorname{Tr}_S\omega_{a,SN},\qquad
 I(R:N)_{\omega^{\mathrm{key}}}=0.
 \label{eq:info-key-independent}
\end{equation}
This independence persists under input-independent local transmission
noise, although the key marginal may change. The distinction between
architectural key independence and accuracy-dependent signal concealment
also holds when physical operations populate states outside the code.

\section{Approximate encrypted cloning with finite-energy GKP states}
\label{sec:gkp-realization}

We now specialize the code-space framework of Sec.~\ref{subsec:approximate-physical-implementation} to the square-lattice GKP code. Finite-energy regularization makes the grid states nonorthogonal, and physical displacements need not preserve their span. The direct construction retains both effects. Active error correction is not included~\cite{TerhalConradVuillot2020,Sivak2023}.

\subsection{Finite-energy GKP encoding}

Each oscillator has $[\hat q,\hat p]=i$ and
$\hat n=(\hat q^2+\hat p^2-1)/2$. The ideal square-lattice code has
stabilizers $e^{2i\sqrt{\pi}\hat q}$ and $e^{-2i\sqrt{\pi}\hat p}$,
with position grids $r_{s,\mu}=(2s+\mu)\sqrt{\pi}$,
$s\in\mathbb Z$, $\mu=0,1$. Applying $e^{-t\hat n}$, with
$t=\Delta^2>0$, produces normalizable finite-energy states
\cite{Matsuura2020,royer2020stabilization,tzitrin2020approximate}. Mehler's formula~\cite{DLMF_Mehler} gives
\begin{align}
 K_\Delta(q,r)&=\langle q|e^{-t\hat n}|r\rangle\nonumber\\
 &=\frac{e^{t/2}}{\sqrt{2\pi\sinh t}}
 \exp\!\left[-\frac{(q^2+r^2)\cosh t-2qr}{2\sinh t}\right].
 \label{eq:gkp-mehler-kernel}
\end{align}
The regularized and normalized wave functions are
\begin{align}
 g_{\mu,\Delta}(q)&=\sum_{s\in\mathbb Z}K_\Delta(q,r_{s,\mu}),\nonumber\\
 f_{\mu,\Delta}(q)&=g_{\mu,\Delta}(q)/\|g_{\mu,\Delta}\|_2.
 \label{eq:gkp-finite-energy-wavefunctions}
\end{align}
Here $\|\cdot\|_2$ is the wave-function norm. For
$F_\Delta=\sum_{\mu=0}^1|f_{\mu,\Delta}\rangle\langle\mu|_L$,
the Gram matrix is
\begin{align}
 G_\Delta&=F_\Delta^\dagger F_\Delta=
 \begin{pmatrix}1&s_\Delta\\s_\Delta&1\end{pmatrix},\nonumber\\
 s_\Delta&=\langle f_{0,\Delta}|f_{1,\Delta}\rangle\in(0,1).
 \label{eq:gkp-gram-matrix}
\end{align}
Positivity of the kernel gives $s_\Delta>0$, while injectivity of
$e^{-t\hat n}$ on the two independent grid distributions gives
$s_\Delta<1$. Symmetric orthonormalization therefore defines the
isometry in Eq.~\eqref{eq:approximate-embedding},
\begin{equation}
 W_\Delta=F_\Delta G_\Delta^{-1/2},\qquad
 P_\Delta=W_\Delta W_\Delta^\dagger.
 \label{eq:gkp-code-isometry}
\end{equation}
The physical benchmarks in Eqs.~\eqref{eq:target-recovery-channel}
and~\eqref{eq:target-signal-state} are consequently the embedding
$X\mapsto W_\Delta XW_\Delta^\dagger$ and $\tau_i=P_\Delta/2$.

Define the physical displacement operators
$X=e^{-i\sqrt{\pi}\hat p}$ and $Z=e^{i\sqrt{\pi}\hat q}$, and write
$D_{(k,l)}=X^kZ^l$ for integers $k,l$.
On the ideal grid they implement $P_{(k,l)}^L=\sigma_1^k\sigma_3^l$,
but at finite energy they need not preserve the code envelope.
The Gaussian lattice-sum analysis in
Appendix~\ref{app:gkp-moment-limit} establishes
$G_\Delta\to I_L$ and
$W_\Delta^\dagger D_{(k,l)}W_\Delta\to P_{(k,l)}^L$
for every fixed $(k,l)$ as $\Delta\downarrow0$. Unitarity then gives
\begin{equation}
 \|D_{(k,l)}W_\Delta-W_\Delta P_{(k,l)}^L\|_\infty\to0.
 \label{eq:shared-displacement-limit}
\end{equation}
Thus the physical displacements approach their ideal logical
actions on the code, even though the ideal grid distributions
themselves are not normalizable. This limit will be used in the
direct realization below and in the Gaussian optical realization
of Sec.~\ref{sec:gaussian-optical}.

We now specify a physical realization in which both recovery and
concealment can depart from their ideal values. It uses raw
regularized signal--key Bell pairs and implements the original
encoder and decoder as unitary operations on the oscillator space.
This provides a concrete benchmark for the operational criteria of
Secs.~\ref{sec:approximate-framework}--\ref{sec:information-consequences}.
The direct gates are non-Gaussian; their optical synthesis is not
assumed in the channel analysis below. Section~\ref{sec:gaussian-optical}
will instead exploit the exact logical Clifford structure to realize
the ideal protocol with preprepared embedded resources and Gaussian operations. The two constructions share the same code and
transmission model but represent different physical channels.

\subsection{Finite-energy shared resource}

To retain the resource imperfection arising from grid-state
nonorthogonality, we prepare each signal--key pair as
\begin{equation}
 |\Phi_a(\Delta)\rangle=
 \frac{|f_{0,\Delta}\rangle^{\otimes2}+|f_{1,\Delta}\rangle^{\otimes2}}
 {\sqrt{2(1+s_\Delta^2)}}.
 \label{eq:gkp-actual-pair}
\end{equation}
Recent experimental progress in generating entangled
GKP states~\cite{fontbote2026entangled} motivates the
use of such shared resources, although preparing the
specific state in Eq.~(68) remains a separate
experimental requirement. The resource in Eq.~\eqref{eq:actual-encoded-channel} is
$\omega_{a,SN}=|\Omega_a(\Delta,m)\rangle\langle\Omega_a(\Delta,m)|$,
where $|\Omega_a(\Delta,m)\rangle=\bigotimes_{j=1}^m
|\Phi_a(\Delta)\rangle_{S_jN_j}$.
Since $W_\Delta^\dagger F_\Delta=G_\Delta^{1/2}$ is real symmetric,
its pair coefficient matrix in orthonormal code coordinates is
\begin{align}
 |\Phi_a(\Delta)\rangle&=(W_\Delta\otimes W_\Delta)
 \sum_{\mu,\nu=0}^1(R_\Delta)_{\mu\nu}|\mu\nu\rangle,\nonumber\\
 R_\Delta&=G_\Delta\big/\sqrt{2(1+s_\Delta^2)}.
 \label{eq:gkp-resource-coefficients}
\end{align}
Unlike the embedded ideal pair, whose coefficient matrix is
$I_L/\sqrt{2}$, this resource is not maximally entangled for
$s_\Delta>0$.

The resource is now fixed; the remaining ingredient is its physical transformation.
\subsection{Direct physical encoding and decoding}

The physical displacements $X=e^{-i\sqrt{\pi}\hat p}$ and
$Z=e^{i\sqrt{\pi}\hat q}$ are unitary but not Hermitian on the
oscillator space. To extend Eq.~\eqref{eq:ideal-encoder} unitarily,
we use $\operatorname{Herm}(B)=(B+B^\dagger)/2$ and set
\begin{equation}
 U_a(m)=e^{-i\frac{\pi}{4}\operatorname{Herm}(X^{\otimes(m+1)})}
 e^{-i\frac{\pi}{4}\operatorname{Herm}(Z^{\otimes(m+1)})}.
 \label{eq:gkp-physical-encoder}
\end{equation}
Here $X,Z$ denote physical displacements and $\sigma_\nu$ logical
Pauli operators. The bounded self-adjoint generators act on $AS$.
The Jacobi--Anger expansion~\cite{DLMFJacobiAnger} gives
\begin{align}
 U_a(m)&=\sum_{k,l\in\mathbb Z}a_{kl}(X^kZ^l)^{\otimes(m+1)},\nonumber\\
 a_{kl}&=(-i)^{k+l}J_k(\pi/4)J_l(\pi/4),
 \label{eq:gkp-encoder-expansion}
\end{align}
where $J_k$ denotes the Bessel function of the first kind. The
series converges absolutely in operator norm.

For the decoder, let $\Pi_{\nu,\Delta}^{(i)}$ project onto
$|\Phi_{\nu,\Delta}\rangle=(W_\Delta\otimes W_\Delta)
(\sigma_\nu\otimes I_L)|\Phi^+\rangle$ on $S_iN_i$, and define
$\Pi_{\perp,\Delta}^{(i)}=I_{S_iN_i}-\sum_{\nu=0}^3\Pi_{\nu,\Delta}^{(i)}$.
The physical counterparts of the corrections in
Eq.~\eqref{eq:ideal-decoder} are
\begin{align}
 C_0&=I,\quad C_\nu=i e^{-i\frac{\pi}{2}\operatorname{Herm}(B_\nu)}
 \quad(\nu=1,2,3),\nonumber\\
 B_1&=X^{-1},\quad B_2=iZX^{-1},\quad B_3=Z.
 \label{eq:gkp-physical-corrections}
\end{align}
With the phases of Eq.~\eqref{eq:ideal-phases}, the decoder on $B_i$ is
\begin{align}
 V_{i,a}(\Delta,m)&=\sum_{\nu=0}^3\chi_\nu^*\Pi_{\nu,\Delta}^{(i)}
 \otimes\bigotimes_{j\ne i}(C_\nu)_{N_j}\nonumber\\
 &\quad+\Pi_{\perp,\Delta}^{(i)}\otimes I_{N_{\bar i}}.
 \label{eq:gkp-physical-decoder}
\end{align}
Here $N_{\bar i}$ comprises the unselected keys. The orthogonal
control sectors resolve the identity and all corrections are
unitary; hence the decoder is unitary on the full authorized
space. Retaining the complementary sector ensures trace-preserving
physical recovery without postselection, as required by
Eq.~\eqref{eq:physical-recovery-error}.

The specified physical gates and resource determine the channels to which the Choi characterization applies.
\subsection{Recovery and concealment Choi operators}

The displacement expansion in Eq.~\eqref{eq:gkp-encoder-expansion}
allows evaluation of the two operators in
Eqs.~\eqref{eq:compressed-recovery-choi} and
\eqref{eq:concealment-choi-difference}. For $d=(k_d,l_d)$,
$e=(k_e,l_e)\in\mathbb Z^2$, write $D_d=X^{k_d}Z^{l_d}$,
$a_d=a_{k_dl_d}$ and define
\begin{align}
 M_d&=W_\Delta^\dagger D_dW_\Delta,\nonumber\\
 H_{ed}&=W_\Delta^\dagger D_e^\dagger D_dW_\Delta.
 \label{eq:gkp-displacement-overlaps}
\end{align}
The Weyl relation $XZ=-ZX$ implies
\begin{equation}
 H_{ed}=(-1)^{l_e(k_d-k_e)}M_{(k_d-k_e,l_d-l_e)}.
 \label{eq:gkp-cross-displacement}
\end{equation}
In general $H_{ed}\ne M_e^\dagger M_d$: the latter inserts an
intermediate code projection. The Gaussian lattice sums and
branch contractions are given in Appendix~\ref{app:gkp-displacement-calculations}.

For branch $d$, the selected-pair Bell amplitude and unselected-pair
corrected overlap are, respectively,
\begin{equation}
 h_{\nu d}=\frac{1}{\sqrt{2}}\operatorname{Tr}
 (\sigma_\nu^\dagger M_dR_\Delta),
 \label{eq:gkp-bell-amplitude}
\end{equation}
\begin{align}
 T_{ed}^{\mu\nu}&=\operatorname{Tr}
 [R_\Delta^\dagger H_{ed}R_\Delta B_{\mu\nu}^{\mathsf T}],\nonumber\\
 B_{\mu\nu}&=W_\Delta^\dagger C_\mu^\dagger C_\nu W_\Delta.
 \label{eq:gkp-correction-overlap}
\end{align}
The product resource gives the branch-pair weight
\begin{equation}
 w_{ed}^{\mu\nu}=a_da_e^*\chi_\nu^*\chi_\mu
 h_{\nu d}h_{\mu e}^*(T_{ed}^{\mu\nu})^{m-1}.
 \label{eq:gkp-recovery-branch-weight}
\end{equation}
For the Bell input, tracing out the input mode gives
$H_{ed}^{\mathsf T}/2$, while tracing the selected key on the
Bell sectors gives $\sigma_\nu\sigma_\mu^\dagger/2$ in code
coordinates. Before loss, the selected key is supported on its
code, so the complementary sector has no contribution to the
compressed recovered signal. Thus
\begin{equation}
 J_i^{\mathrm{rec}}(\Delta,m)=\frac14\sum_{d,e}\sum_{\mu,\nu=0}^3
 w_{ed}^{\mu\nu}H_{ed}^{\mathsf T}\otimes\sigma_\nu\sigma_\mu^\dagger.
 \label{eq:gkp-recovery-choi}
\end{equation}
Its trace is retained in the optimization of
Eq.~\eqref{eq:exact-recovery-bloch-minimum}; the corresponding
coefficients are given by Eq.~\eqref{eq:gkp-recovery-coefficients}.

For concealment, the full oscillator output is required. The
single-mode resource marginal is
\begin{equation}
 \sigma_\Delta=W_\Delta R_\Delta R_\Delta^\dagger W_\Delta^\dagger,
 \label{eq:gkp-resource-signal-marginal}
\end{equation}
and $t_{ed}=\operatorname{Tr}(R_\Delta R_\Delta^\dagger H_{ed})$.
Tracing out all registers except $RS_i$ gives
\begin{align}
 J_{\mathcal S_{i,a}}(\Delta,m)&=\frac12\sum_{d,e}
 a_da_e^*(t_{ed})^{m-1}\nonumber\\
 &\quad\times H_{ed}^{\mathsf T}\otimes D_d\sigma_\Delta D_e^\dagger.
 \label{eq:gkp-signal-choi}
\end{align}
This operator has unit trace, and its difference from the ideal
benchmark is
\begin{equation}
 A_i(\Delta,m)=J_{\mathcal S_{i,a}}(\Delta,m)
 -\frac{I_R}{2}\otimes\frac{P_\Delta}{2}.
 \label{eq:gkp-signal-choi-difference}
\end{equation}
Theorem~\ref{thm:choi-characterization} and
Proposition~\ref{prop:choi-performance-bounds} then give the
concealment optimization and its bounds. Permutation symmetry
of the resource and encoder, together with covariance of the
decoders under pair permutations, makes both operational errors
independent of $i$ in this construction.

\subsection{Convergence to the ideal protocol}
\label{subsec:gkp-ideal-limit}

The finite-energy construction must approach both ideal channel
identities, not merely the recovery fidelity. Since ideal grid
states are nonnormalizable, convergence is defined relative to
the embedded ideal channels at the same $\Delta$.

\begin{theorem}[Operational convergence at fixed $m$]
\label{thm:gkp-ideal-convergence}
Fix $m\geq2$ and consider the lossless GKP implementation specified
by Eqs.~\eqref{eq:gkp-actual-pair}, \eqref{eq:gkp-physical-encoder}
and~\eqref{eq:gkp-physical-decoder}. For every receiver $i$, as
$\Delta\downarrow0$,
\begin{align}
 \|J_i^{\mathrm{rec}}(\Delta,m)-|\Phi^+\rangle\langle\Phi^+|\|_1
 &\longrightarrow0,
 \label{eq:gkp-ideal-recovery-limit}\\
 \left\|J_{\mathcal S_{i,a}}(\Delta,m)-\frac{I_R}{2}\otimes\frac{P_\Delta}{2}\right\|_1
 &\longrightarrow0.
 \label{eq:gkp-ideal-concealment-limit}
\end{align}
Consequently,
\begin{equation}
 F_{\mathrm{rec}}^{\mathrm{wc}}(\Delta,m)\longrightarrow1,\qquad
 \varepsilon_{\mathrm{sec}}(\Delta,m)\longrightarrow0.
 \label{eq:gkp-ideal-performance-limit}
\end{equation}
\end{theorem}

\begin{proof}---
The fixed-displacement limit derived in
Appendix~\ref{app:gkp-moment-limit} gives $G_\Delta\to I_L$ and
$M_{(k,l)}\to\sigma_1^k\sigma_3^l$ for each fixed $(k,l)$.
Writing $P_d^{L}=\sigma_1^{k_d}\sigma_3^{l_d}$, unitarity implies
\begin{align*}
 &(D_dW_\Delta-W_\Delta P_d^{L})^\dagger
 (D_dW_\Delta-W_\Delta P_d^{L})\\
 &\quad=2I_L-M_d^\dagger P_d^{L}-(P_d^{L})^\dagger M_d\longrightarrow0.
\end{align*}
Thus each fixed physical displacement approaches its embedded
logical action in operator norm on the code. Absolute summability
of Eq.~\eqref{eq:gkp-encoder-expansion} and of the analogous
correction expansions extends this convergence to the encoder
and corrections for fixed $m$. The encoded Bell projectors
intertwine exactly with the logical projectors on the code, and
$R_\Delta\to I_L/\sqrt{2}$. The encoded and decoded Bell-input
vectors therefore approach their $W_\Delta$-embedded ideal
counterparts in norm. Contractivity of trace distance under partial
trace and code compression, together with
Eqs.~\eqref{eq:ideal-reference-recovery} and
\eqref{eq:ideal-signal-replacement}, proves the two Choi limits.
The corresponding branchwise derivation is given in
Appendix~\ref{app:gkp-ideal-proof}.

By Eq.~\eqref{eq:recovery-fidelity-choi} and
$\|v_\rho\|^2=\operatorname{Tr}(\rho^2)/2\leq1/2$,
\begin{equation*}
 1-F_i(\Psi_\rho)\leq2\|J_i^{\mathrm{rec}}-|\Phi^+\rangle\langle\Phi^+|\|_1.
\end{equation*}
Similarly, Eq.~\eqref{eq:exact-concealment-choi} gives
$\epsilon_i\leq\|A_i\|_1$. Both estimates are uniform over logical
inputs, and $m$ is finite. This proves
Eq.~\eqref{eq:gkp-ideal-performance-limit}.
\end{proof}

By Corollary~\ref{cor:approximate-cloning-certification}, for every
fixed $m$ and positive tolerances there exists $\Delta_0>0$ such
that all $0<\Delta<\Delta_0$ satisfy
Definition~\ref{def:approximate-encrypted-cloning} with the logical
extraction channel of Eq.~\eqref{eq:info-auxiliary-map}. This is a
fixed-$m$ result; it does not specify a rate of convergence or
performance at fixed finite energy.

\subsection{Lossless finite-energy performance}
\label{subsec:gkp-lossless-numerics}

We evaluate the lossless protocol at finite $\Delta$ and $m$ using
Eqs.~\eqref{eq:gkp-recovery-choi} and~\eqref{eq:gkp-signal-choi}.
In addition to the two operational errors, we compute the coherent
information of the recovered channel. In the finite oscillator
representation, its normalized full Choi state $J_i^{\mathrm{out}}$
gives
\begin{equation}
 I_c(I_L/2,\mathcal T_{i,a})=
 S(\operatorname{Tr}_R J_i^{\mathrm{out}})-S(J_i^{\mathrm{out}}),
 \label{eq:gkp-perf-direct-ic}
\end{equation}
including the output outside the code. By data processing, this
lower-bounds $I_c(I_L/2,\mathcal N_{i,a})$. The full Choi contraction
and cutoff comparisons are described in Appendix~\ref{app:gkp-numerical-loss}.

Figure~\ref{fig:gkp-performance-delta} compares the three operational quantities on the sampled grid $\Delta=0.10,0.12,\ldots,0.30$ for $m=2,3,4$. Panel (a) shows that recovery deteriorates with increasing $\Delta$ and $m$: at $\Delta=0.20$, the worst-case fidelity decreases from $0.966$ to $0.917$ as $m$ increases from $2$ to $4$. Panel (b) shows the corresponding increase in the estimated concealment error, from $0.0125$ to $0.0194$ at the same parameter values. Panel (c) compares the directly evaluated coherent information with the recovery-based lower bound of Proposition~\ref{prop:recovery-coherent-information}. At $\Delta=0.30$, the coherent information is $0.370$, $0.094$ and $-0.121$ bits for $m=2,3,4$, respectively. A negative value at this input does not establish vanishing quantum capacity. The three panels quantify finite-energy imperfections that are absent in the fixed-$m$ ideal limit of Theorem~\ref{thm:gkp-ideal-convergence}. We next formulate the delivered channels under transmission loss.

\begin{figure*}[t]
\centering
\includegraphics[width=0.9\textwidth]{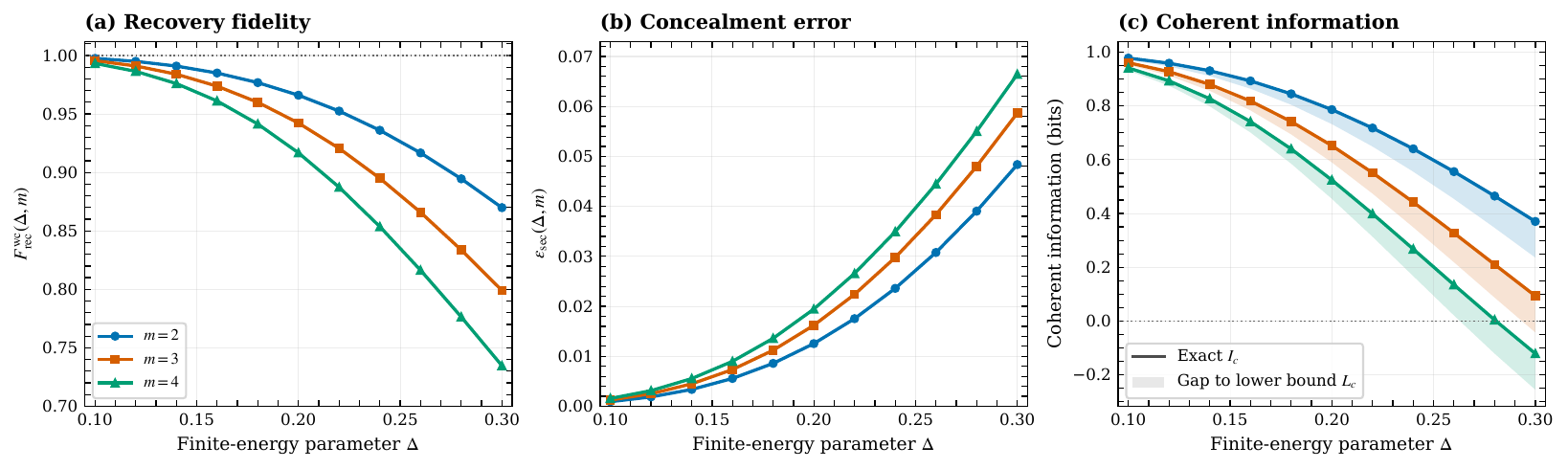}
\caption{\footnotesize Lossless performance of the direct finite-energy GKP realization for $m=2,3,4$ signal--key pairs. (a) Worst-case reference-preserving recovery fidelity. (b) Individual-signal concealment error relative to $P_\Delta/2$, with markers denoting midpoints of finite-model witness intervals. (c) Coherent information of the recovered physical channel at $I_L/2$; shading indicates the gap to its recovery-based lower bound $L_{\mathrm c}$. Markers denote evaluated points and lines guide the eye.}
\label{fig:gkp-performance-delta}
\end{figure*}

\subsection{Optical transmission and loss formalism}
\label{subsec:gkp-loss-model}

Finite-energy regularization and transmission loss affect recovery
through distinct mechanisms. To quantify their combined effect, we
apply independent single-mode pure-loss channels after encoding.
For photon-number transmissivity $\eta\in[0,1]$,
\cite{IvanSabapathySimon2011}
\begin{align}
 \mathcal L_\eta(Y)&=\sum_{\ell\geq0}E_\ell(\eta)Y E_\ell^\dagger(\eta),\nonumber\\
 E_\ell(\eta)|n\rangle&=\sqrt{\binom n\ell}(1-\eta)^{\ell/2}
 \eta^{(n-\ell)/2}|n-\ell\rangle,
 \quad n\geq\ell.
 \label{eq:gkp-loss-channel}
\end{align}
The Kraus action vanishes for $n<\ell$; endpoints are defined by
continuity. Each mode couples to an independent vacuum environment.
We set $\eta=10^{-\alpha d_{\mathrm{link}}/10}$, with
$\alpha=0.20\,\mathrm{dB/km}$ and $d_{\mathrm{link}}$ in kilometers.
The three transmission scenarios are
\begin{equation}
 (\eta_S,\eta_N)=\begin{cases}
 (\eta,1),&\text{signal loss},\\
 (1,\eta),&\text{key loss},\\
 (\eta,\eta),&\text{joint loss}.
 \end{cases}
 \label{eq:gkp-loss-scenarios}
\end{equation}

These loss scenarios define a common channel model for both physical realizations.

With the same decoder in each scenario, the delivered authorized
and recovered channels are
\begin{align}
 \mathcal N_{i,a}^{(\eta_S,\eta_N)}&=
 (\mathcal L_{\eta_S}\otimes\mathcal L_{\eta_N}^{\otimes m})
 \circ\mathcal N_{i,a},\nonumber\\
 \mathcal T_{i,a}^{(\eta_S,\eta_N)}&=\mathcal D_{i,a}\circ
 \mathcal N_{i,a}^{(\eta_S,\eta_N)}.
 \label{eq:gkp-loss-recovered-map}
\end{align}
Loss on the unselected signals disappears upon partial trace.
Compressing the full recovered Choi state of
Eq.~\eqref{eq:gkp-loss-full-recovery-choi} gives
\begin{align}
 J_i^{\mathrm{rec}}(\eta_S,\eta_N)&=(I_R\otimes W_\Delta^\dagger)
 J_i^{\mathrm{out}}(\eta_S,\eta_N)\nonumber\\
 &\quad\times(I_R\otimes W_\Delta).
 \label{eq:gkp-loss-compressed-recovery-choi}
\end{align}
Unlike the lossless case, the complementary control sector can
now contribute to the code-compressed output when the selected
key leaks but the selected signal remains in the code. We retain
its contribution and apply the recovery optimization without
renormalization. Proposition~\ref{prop:recovery-coherent-information}
gives the lower bound at $I_L/2$,
\begin{align}
 L_{\mathrm c}&=1-\kappa(\varepsilon_{\mathrm{rec}}^{\mathrm{phys}}),\nonumber\\
 \varepsilon_{\mathrm{rec}}^{\mathrm{phys}}&=
 1-F_{\mathrm{rec}}^{\mathrm{wc}}(\eta_S,\eta_N),
 \label{eq:gkp-loss-coherent-lower-bound}
\end{align}
for both the recovered and authorized channels.

The distinction between recovery and concealment is particularly
clear under loss. The received individual-signal channel is
$\mathcal L_{\eta_S}\circ\mathcal S_{i,a}$, irrespective of key loss.
To separate leakage of input information from attenuation of the
benchmark itself, we compare it with the replacement state
$\tau_\Delta^{(\eta_S)}=\mathcal L_{\eta_S}(P_\Delta/2)$, giving
\begin{equation}
 A_i^{(\eta_S)}=(\operatorname{id}_R\otimes\mathcal L_{\eta_S})
 A_i(\Delta,m).
 \label{eq:gkp-loss-matched-difference}
\end{equation}
Define the corresponding loss-matched error
\begin{equation*}
 \varepsilon_{\mathrm{sec}}^{\mathrm{matched}}(\eta_S)
 =\frac12\max_i\|\mathcal L_{\eta_S}\circ\mathcal S_{i,a}
 -\mathcal C_{\tau_\Delta^{(\eta_S)}}\|_\diamond.
\end{equation*}
Diamond-norm contractivity under postprocessing implies
\begin{equation}
 \varepsilon_{\mathrm{sec}}^{\mathrm{matched}}(\eta_S)
 \leq\varepsilon_{\mathrm{sec}}(\Delta,m).
 \label{eq:gkp-loss-contractivity}
\end{equation}
Hence key-only loss leaves concealment unchanged, and signal-only
and joint loss give identical matched errors at equal $\eta_S$.
At $\eta_S=0$, the received signal is a fixed vacuum state and
the matched error vanishes. These guarantees concern received
individual signals, not the loss environments.

\subsection{Numerical performance under optical attenuation}
\label{subsec:gkp-propagation-loss}

The lossless results in Fig.~\ref{fig:gkp-performance-delta}
show that decreasing $\Delta$ improves recovery. To test whether
this ordering survives attenuation for the prescribed decoder,
we evaluate the delivered channels of
Eq.~\eqref{eq:gkp-loss-recovered-map} for $m=2,3,4$,
$\Delta=0.10,0.20$, and distances from $0$ to $0.5$ km
in steps of $0.05$ km. The finite-Fock implementation and its
numerical checks are described in Appendix~\ref{app:gkp-numerical-loss}.
These results concern the direct physical decoder, without any
loss-dependent redesign or optimization.

\begin{figure*}[t]
\centering
\includegraphics[width=0.85\textwidth]{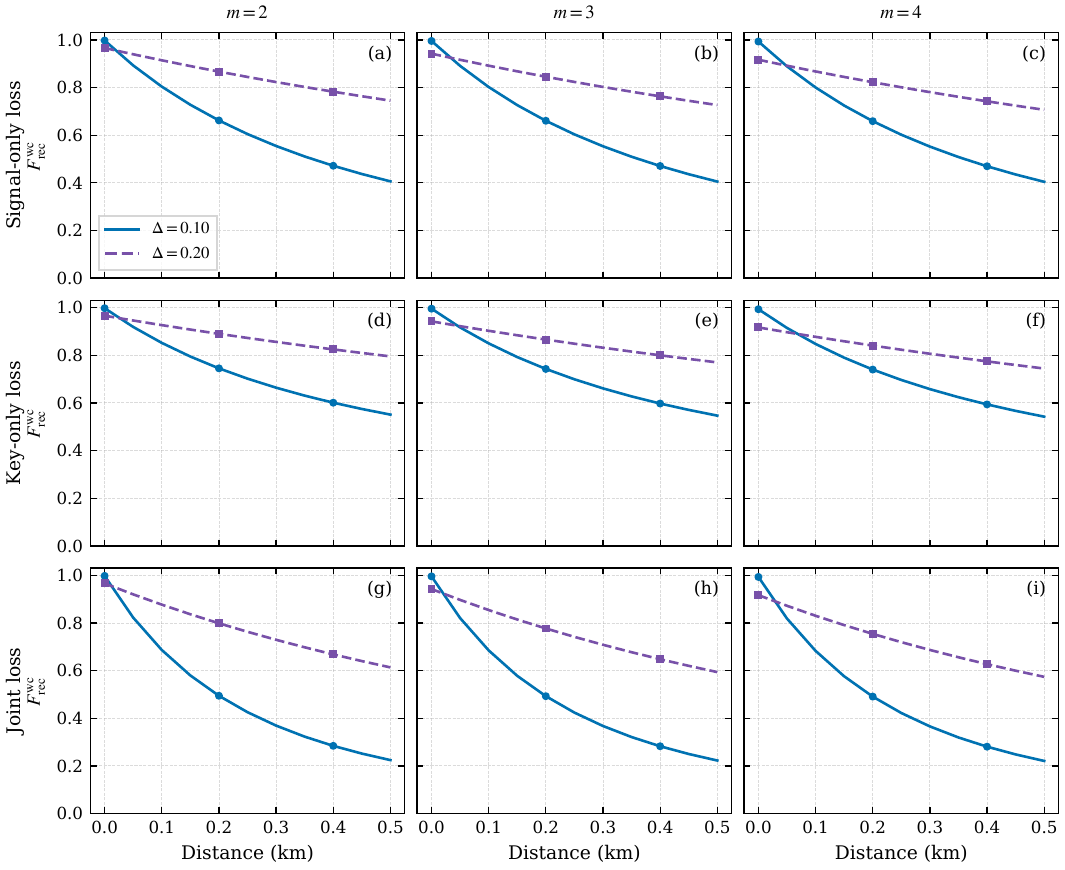}
\caption{\footnotesize Worst-case reference-preserving recovery fidelity of the
direct realization under transmission loss. Rows correspond to
signal-only, key-only and joint loss; columns correspond to
$m=2,3,4$. The two curves in each panel represent
$\Delta=0.10$ and $0.20$, with the same decoder as in the lossless
calculation. The distance grid is $0$--$0.5$ km in $0.05$ km steps.}
\label{fig:gkp-recovery-distance}
\end{figure*}

Figure~\ref{fig:gkp-recovery-distance} shows recovery for the three
loss scenarios of Eq.~\eqref{eq:gkp-loss-scenarios}.
Although $\Delta=0.10$ gives better lossless recovery than
$\Delta=0.20$, this ordering can reverse under attenuation.
For example, for $m=2$ under joint loss, the lossless fidelities
are $0.9975$ and $0.9660$, respectively, whereas at $100$ m they
are $0.6866$ and $0.8770$. Thus greater accuracy in the ideal
grid approximation does not imply better transmission performance
for this fixed decoder. This reversal can be understood qualitatively from the competing effects of finite-energy regularization and optical attenuation. A smaller $\Delta$ produces narrower grid peaks and a broader envelope, increasing the mean photon number $\bar{n}$. Under pure loss with transmissivity $\eta$, the expected number of lost photons is $(1-\eta)\bar{n}$. Furthermore, attenuation contracts the phase-space lattice and introduces vacuum fluctuations that are more significant relative to the narrower grid peaks. These effects can outweigh the improved lossless accuracy for a fixed decoder without loss compensation. This comparison does not establish an optimum
$\Delta$ for a loss-adapted GKP decoder, whose
performance also depends on the recovery
strategy~\cite{hastrup2023loss}.

\begin{figure*}[t]
\centering
\includegraphics[width=0.9\textwidth]{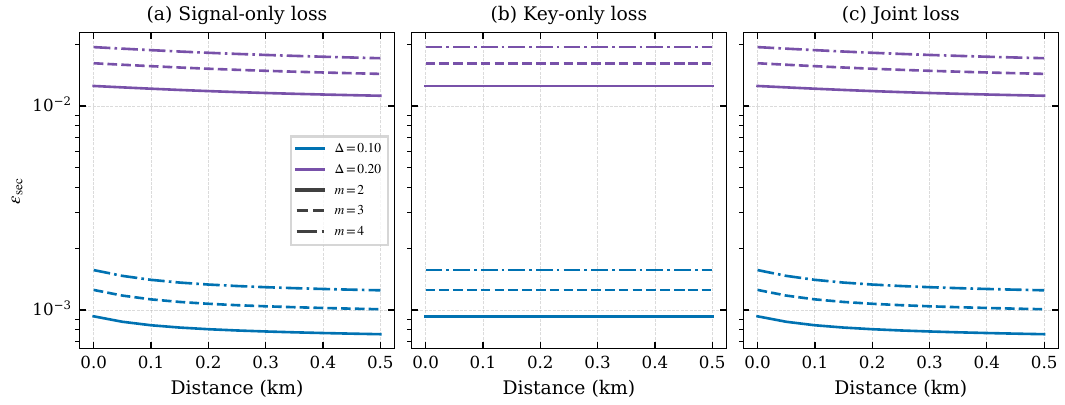}
\caption{\footnotesize Individual-signal concealment error relative to the
loss-matched replacement state, for the direct realization.
The panels represent signal-only, key-only and joint attenuation.
Color distinguishes $\Delta=0.10$ and $0.20$; line style
distinguishes $m=2,3,4$. Curves connect the midpoints of
the finite-model witness intervals on the same distance grid as
Fig.~\ref{fig:gkp-recovery-distance}. The ordinate is logarithmic.}
\label{fig:gkp-concealment-distance}
\end{figure*}

Figure~\ref{fig:gkp-concealment-distance} exhibits the different
behavior of the matched concealment error. As predicted by
Eq.~\eqref{eq:gkp-loss-matched-difference}, key-only attenuation
does not change the received individual-signal channel, and
signal-only and joint attenuation give the same error. For
$m=2$ and $\Delta=0.20$, the witness midpoint decreases from
$0.01254$ without loss to $0.01123$ at $0.5$ km under joint loss,
even as authorized recovery deteriorates. This decrease is
consistent with Eq.~\eqref{eq:gkp-loss-contractivity}; it
does not bound information accessible through the loss environments.

\begin{figure*}[t]
\centering
\includegraphics[width=0.85\textwidth]{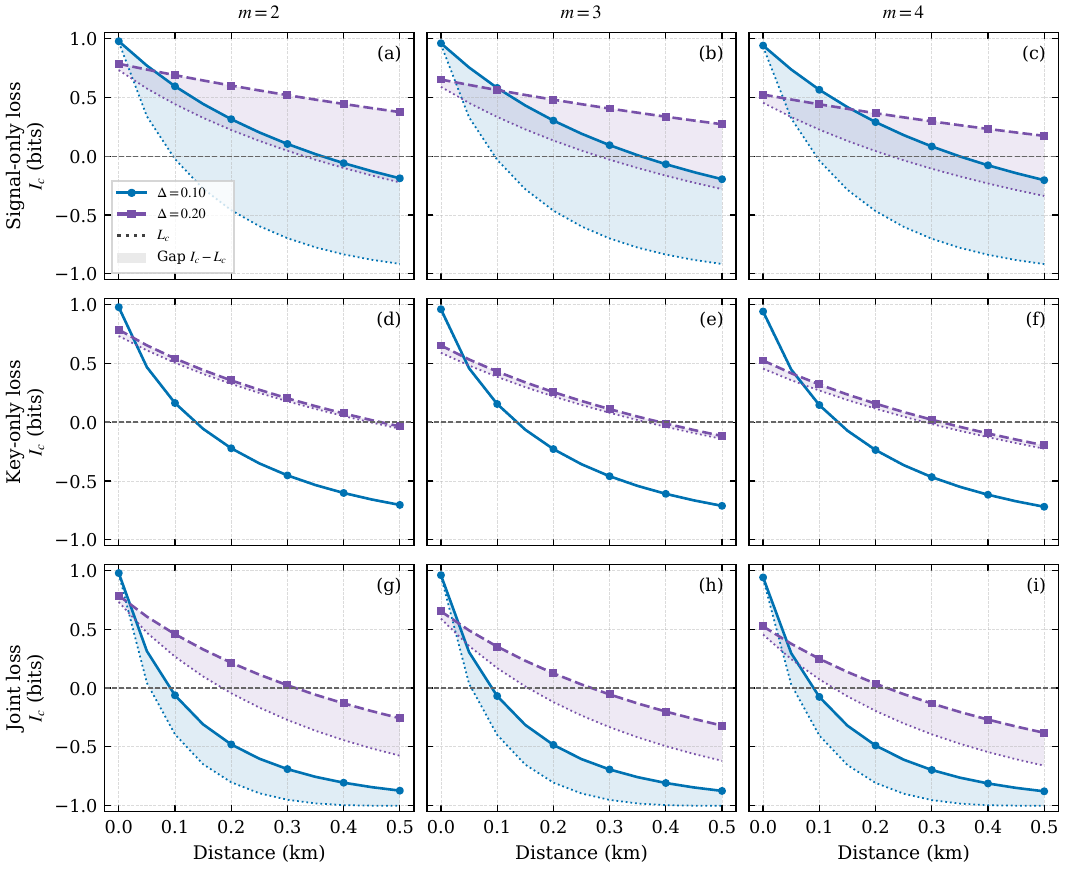}
\caption{\footnotesize Coherent information of the full recovered physical channel
at $I_L/2$ under the same conditions as
Fig.~\ref{fig:gkp-recovery-distance}. Solid and dashed curves give the
direct entropy evaluation for $\Delta=0.10$ and $0.20$;
dotted curves give the recovery-based bound $L_{\mathrm c}$.
Shading represents the gap between the two quantities.
Negative values are retained.}
\label{fig:gkp-coherent-distance}
\end{figure*}

Finally, Fig.~\ref{fig:gkp-coherent-distance} compares the
coherent information of the full recovered physical channel at
$I_L/2$ with its recovery-based lower bound
[Eq.~\eqref{eq:gkp-loss-coherent-lower-bound}].
At $100$ m under joint loss, for $m=2$ and $\Delta=0.20$,
the directly evaluated coherent information is $0.4582$ bits
and the lower bound is $0.2670$ bits. At $\Delta=0.10$ the
coherent information is instead $-0.0615$ bits at the same distance.
This sign change concerns the chosen input, not the capacity
of the optimized channel. The numerical results distinguish
finite-energy accuracy from transmission performance while retaining
the operational separation between recovery and concealment.
They also motivate examining a physically different realization
of the same ideal logical protocol.

\section{Gaussian measurement-based realization}
\label{sec:gaussian-optical}
\label{sec:optical-proof-of-principle}

Section~\ref{sec:gkp-realization} shows that a direct physical lift
of the ideal qubit protocol can have both imperfect recovery and
imperfect concealment, even without transmission loss. Its cosine
gates and coherent Bell-sector controls are also non-Gaussian.
We now ask whether the ideal encrypted-cloning transformation can
be realized by an all-outcome optical circuit without these gates
during processing of the unknown input. We use the same
GKP encoding and loss model, but replace the raw regularized
Bell pairs and direct gates by preprepared embedded logical
stabilizer resources and gate teleportation. The resulting
finite-energy channel is distinct from the direct realization;
in particular it has exact signal-only concealment under the
specified resource assumptions. We first establish the underlying
logical Clifford identities.

The ideal logical encoder and decoder admit Clifford decompositions. We exploit this property through gate teleportation with preprepared GKP stabilizer resources, rather than applying physical Gaussian Clifford lifts directly to finite-energy grid states~\cite{baragiola2019gaussian,tzitrin2020approximate, GottesmanKitaevPreskill2001,Walshe2020,Walshe2021,Bourassa2021}.

\subsection{Exact logical Clifford circuits}
Let $n=m+1$, $S=\operatorname{diag}(1,i)$ in this subsection,
and $C=\prod_{j=1}^{m}\operatorname{CNOT}_{S_j\to A}$.
Conjugation gives $C^\dagger Z_A C=Z^{\otimes n}$.
Up to a global phase, Eq.~\eqref{eq:ideal-encoder} therefore reads
\begin{equation}
 U_0=(H^{\otimes n} C^\dagger S_A C H^{\otimes n})
 C^\dagger S_A C.
 \label{eq:gaussian-clifford-encoder}
\end{equation}
The encoder uses $4m$ CNOT gates, two phase gates and $2n$
Hadamard gates. A Clifford decomposition of the decoder is
also available for every authorized location.
\begin{proposition}[Clifford recovery]
\label{prop:clifford-recovery}
Define the Bell transform $B_i^{\rm Bell}=H_{S_i}\operatorname{CNOT}_{S_i\to N_i}$.
The decoder in Eq.~\eqref{eq:ideal-decoder} is exactly
\begin{align}
 V_{i,0}&=(B_i^{\rm Bell})^\dagger S_{S_i}S_{N_i}
 \operatorname{CZ}_{S_i,N_i}\nonumber\\
 &\quad\times\prod_{j\ne i}
 [\operatorname{CNOT}_{N_i\to N_j}
 \operatorname{CZ}_{S_i,N_j}]B_i^{\rm Bell}.
 \label{eq:gaussian-clifford-decoder}
\end{align}
It requires $2m+1$ two-qubit Clifford gates, two Hadamard
gates and two phase gates, and acts on $S_iN$ only.
\end{proposition}
\begin{proof}---
Write the Bell labels as $(a,b)\in\mathbb Z_2^2$, corresponding
to $X^aZ^b$ up to phase. The Bell transform $B_i^{\rm Bell}$ maps their
projectors to $|b,a\rangle\langle b,a|$. The controlled gates
in Eq.~\eqref{eq:gaussian-clifford-decoder} implement
$X^aZ^b$ on every $N_j$, $j\ne i$. For the $Y$ branch,
$C_{2,0}=-iXZ$, and
$\chi_2^*(-i)^{m-1}=1$. Together with the other phases
in Eq.~\eqref{eq:ideal-phases}, the required diagonal
phase is $\operatorname{diag}(1,i,i,1)$, implemented by
$S_{S_i}S_{N_i}\operatorname{CZ}_{S_i,N_i}$.
Undoing $B_i^{\rm Bell}$ gives Eq.~\eqref{eq:ideal-decoder}.
\end{proof}
The equality with the original decoder ensures the
reference-preserving recovery in Eq.~\eqref{eq:ideal-reference-recovery}.
There is no measurement of the coherent Bell label of $S_iN_i$.

\subsection{Gaussian realization and finite-energy resources}
For ideal square-lattice GKP states, Gaussian representatives of
$H$, $S$, CNOT and CZ are, respectively,
\begin{align}
 &e^{-i\pi\hat n/2},\qquad e^{i\hat q^2/2},\nonumber\\
 &e^{-i\hat q_j\hat p_k},\qquad e^{i\hat q_j\hat q_k}.
 \label{eq:gaussian-gkp-cliffords}
\end{align}
These follow from their action on lattice displacements and
can be implemented by phase rotations, squeezers and linear
interferometers. At finite energy, a direct Gaussian lift need
not preserve the code envelope~\cite{royer2020stabilization,
tzitrin2020approximate,Rojkov2024}. We therefore use gate teleportation with the desired finite-energy
code embedded in the unmeasured resource ports. This is distinct from
the direct physical gate construction in Sec.~\ref{sec:gkp-realization}.

Write $W=W_\Delta$ from Eq.~\eqref{eq:gkp-code-isometry},
and $\mathcal W(M)=WMW^\dagger$. Prepare the following logical
stabilizer states, embedded by $W$ on every mode:
\begin{align}
 |\Gamma_{\rm E}\rangle&=|\Gamma_0\rangle_{R_0ASN},
 \label{eq:gaussian-encoder-resource}\\
 |\Gamma_{{\rm D},i}\rangle&=(I_H\otimes V_{i,0})
 \bigotimes_{j=0}^{m}|\Phi^+\rangle_{H_jT_j},
 \label{eq:gaussian-decoder-resource}
\end{align}
where $|\Gamma_0\rangle$ is Eq.~\eqref{eq:ideal-encoded-state}
with reference labeled $R_0$, and $T_0$ is the recovered
output of the decoder resource. Thus each encoded resource
initially contains $2m+2$ oscillator modes. The output keys
$T_1,\ldots,T_m$ of the decoder resource may be traced out
before use. These states are assumed to be prepared before protocol execution;
in particular their preparation is not assumed Gaussian.
We do not assume that these exact finite-energy multipartite
resources can be generated from independent single-mode GKP
states by Gaussian unitaries alone.
Unlike the raw regularized Bell pairs of
Sec.~\ref{sec:gkp-realization}, their logical Bell pairs are
maximally entangled in the orthonormal $W$ basis.

A balanced beam splitter followed by two homodyne measurements
measures the commuting observables
$\hat Q=\hat q_{\rm in}-\hat q_H$ and
$\hat P=\hat p_{\rm in}+\hat p_H$, with the detector outcomes
rescaled by $\sqrt{2}$. The parity of the nearest integer
to $Q/\sqrt\pi$ and $P/\sqrt\pi$ defines a two-bit
Pauli frame $e=(a,b)$ associated with $P_e=X^aZ^b$.
All four parity outcomes are accepted.
\subsection{Optical encoding and authorized recovery}
\begin{figure*}[!tp]
\centering
\includegraphics[width=0.85\textwidth]{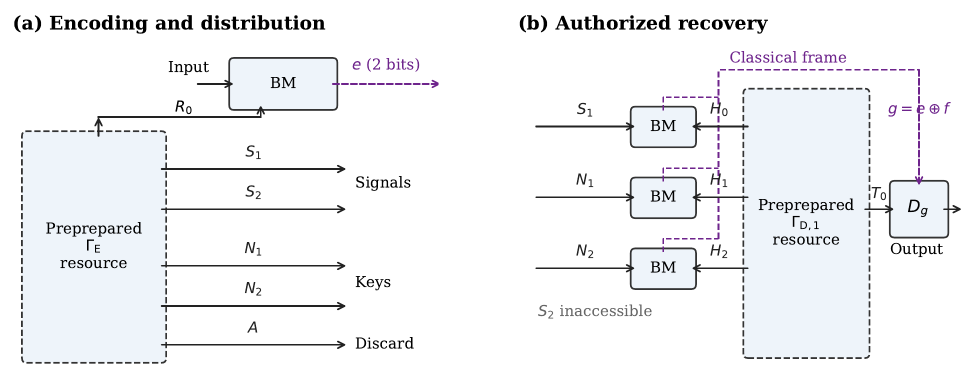}
\caption{\footnotesize All-outcome Gaussian optical construction ($m=2$ shown).
(a) The unknown input and encoder resource port $R_0$ enter a
balanced beam splitter and conjugate homodyne measurements (BM).
The remaining resource modes provide signals and common keys;
$A$ is discarded. (b) The chosen signal and all keys are Bell
measured with the decoder resource ports. The unmeasured output
$T_0$ is displaced according to the combined Pauli frame.
The other signals do not enter the decoder. Each BM accepts
all results. Preprepared non-Gaussian resources are indicated by
dashed boxes; additional modes extend the architecture to arbitrary $m$.}
\label{fig:optical-architecture}
\end{figure*}

First, Bell measure
the unknown optical input (including a possible external
reference) and $R_0$, discard $A$, and distribute the
signals and common keys. Store the encoder frame $e$ for authorized recovery. The continuous
homodyne outcomes are kept private, and the frame is transmitted
to the chosen decoding location via a classical channel.
At location $i$, Bell measure $S_i,N_1,\ldots,N_m$ with the
corresponding ports $H_0,\ldots,H_m$. Since $V_{i,0}$ is
Clifford, conjugation of the product of measured Pauli frames
gives a product Pauli with output label $f$ on $T_0$.
The final frame is $g=e\oplus f$. Apply the physical displacement
\begin{equation}
 D_g=e^{-ia_g\sqrt\pi\hat p}e^{ib_g\sqrt\pi\hat q}
 \label{eq:gaussian-final-displacement}
\end{equation}
to $T_0$. The circuit in Fig.~\ref{fig:optical-architecture}
does not require photon-number measurement during execution,
non-Gaussian gate or postselection. The classical parity
processing is non-linear, but the quantum operations are
Gaussian conditioned on the classical outcomes.

The measurement sequence defines a channel with classical outcomes; its finite-energy action is evaluated next.
\subsection{Finite-energy channels and concealment}\label{subsec:finite-energy-concealment}
Let $\mathcal M_e^\eta$ be the trace-nonincreasing logical
teleportation map with resource $(W\otimes W)|\Phi^+\rangle$,
input $\mathcal L_\eta\circ\mathcal W$, and measured parity $e$.
Here $\mathcal L_\eta$ is the pure-loss channel and
$\sum_e\mathcal M_e^\eta$ is trace preserving.
For a fixed encoder outcome $e$, the distributed state is
the embedded ideal encoding of $\mathcal M_e^1(M)$.
More explicitly, if $F$ stores the two-bit frame, the flagged
encoding before loss and discarding $A$ is
\begin{equation}
 \mathcal E^{\rm G}_F(M)=
 \sum_e \mathcal W^{\otimes(2m+1)}
 \left[\mathcal E_0(\mathcal M_e^1(M))\right]
 \otimes |e\rangle\langle e|_F.
 \label{eq:gaussian-flagged-encoding}
\end{equation}

The authorized subsystem of Sec.~\ref{sec:approximate-framework}
is now enlarged to $B_i^G=S_iNF$, while the individual-signal
channel traces out both $N$ and $F$. Only the authorized
decoder uses this additional classical register.
For $k\neq i$, the signal $S_i$ remains outside $B_k^G$
and hence forms part of the complementary output of the
recovered channel at location $k$, ensuring that
Proposition~2 remains applicable. Proposition~3 likewise
applies since the unconditional measurement and feedforward
procedure defines a CPTP recovery channel.
The ideal replacement identity~\eqref{eq:ideal-signal-replacement}
therefore gives, for every logical operator $M$,

\begin{equation}
 \mathcal S_{i,e}^{\rm G}(M)=
 \operatorname{Tr}[\mathcal M_e^1(M)]\,\mathcal L_{\eta_S}(P_\Delta/2).
 \label{eq:gaussian-signal-branch}
\end{equation}
Summing over $e$, the individual-signal concealment error is
exactly zero relative to the loss-matched replacement, at every
$\Delta>0$ and $\eta_S$, when only the received individual signal
is accessible. Key-only loss leaves it unchanged. This identity
concerns the specified embedded resource, not an arbitrary imperfect
resource preparation.
If the two-bit encoder frame is accessible, the jointly
accessible signal and flag instead leak precisely the
information in the flag channel
$\mathcal F(M)=\sum_e\operatorname{Tr}[\mathcal M_e^1(M)]
|e\rangle\langle e|$. Its replacement is
$\mathcal F(I_L/2)$. The continuous homodyne records are
assumed private; revealing them would require a separate
concealment analysis.

\paragraph{Remark (Role of the classical encoder frame
and robustness of intrinsic concealment).}\label{par:intrinsic-concealment-robustness}

The classical encoder frame is essential for
authorized recovery. Indeed, the unconditioned
teleportation instrument satisfies
$\sum_e \mathcal{M}_e^1(M)
=\operatorname{Tr}(M)I_L/2$,
as shown in Appendix~C. Consequently,
\begin{equation}
\operatorname{Tr}_{F}\mathcal{E}_{F}^{G}(M)
=
\operatorname{Tr}(M)\,
\mathcal{W}^{\otimes(2m+1)}
\left[
\mathcal{E}_0(I_L/2)
\right].
\label{eq:unconditional-gaussian-encoding}
\end{equation}
Thus, in the absence of the encoder frame, the
entire distributed quantum state is input
independent, even under collective access to all
signals and keys. Authorized recovery exploits
correlations between the classical frame and
the distributed quantum registers. The
measurement-based realization therefore implements
a hybrid classical--quantum access structure while
preserving the input independence of the common
quantum key.

More generally, this input independence persists
for arbitrary imperfect, input-independent encoder
resources. Let $\omega_{R_0ASN}$ denote such a
resource and let $\mathcal{M}:LR_0\to K$ be the
CPTP map obtained by averaging over all outcomes
of the local encoder measurement. For any
reference--input state $\rho_{RL}$, the
no-signalling principle gives
\begin{align}
\omega'_{RASN}
&=
\operatorname{Tr}_{K}
\left[
(\operatorname{id}_{RASN}\otimes\mathcal{M})
(\rho_{RL}\otimes\omega_{R_0ASN})
\right]
\nonumber\\
&=
\rho_R\otimes\omega_{ASN},
\end{align}
where $\omega_{ASN}=\operatorname{Tr}_{R_0}
\omega_{R_0ASN}$. Consequently, provided that
the measurement records remain inaccessible to
unauthorized receivers and no outcome-dependent
operation is applied to the distributed registers
before transmission, the individual-signal
channel after independent optical attenuation
satisfies
\begin{equation}
\mathcal{S}_{i}^{G}(M)
=
\operatorname{Tr}(M)\,
\mathcal{L}_{\eta_S}(\omega_{S_i}).
\end{equation}
Hence, the intrinsic concealment error satisfies
$\varepsilon_{\mathrm{sec}}^\star=0$
irrespective of the encoder resource quality.
Resource imperfections may nevertheless affect
authorized recovery and the agreement of the
individual-signal marginal with the prescribed
loss-matched replacement state.

For recovery, define the subnormalized output matrices
\begin{align}
 J_g={}&\sum_{e,\mathbf h:\,e\oplus f(\mathbf h)=g}
 J_{\mathcal D_{i,0}\circ
 (\mathcal M_{h_0}^{\eta_S}\otimes
 \bigotimes_{j=1}^m\mathcal M_{h_j}^{\eta_N})
 \circ\mathcal N_{i,0}\circ\mathcal M_e^1}.
 \label{eq:gaussian-grouped-choi}
\end{align}
The physical recovered Choi state of the unconditional
recovery channel $\mathcal T_i^{\rm G}:L\to T_0$ is
\begin{equation}
 J_i^{\rm G}=\sum_g(I_R\otimes D_gW)J_g
 (I_R\otimes W^\dagger D_g^\dagger).
 \label{eq:gaussian-physical-choi}
\end{equation}
No ideal logical Pauli correction is substituted for $D_g$.
In particular, noise on each transmitted mode is included
before decoding, not commuted through a virtual Pauli frame.
Equations~\eqref{eq:compressed-recovery-choi}
and~\eqref{eq:exact-recovery-bloch-minimum} applied to
Eq.~\eqref{eq:gaussian-physical-choi} give the worst-case
physical fidelity $f_i^{\rm G}$, and
$I_c(I_L/2,\mathcal T_i^{\rm G})=S(\operatorname{Tr}_R J_i^{\rm G})-S(J_i^{\rm G})$.
The output lies in the span of the eight columns of $D_gW$,
so its entropy can be evaluated without a Fock cutoff.
Appendix~\ref{app:gaussian-calculations} gives the instrument
and numerical evaluation.

\begin{proposition}[Lossless Gaussian recovery]
\label{prop:gaussian-convergence}
For every fixed $m\geq2$, the lossless Gaussian
construction satisfies $\lim_{\Delta\to0}f_i^{\rm G}=1$,
$\lim_{\Delta\to0}I_c(I_L/2,\mathcal T_i^{\rm G})=1$,
and has exact individual-signal concealment for each $\Delta>0$.
The public parity-flag concealment error tends to zero.
\end{proposition}
\begin{proof}---
The finite-energy Bell measurement restricted to $W\otimes W$
converges to the ideal Bell projectors: the incorrect modular
parity probability tends to zero in each embedded
Bell state (Appendix~\ref{app:gaussian-calculations}).
Positivity and completeness of the effects then imply
operator-norm convergence on the four-dimensional logical
input. Hence $\mathcal M_e^1\to\mathcal P_e/4$ in diamond norm,
where $\mathcal P_e(M)=P_eMP_e^\dagger$.
For fixed $m$, composition of the finitely many instruments
in Eq.~\eqref{eq:gaussian-grouped-choi}, Clifford Pauli
propagation and Eq.~\eqref{eq:ideal-reference-recovery}
give ideal recovery after logical frame correction.
Equation~\eqref{eq:shared-displacement-limit} gives
$\|D_gW-WP_g\|_\infty\to0$ up to global phase. Thus the
physical recovered channel approaches its $\Delta$-dependent
embedding in diamond distance. Fidelity convergence follows;
the coherent information lies between the fidelity-derived
lower bound of Sec.~\ref{sec:information-consequences} and
one bit. Equation~\eqref{eq:gaussian-signal-branch} proves
concealment, and the limiting instrument outcomes are uniform
independently of the input.
\end{proof}

\subsection{Lossless finite-energy performance}
Table~\ref{tab:gaussian-lossless} reports lossless results
for the code isometry in Eq.~\eqref{eq:gkp-code-isometry}.
For $m=2$, $\Delta=0.30$, the recovery fidelity is $0.8511$
and coherent information is $0.7946$ bits. The corresponding
flag concealment error is approximately $1.2\times10^{-7}$
for all $m$ considered. The physical fidelity is lower than
that of the virtual logically corrected map ($0.9753$ at
this point) because a physical displacement distorts the
finite-energy envelope. Thus logical Clifford equivalence
alone does not justify a physical recovery claim.
\begin{table}[t]
\centering
\caption{Lossless physical recovery for the Gaussian circuit,
conditional on resource availability. Entries are $f_i^{\rm G}$
and $I_c(I_L/2,\mathcal T_i^{\rm G})$ in bits. Symmetry makes
the results independent of $i$. Individual-signal concealment
error is zero.}
\label{tab:gaussian-lossless}
\begin{tabular}{c cc cc cc}
\hline\hline
 &\multicolumn{2}{c}{$m=2$}&\multicolumn{2}{c}{$m=3$}&\multicolumn{2}{c}{$m=4$}\\
$\Delta$ & $f_i$ & $I_c$ & $f_i$ & $I_c$ & $f_i$ & $I_c$\\
\hline
0.10 & .9845 & 1.0000 & .9845 & 1.0000 & .9845 & 1.0000\\
0.20 & .9400 & .9987 & .9399 & .9985 & .9399 & .9982\\
0.30 & .8511 & .7946 & .8458 & .7553 & .8406 & .7186\\
\hline\hline
\end{tabular}
\end{table}

The exact agreement with the prescribed replacement state follows from the ideal embedded encoder resource, whereas intrinsic concealment persists for arbitrary input-independent encoder resources under the conditions established in Sec.~\ref{subsec:finite-energy-concealment}. At $\Delta=0.20$, $m=2$, the lossless physical fidelity is $0.9400$, compared with approximately $0.966$ for the direct construction. The architectures exchange gate complexity for resource preparation complexity and use different shared states; their performance is not a matched-resource comparison. More generally, if the supplied encoder resource differs from the assumed resource by trace distance $\delta_E$, contractivity of the deterministic measurement and routing map bounds the additional half diamond error of the signal channel by $\delta_E$ (including an arbitrary reference). This provides a resource-quality criterion without assuming that a Gaussian lift prepares the target resource. The lossless table suggests a quadratic envelope-distortion contribution at small $\Delta$, but neither a leading coefficient nor a quantitative convergence rate is established by these samples.

\subsection{Performance under transmission loss}
\begin{figure}[t]
\centering
\includegraphics[width=0.9\columnwidth]{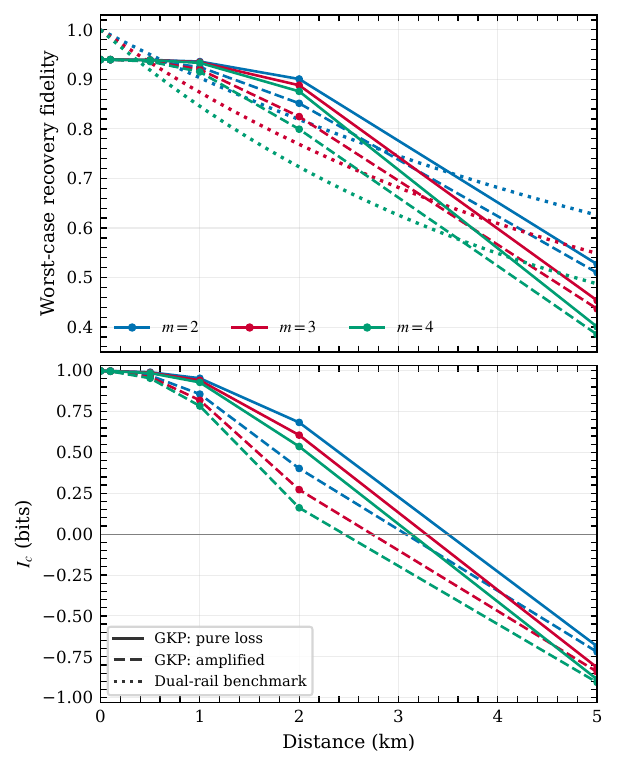}
\caption{\footnotesize Gaussian circuit with equal signal and key attenuation,
$\Delta=0.20$. Solid curves: pure loss; dashed curves:
pure loss followed by quantum-limited amplification to unit
gain. Dotted curves in the upper panel: analytical dual-rail erasure benchmark for the corresponding $m$. All Bell outcomes are retained; resource preparation,
detector inefficiency and memory loss are excluded. Lines
connect computed distances; the displayed range ends at $5$ km.}
\label{fig:gaussian-loss}
\end{figure}

We use the independent pure-loss channels defined in
Sec.~\ref{subsec:gkp-loss-model}, with $\eta=10^{-0.2\ell/10}$
for distance $\ell$ in kilometers.
Figure~\ref{fig:gaussian-loss} shows recovery and coherent
information for joint signal--key attenuation over $0$--$5$ km, retaining the sampled point beyond the zero crossing. At $\Delta=0.20$,
$m=2$ and $\ell=2$ km, signal-only, key-only and joint loss
yield fidelities $0.9267$, $0.9136$ and $0.9007$, respectively,
with coherent information $0.8774$, $0.7727$ and $0.6832$ bits.
For joint loss at 5 km the coherent information is negative
($-0.6864$ bits); this does not establish zero quantum capacity.
Increasing $m$ adds noisy key teleportations;
the performance is not uniform in $m$.
An optional quantum-limited amplifier of gain $1/\eta$
before the Bell measurement removes attenuation but adds noise.
For example, at the joint-loss 2 km point its fidelity and
coherent information are $0.8518$ and $0.4018$, respectively.
Other gain choices and analog syndrome processing
can be optimized~\cite{Fukui2021,Rozpedek2021,
hastrup2023loss}, but are not included here. Related studies have investigated GKP loss correction
and environment-assisted quantum
communication~\cite{hastrup2023loss,passive2025gkp}.

For context, consider a conservative dual-rail erasure benchmark with ideal encoding and decoding, independent carrier losses, and recovery attempted only when all $m+1$ authorized carriers arrive. On any other event the decoder outputs $I_L/2$. Its unconditional recovered channel is depolarizing with identity weight $q=\eta_S\eta_N^m$, and worst-case reference-preserving fidelity $(1+3q)/4$. At $m=2$ and $2$ km with equal attenuation, $\eta=10^{-0.04}$, $q\simeq0.759$ and the fidelity is approximately $0.819$, versus $0.9007$ for the prescribed GKP circuit. This is an achievable erasure-handling baseline, not an upper bound on optimized dual-rail recovery; partial arrival patterns may contain useful information. It does not match energy, mode count or resource preparation costs. At zero distance the dual-rail benchmark is unity, exceeding both finite-energy constructions. The upper panel of Fig.~\ref{fig:gaussian-loss} compares the benchmark over the entire displayed distance range. The first crossover is bracketed by $0.5$ and $1.0$ km for $m=2$, and by $0.1$ and $0.5$ km for $m=3,4$. At $5$ km the benchmark again exceeds all three pure-loss GKP fidelities, so the advantage is restricted to an intermediate distance range. The crossing intervals are inferred from the plotted samples, not independently optimized thresholds. The dual-rail benchmark decreases exponentially with $m+1$ at fixed nonzero distance, whereas the plotted GKP fidelities exhibit a weaker dependence on $m$ over the three evaluated receiver counts. This comparison is specific to the prescribed decoding strategies. Likewise, the direct and measurement-based GKP decoders differ, so their transmission ranges cannot be interpreted as intrinsic code advantages.

\subsection{Experimental resource requirements}
The optical circuit uses $m+2$ balanced beam splitters,
$2m+4$ homodyne measurements and at most two final
quadrature displacements. Pauli-frame propagation uses
$O(m)$ classical binary operations. The complete preprepared
resources contain $4m+4$ modes (or $3m+4$ when the decoder
output keys are discarded beforehand); this mode count is
not a bound on the resource synthesis cost. In contrast,
the direct heralded finite-Fock circuit of
Appendix~\ref{app:heralded-reference} accepts one prescribed
Bell outcome per port and has lossless success
probability at most $2^{-4m-2}d^{-2}$.
Its $m=2$, $\Delta=0.30$, $d=16$ example gives conditional
fidelity $0.7744$, concealment error between approximately
$0.2604$ and $0.2610$, and success probability at most
$3.82\times10^{-6}$. The Gaussian construction has unit
acceptance in the ideal apparatus, conditional on
the resources being supplied. The comparison is between
different finite-energy realizations, not a matched-energy
or end-to-end rate advantage.

Propagating GKP states and integrated optical sources have
been demonstrated~\cite{Konno2024,Larsen2025}; Gaussian
cluster-state architectures provide a route to modular
Clifford teleportation~\cite{Walshe2021,Bourassa2021}.
Recent progress in generating entangled GKP
states~\cite{fontbote2026entangled} and optical
approaches to grid-state preparation~\cite{eaton2019catalysis,
pizzimenti2024gkp,erkilic2026resources,erkilic2026bell}
suggest potential routes towards realizing
the required resources.
However, preparing the exact embedded multimode resources
above with high probability, low optical loss and sufficient
grid quality remains an open engineering problem. Finite-Fock
approximations can in principle be prepared in advance
\cite{FiurasekMassarCerf2003}; convergence as the resource
cutoff increases follows from trace-norm contractivity of
the unconditional measurement and feedforward channel.
Efficient resource factories, multiplexing and GKP repeater
error correction~\cite{Fukui2021,Rozpedek2021} are promising
routes to longer-distance encrypted state distribution.
Neither an efficient resource preparation rate nor a
long-distance threshold is established by the present model.

\section{Discussion and outlook}
\label{sec:conclusion}
We have developed an operational framework for approximate
encrypted quantum cloning that distinguishes authorized
recovery from the concealment of individual encrypted signals.
Using normalized Choi representations, we obtain exact
optimization formulations for worst-case reference-preserving
recovery fidelity and concealment error, accounting for leakage
outside the logical code space. The overlapping access structure
establishes a quantitative relation between authorized recovery
and the intrinsic input dependence of unauthorized signals,
while recovery fidelity provides a lower bound on coherent
information.

The framework is illustrated through two finite-energy GKP
realizations. In the direct non-Gaussian construction, both
recovery and concealment errors vanish in the lossless
infinite-energy limit for fixed $m$. Under attenuation, the
numerical results reveal a nontrivial dependence of recovery
fidelity on the GKP envelope parameter $\Delta$, while
loss-matched concealment improves or remains unchanged by
channel contractivity. These results highlight the distinct
effects of physical imperfections on recovery and confidentiality.

Exploiting the logical Clifford structure of the protocol,
we further develop a measurement-based optical realization
using preprepared non-Gaussian stabilizer resources, Gaussian
operations, and classical feedforward, without postselection
during execution. For the ideal embedded resource, individual
signals exhibit exact concealment at finite energy, provided
the measurement records remain inaccessible to unauthorized
receivers, while lossless recovery approaches the ideal channel
as $\Delta\to0$. 
This provides a concrete physical illustration of
the one-sided recovery--concealment relation
established in Proposition~2. While sufficiently
accurate recovery guarantees small intrinsic
concealment error, imperfect recovery need not
entail imperfect concealment.
The linear operational count is conditional
on resource availability and does not include resource
preparation costs. Appendix~\ref{app:heralded-reference}
examines the execution-stage postselection cost of a finite-Fock
implementation of the direct construction.

Beyond quantum communication, approximate encrypted quantum
cloning may find applications in secure quantum image
processing~\cite{Le2011,Zhang2013}, privacy-preserving distributed
quantum sensing~\cite{Kandirmaz2026,Hassani2025,Alushi2026},
and delegated quantum computation~\cite{Li2024,Drmota2024}.
The measurement-based realization also motivates its integration
into bosonic quantum repeater architectures~
\cite{Fukui2021,Rozpedek2021,Rozpedek2023} and connections with
relativistic quantum information processing~
\cite{HaydenMay2016,Hayden2016CV}.
Efficient resource preparation, loss-tolerant decoding, and
security certification incorporating accessible classical
records remain important directions for future investigation.
The operational criteria established here provide a common
basis for assessing these developments without conflating
imperfect recovery with information leakage.

\section{Acknowledgements}
N.B. would like to thank the Council of Scientific and Industrial Research (CSIR), India for her research, which is documented in the file no. 08/0155(22631)/2025-EMR-I. P. R. acknowledges financial support from the S. N. Bose National Centre for Basic Sciences, Kolkata. 
A.A receives partial support from the DST-FIST Project, funded by the Government of India, under Sanction Order SR/FST/MS-I/2019/41.
ChatGPT (6.2, OpenAI) was used for language refinement, \LaTeX{} formatting and assistance with code and consistency checks. The authors take responsibility for the content, accuracy and scientific integrity of the manuscript.

\section{Data availability}
The code used to obtain the numerical results is available in Ref.~\cite{APPROXENCRYPT2026}. 

\appendix

\section{Mathematical characterization of approximate encrypted cloning}
\label{app:recovery-optimization}

\subsection{Exact minimum}
Suppress the receiver index. If $\mathbf x\in\ker Q$, positivity of
$J_i^{\mathrm{rec}}$ implies $J_i^{\mathrm{rec}}|u_{\mathbf x}\rangle=0$,
so $\mathbf b^{\mathsf T}\mathbf x=0$. Hence $\mathbf b\in\operatorname{ran}Q$.
Let $Q^+$ be the Moore--Penrose pseudoinverse. If $\|Q^+\mathbf b\|_2\leq1$,
the unconstrained least-norm minimizer is feasible and
\begin{equation}
 \mathbf r_*=-Q^+\mathbf b,\qquad f=c-\mathbf b^{\mathsf T}Q^+\mathbf b.
 \label{eq:recovery-interior-minimum}
\end{equation}
All minimizers are the feasible points in $\mathbf r_*+\ker Q$.
Otherwise, the convex problem in Eq.~\eqref{eq:exact-recovery-bloch-minimum}
has an active ball constraint, and its necessary and sufficient
Karush--Kuhn--Tucker conditions are
\begin{align}
 (Q+\lambda I_3)\mathbf r_*&=-\mathbf b,\nonumber\\
 \|\mathbf r_*\|_2&=1,\qquad\lambda>0.
 \label{eq:recovery-boundary-conditions}
\end{align}
Writing $Q=O\operatorname{diag}(q_1,q_2,q_3)O^{\mathsf T}$ and
$\boldsymbol\beta=O^{\mathsf T}\mathbf b$ gives the secular equation
\begin{equation}
 \sum_{j=1}^3\frac{\beta_j^2}{(q_j+\lambda)^2}=1.
 \label{eq:recovery-secular-equation}
\end{equation}
The coefficients $\beta_j$ vanish for $q_j=0$. The left-hand side
strictly decreases from $\|Q^+\mathbf b\|_2^2>1$ to zero, so the
positive root is unique. Using stationarity and $\|\mathbf r_*\|_2=1$,
\begin{align}
 \mathbf r_*&=-(Q+\lambda I_3)^{-1}\mathbf b,\nonumber\\
 f&=c-\lambda-\mathbf b^{\mathsf T}(Q+\lambda I_3)^{-1}\mathbf b.
 \label{eq:recovery-boundary-minimum}
\end{align}
These expressions include singular $Q$ and require only a scalar root search
in the boundary case. In particular, $f=c$ precisely when $\mathbf b=0$.

\subsection{Concealment optimization and semidefinite duality}
\label{app:concealment-sdp}

The difference of the actual and replacement outputs on $|\Psi_\rho\rangle$
is $2B_\rho A_iB_\rho$, with the factor two arising from the normalized
Choi convention. This yields Eq.~\eqref{eq:exact-concealment-choi}; the
analytical bounds in Proposition~\ref{prop:choi-performance-bounds} also
hold in infinite dimensions since $A_i$ is trace class and $B_\rho$ is bounded.

For finite-dimensional $S_i$, apply trace-norm duality to the Hermitian
operator $B_\rho A_iB_\rho$:
\begin{equation}
 \|B_\rho A_iB_\rho\|_1=\max_{-I\preceq K\preceq I}
 \operatorname{Tr}(A_iB_\rho KB_\rho).
\end{equation}
Here $K$ is Hermitian. Set $R_\rho=B_\rho^2$ and $Z=B_\rho KB_\rho$.
Then
\begin{equation}
 -R_\rho\preceq Z\preceq R_\rho.
 \label{eq:concealment-primal-order}
\end{equation}
Conversely, these inequalities imply that $Z$ annihilates $\ker R_\rho$:
for any vector in the kernel, the nonnegative expectations of $R_\rho\pm Z$
sum to zero. On the support, $K=B_\rho^{-1}ZB_\rho^{-1}$ satisfies
$-I\preceq K\preceq I$ and can be extended by zero. Maximizing over
$\rho$ proves Eq.~\eqref{eq:concealment-primal-sdp}, including singular $\rho$.

Introduce positive multipliers $M_\pm$ for $R_\rho\mp Z\succeq0$.
The Lagrangian is
\begin{align}
 \mathcal L&=\operatorname{Tr}[(A_i-M_++M_-)Z]\nonumber\\
 &\quad+\operatorname{Tr}[(M_++M_-)R_\rho].
\end{align}
Its supremum over Hermitian $Z$ is finite only when $M_+-M_-=A_i$.
With $Y=M_++M_-$, positivity becomes $Y\succeq A_i$ and
$Y\succeq-A_i$. Maximizing the remaining term over density operators gives
\begin{equation}
 \max_\rho\operatorname{Tr}(YR_\rho)=
 \lambda_{\max}(\operatorname{Tr}_{S_i}Y).
\end{equation}
Introducing an upper bound $\lambda$ on this eigenvalue yields
Eq.~\eqref{eq:concealment-dual-sdp}. Strict primal feasibility at
$\rho=I_L/2$, $Z=0$, and boundedness of the objective imply strong duality
\cite{BoydVandenberghe2004}. Thus feasible primal and dual points give
$\operatorname{Tr}(A_iZ)\leq\epsilon_i\leq\lambda$, without requiring the
numerical optimizer to attain the optimum. Floating-point witnesses must
be checked for feasibility before being treated as rigorous bounds.

\subsection{Recovery-induced concealment}
\label{app:recovery-information}
\label{app:individual_concealment}
Compose Stinespring isometries $V_{\mathcal E}:L\to ASNG_{\mathcal E}$
and $V_{\mathcal D_k}:S_kN\to S'_kG_{\mathcal D_k}$ to obtain
$V_k:L\to S'_kE_k^{\mathrm{rec}}$, where
$E_k^{\mathrm{rec}}=G_{\mathcal D_k}AS_{\bar k}G_{\mathcal E}$.
The environment contains $S_i$ for $i\ne k$, and its $RS_i$ marginal is
unchanged by decoding at $k$. Write
$|\Gamma_\rho\rangle=(I_R\otimes V_k)|\Psi_\rho\rangle$ and
$|\Psi_{\rho,W}\rangle=(I_R\otimes W)|\Psi_\rho\rangle$. The environment vector
\begin{equation}
 |u_\rho\rangle=(\langle\Psi_{\rho,W}|\otimes I)|\Gamma_\rho\rangle
 \label{eq:environment_vector}
\end{equation}
has the Kraus expansion ($V_k=\sum_\alpha K_\alpha\otimes|\alpha\rangle$)
\begin{equation}
 |u_\rho\rangle=\sum_\alpha\operatorname{Tr}(\rho W^\dagger K_\alpha)|\alpha\rangle.
 \label{eq:environment-vector-expansion}
\end{equation}
Its squared norm equals $F_k(\Psi_\rho)$, hence
\begin{equation}
 \min_{\rho\in\mathsf D(L)}\|u_\rho\|^2=f_k.
 \label{eq:minimum_environment_norm}
\end{equation}
The image of $\mathsf D(L)$ is compact and convex even for an
infinite-dimensional environment. If $u_*$ minimizes the norm,
differentiating $\|u_*+t(u_\rho-u_*)\|^2$ at $t=0^+$ gives
$\operatorname{Re}\langle u_*|u_\rho\rangle\geq f_k$. For $f_k>0$,
$|e_k\rangle=|u_*\rangle/\sqrt{f_k}$ is independent of $\rho$ and
\begin{equation}
 |\langle e_k|u_\rho\rangle|\geq\sqrt{f_k}.
 \label{eq:environment_overlap}
\end{equation}
The pure-state trace-distance identity gives
\begin{align}
 &\frac12\big\|\proj{\Gamma_\rho}-\proj{\Psi_{\rho,W}}\otimes\proj{e_k}\big\|_1
 \nonumber\\
 &=\sqrt{1-|\langle e_k|u_\rho\rangle|^2}\leq\sqrt{1-f_k}.
 \label{eq:environment_decoupling}
\end{align}
For $E_k^{\mathrm{rec}}=S_iE'_{k,i}$ define
\begin{equation}
 \tau_{i,k}=\operatorname{Tr}_{E'_{k,i}}\proj{e_k}.
 \label{eq:individual_replacement_state}
\end{equation}
Tracing to $RS_i$ bounds the distance to $\rho^{\mathsf T}\otimes\tau_{i,k}$
by $\sqrt{1-f_k}$. Reference-unitary invariance extends the bound to
all purifications, so Eq.~\eqref{eq:reference-concealment-condition} yields
\begin{equation}
 \tfrac12\|\mathcal S_{i,a}-\mathcal C_{\tau_{i,k}}\|_\diamond\leq\sqrt{1-f_k}.
 \label{eq:pairwise_concealment}
\end{equation}
For $f_k=0$, any replacement state gives the trivial bound one.
Choosing $k$ to maximize $f_k$ among $k\ne i$ proves
Proposition~\ref{prop:individual_concealment}. The prescribed-benchmark
bound follows by the triangle inequality, since the half diamond distance
between two replacement channels is the trace distance between
their output states (i.e., $\tfrac12\|\tau_{i,k}-\tau_i\|_1$).

\subsection{Coherent information from the Bell overlap} \label{A4}
Applying the extraction map in Eq.~\eqref{eq:info-auxiliary-map} gives
$\zeta_i=J_{\Lambda_i}=J_i^{\mathrm{rec}}+\ell_{R,i}\otimes I_L/2$,
where $\ell_{R,i}=\operatorname{Tr}_{S_i}[(I_R\otimes P^\perp)
J_{\mathcal T_{i,a}}(I_R\otimes P^\perp)]$.
Its Bell overlap is $c_i+\operatorname{Tr}(\ell_{R,i})/4$.
Since $\operatorname{Tr}\ell_{R,i}=p_{\mathrm{leak},i}(\Phi^+)$,
\begin{equation}
 0\leq e_i^{\mathrm B}\leq1-c_i\leq1-f_i\leq\varepsilon_{\mathrm{rec}}^{\mathrm{phys}}.
 \label{eq:app-bell-error}
\end{equation}
The bilateral Pauli average $\bar\zeta_i=\tfrac14\sum_{j=0}^3
(\sigma_j^{\mathsf T}\otimes\sigma_j)\zeta_i(\sigma_j^{\mathsf T}\otimes\sigma_j)^\dagger$
is Bell diagonal with probabilities $(1-e_i^{\mathrm B},p_1,p_2,p_3)$,
where $\sum_{j=1}^3p_j=e_i^{\mathrm B}$. Its output marginal is $I_L/2$.
Concavity of conditional entropy and the classical entropy chain rule give
\begin{align}
 I_c(I_L/2,\Lambda_i)&\geq -S(R|L)_{\bar\zeta_i}\nonumber\\
 &=1-H(1-e_i^{\mathrm B},p_1,p_2,p_3)\nonumber\\
 &\geq1-h_2(e_i^{\mathrm B})-e_i^{\mathrm B}\log_2 3.
 \label{eq:app-bell-entropy-bound}
\end{align}
Together with $I_c\geq-1$ and the monotone envelope $\kappa$ in
Eq.~\eqref{eq:info-kappa}, this gives $I_c(I_L/2,\Lambda_i)\geq1-\kappa(e_i^{\mathrm B})$.
Data processing for $I_c=I(R:B)-S(\rho)$ under decoding and extraction
then proves Eq.~\eqref{eq:info-stronger-coherent}, including infinite-dimensional
physical outputs. For a depolarizing logical channel the three error
probabilities are equal, so the entropy bound is attained.

\section{GKP displacement matrix elements and direct-construction calculations}
\label{app:gkp-displacement-calculations}

\subsection{Gaussian lattice sums}

Let $t=\Delta^2$, $c_t=\cosh t$, $s_t=\sinh t$, and
$a_t=\tanh t$. For $x=k\sqrt{\pi}$ and $z=l\sqrt{\pi}$,
the displacement $D_{(k,l)}=X^kZ^l$ acts on a wave
function as $f(q)\mapsto e^{iz(q-x)}f(q-x)$. The matrix
elements in the grid-state and orthonormal code bases
are therefore
\begin{align}
 [\mathcal M_{kl}]_{\alpha\beta}
 &=
 \int_{\mathbb R} f_{\alpha,\Delta}(q)^*e^{iz(q-x)}
 f_{\beta,\Delta}(q-x)\,\mathrm dq, \nonumber\\
 M_{(k,l)}
 &=G_\Delta^{-1/2}\mathcal M_{kl}G_\Delta^{-1/2}.
 \label{eq:gkp-mehler-moments}
\end{align}
Using the Mehler kernel $K_\Delta$ defined in the main
text, introduce
\begin{equation}
 \mathcal I_\Delta(r,r';x,z)
 =
 \int_{\mathbb R} K_\Delta(q,r)e^{iz(q-x)}
 K_\Delta(q-x,r')\,\mathrm dq .
 \label{eq:app-gkp-gaussian-integral}
\end{equation}
Before multiplication by $e^{iz(q-x)}$, the product
$K_\Delta(q,r)K_\Delta(q-x,r')$ is proportional, as a
function of $q$, to a Gaussian with mean
$x/2+(r+r')/(2c_t)$ and variance $a_t/2$.
Indeed, with $u=(r+r')/2$, $v=r-r'$ and
$\bar q=x/2+u/c_t$, completing the square gives the exponent
\begin{align*}
 -\frac{(q-\bar q)^2}{a_t}-a_tu^2
 -\frac{(v-x/c_t)^2}{4a_t}-\frac{a_tx^2}{4}+iz(q-x).
\end{align*}
Using $\int e^{-y^2/a_t+izy}\,\mathrm dy=\sqrt{\pi a_t}e^{-a_tz^2/4}$
and the two Mehler prefactors gives
\begin{align}
 \mathcal I_\Delta(r,r';x,z)
 &=\frac{e^t}{\sqrt{2\pi\sinh(2t)}}
 \exp\!\left[-\frac{(r-r'-c_tx)^2}{4c_ts_t}\right]
 \nonumber\\
 &\quad\times
 \exp\!\left[-\frac{a_t}{2}(r^2+r'^2)
              -\frac{a_tz^2}{4}\right]
 \nonumber\\
 &\quad\times
 \exp\!\left[iz\left(\frac{r+r'}{2c_t}-\frac{x}{2}\right)\right].
 \label{eq:app-gkp-gaussian-closed-form}
\end{align}
Substituting the grid sums gives
\begin{align}
 \mathcal Z_{\alpha,\Delta}
 &=\sum_{v,w\in\mathbb Z}
 \mathcal I_\Delta(r_{v,\alpha},r_{w,\alpha};0,0),
 \nonumber\\
 [\mathcal M_{kl}]_{\alpha\beta}
 &=
 \frac{\displaystyle\sum_{v,w\in\mathbb Z}
 \mathcal I_\Delta(r_{v,\alpha},r_{w,\beta};
                   k\sqrt{\pi},l\sqrt{\pi})}
 {\sqrt{\mathcal Z_{\alpha,\Delta}\mathcal Z_{\beta,\Delta}}}.
 \label{eq:app-gkp-lattice-moments}
\end{align}
Here $\mathcal Z_{\alpha,\Delta}=\|g_{\alpha,\Delta}\|_2^2$.
For $s=s_\Delta$, the eigenvalues of $R_\Delta$ in
Eq.~\eqref{eq:gkp-resource-coefficients} are
$(1\pm s)/\sqrt{2(1+s^2)}$. Thus the pair has squared Bell overlap
$|\operatorname{Tr}R_\Delta|^2/2=1/(1+s^2)$ and Schmidt probabilities
$(1\pm s)^2/[2(1+s^2)]$. These quantify the resource imperfection
separately from errors of the physical operations.
The Gaussian envelope ensures absolute convergence at
each $\Delta>0$. At zero displacement,
$\mathcal M_{00}=G_\Delta$ and $M_{(0,0)}=I_L$.

\subsection{Correction products and branch contractions}

For $\nu=1,2,3$, the Bessel generating function
\cite[Eq.~(10.12.1)]{DLMFJacobiAnger}
gives the Jacobi--Anger expansion
\begin{equation}
 C_\nu=i\sum_{n\in\mathbb Z}(-i)^nJ_n(\pi/2)B_\nu^n.
\end{equation}
Writing $C_\nu=\sum_g u_{\nu,g}D_g$, the coefficients
are zero except at the following entries:
\begin{align}
 u_{0,(0,0)}&=1,\nonumber\\
 u_{1,(-n,0)}&=i(-i)^nJ_n(\pi/2),\nonumber\\
 u_{2,(-n,n)}&=i(-i)^{2n}(-1)^{n(n-1)/2}J_n(\pi/2),
 \nonumber\\
 u_{3,(0,n)}&=i(-i)^nJ_n(\pi/2),\qquad n\in\mathbb Z .
 \label{eq:app-gkp-correction-coefficients}
\end{align}
The $\nu=2$ phase follows from $B_2=-iX^{-1}Z$ and
$B_2^n=(-i)^n(-1)^{n(n-1)/2}D_{(-n,n)}$.
For $g=(k_g,l_g)$ and $h=(k_h,l_h)$, forming the
correction product on the oscillator before compression gives
\begin{equation}
 B_{\mu\nu}
 =
 \sum_{g,h}u_{\mu,g}^*u_{\nu,h}
 (-1)^{l_g(k_h-k_g)}
 M_{(k_h-k_g,l_h-l_g)} .
 \label{eq:app-gkp-correction-cross-moments}
\end{equation}
Absolute summability of the Bessel coefficients and
$\|M_g\|_\infty\leq1$ give convergence in operator norm.

For the normalized Bell input, set
$|\alpha_d\rangle_{RA}
=(I_R\otimes D_dW_\Delta)|\Phi^+\rangle_{RL}$.
The $(j,k)$ entry of
$\operatorname{Tr}_A(|\alpha_d\rangle\langle\alpha_e|)$
is $\langle k|H_{ed}|j\rangle/2$. Thus
\begin{equation}
 \operatorname{Tr}_A(|\alpha_d\rangle\langle\alpha_e|)
 =\tfrac12H_{ed}^{\mathsf T},
 \label{eq:app-gkp-reference-contraction}
\end{equation}
where the transpose is taken in the logical basis used
to define $|\Phi^+\rangle_{RL}$.

The code-basis coefficient matrices of the displaced
resource and the selected Bell state are $M_dR_\Delta$
and $\sigma_\nu/\sqrt{2}$, respectively. Their
Hilbert--Schmidt inner product gives the amplitude
$h_{\nu d}$ in Eq.~\eqref{eq:gkp-bell-amplitude}.
On an unselected pair, the branch overlap is
\begin{align}
 &\langle\Phi_a(\Delta)|
 (D_e^\dagger D_d\otimes C_\mu^\dagger C_\nu)
 |\Phi_a(\Delta)\rangle \nonumber\\
 &\qquad=
 \operatorname{Tr}\!\left[
 R_\Delta^\dagger H_{ed}R_\Delta B_{\mu\nu}^{\mathsf T}
 \right]
 =T_{ed}^{\mu\nu}.
\end{align}
The selected-pair trace gives
\begin{equation}
 W_\Delta^\dagger\operatorname{Tr}_{N_i}\!\left(
 |\Phi_{\nu,\Delta}\rangle\langle\Phi_{\mu,\Delta}|
 \right)W_\Delta
 =\tfrac12\sigma_\nu\sigma_\mu^\dagger .
 \label{eq:app-gkp-selected-pair-contraction}
\end{equation}

In the lossless construction, the incoming selected key
$N_i$ is supported on its code space. Since the four Bell
projectors sum to $P_{\Delta,S_i}\otimes P_{\Delta,N_i}$,
the complementary projector acts on this incoming support
as
\begin{equation}
 (I_{S_i}-P_{\Delta,S_i})\otimes P_{\Delta,N_i}.
\end{equation}
The decoder acts as the identity on this sector. Signal
compression therefore annihilates each term with a
complementary branch on the ket or bra side. Combining the
reference and selected-pair contractions with the $m-1$
unselected overlaps gives Eq.~\eqref{eq:gkp-recovery-choi}.
The Bloch-ball coefficients are
\begin{align}
 \mathcal A_{jk}^{(i)}
 &=\frac18\sum_{d,e}\sum_{\mu,\nu=0}^3
 w_{ed}^{\mu\nu}\nonumber\\
 &\quad\times
 \operatorname{Tr}\!\left[
 \sigma_j^\dagger\sigma_\nu\sigma_\mu^\dagger
 \sigma_kH_{ed}
 \right].
 \label{eq:gkp-recovery-coefficients}
\end{align}

For concealment, tracing out the key of a resource
pair gives $D_d\sigma_\Delta D_e^\dagger$ on the
signal, with trace $t_{ed}$. Tracing out the $m-1$
unselected signals gives the factor $(t_{ed})^{m-1}$,
while the selected signal retains the full oscillator
operator. This gives Eq.~\eqref{eq:gkp-signal-choi}.
The recovery and concealment branch-pair sums converge
absolutely in trace norm. For fixed $m$ and $\Delta$,
the contractions are bounded uniformly in $d$ and $e$,
and $\sum_{d,e}|a_da_e^*|=(\sum_d|a_d|)^2<\infty$.
\subsection{Fixed-displacement limit}
\label{app:gkp-moment-limit}

For fixed $k,l$, put $u=(r+r')/2$ and $v_0=r-r'$. The
kernel in Eq.~\eqref{eq:app-gkp-gaussian-closed-form}
can be written as
\begin{align}
 \mathcal I_\Delta(r,r';x,z)
 &=\frac{e^t}{\sqrt{2\pi\sinh(2t)}}
 e^{-a_tu^2-a_t(x^2+z^2)/4}\nonumber\\
 &\quad\times
 e^{-(v_0-x/c_t)^2/(4a_t)}
 e^{iz(u/c_t-x/2)}.
\end{align}
The allowed differences are
$v_0\in(\alpha-\beta+2\mathbb Z)\sqrt{\pi}$.
If $\alpha-\beta\equiv k\pmod 2$, the term $v_0=x$
gives the leading contribution. All other differences
stay a positive distance from $x/c_t$ for sufficiently
small $t$. Their total contribution is exponentially
small relative to the normalization, by the Gaussian
tails in the difference sum and the uniform
$O(a_t^{-1/2})$ bound on the center sum. If the parity
condition fails, this estimate applies to the entire sum.

On $v_0=x$, one has $u=(2w+\beta+k/2)\sqrt{\pi}$, and
the phase is $(-1)^{l\beta}\exp[-iz(1-c_t^{-1})u]$.
After rescaling $u$ by $\sqrt{a_t}$, the lattice spacing
is $2\sqrt{\pi a_t}$. The residual phase tends to one
in the rescaled Gaussian sum because
$(1-c_t^{-1})/\sqrt{a_t}\to0$. The center sum is
asymptotic to $1/(2\sqrt{a_t})$, as in each normalization
sum. The remaining displacement factors tend to one.
Consequently,
\begin{equation}
 [\mathcal M_{kl}]_{\alpha\beta}
 \longrightarrow
 (-1)^{l\beta}\,
 \mathbf 1_{\{\alpha-\beta\equiv k\pmod 2\}} .
\end{equation}
These are the matrix elements of $X_L^kZ_L^l$, where
$X_L=\sigma_1$ and $Z_L=\sigma_3$. In particular,
$G_\Delta\to I_L$ at $k=l=0$, and hence
\begin{equation}
 M_{(k,l)}\longrightarrow X_L^kZ_L^l
 \qquad\text{for every fixed }(k,l).
\end{equation}

This fixed-displacement limit establishes Eq.~\eqref{eq:shared-displacement-limit}
and is used in both Proposition~\ref{prop:gaussian-convergence}
and Theorem~\ref{thm:gkp-ideal-convergence}.

\subsection{Trace-norm convergence at fixed number of signals
(Proof of Theorem~\ref{thm:gkp-ideal-convergence})}
\label{app:gkp-ideal-proof}

An independent branchwise verification of Theorem~\ref{thm:gkp-ideal-convergence}
follows by combining the fixed-displacement limit established
in the preceding subsection with the absolute
summability of the encoder and correction expansions.

Let $P_d=X_L^{k_d}Z_L^{l_d}
=\zeta_d\sigma_{\nu_d}$ with $|\zeta_d|=1$.
The fixed-displacement limit gives $M_d\to P_d$,
$R_\Delta\to I_L/\sqrt{2}$, and
$H_{ed}\to P_e^\dagger P_d$. Summing the encoder series
in the logical Pauli representation gives
\begin{align}
 \sum_d a_dP_d^{\otimes(m+1)}
 &=
 e^{-i\pi X_L^{\otimes(m+1)}/4}
 e^{-i\pi Z_L^{\otimes(m+1)}/4}\nonumber\\
 &=\tfrac12\sum_{\nu=0}^3\chi_\nu
 \sigma_\nu^{\otimes(m+1)}.
\end{align}
Grouping terms by Pauli label yields
\begin{equation}
 \sum_{d:\nu_d=\nu} a_d\zeta_d^{m+1}
 =\frac{\chi_\nu}{2}.
 \label{eq:gkp-grouped-encoder-limit}
\end{equation}

For recovery, $h_{\nu d}\to
\zeta_d\delta_{\nu,\nu_d}$. The correction generators
$B_1,B_2,B_3$ have logical representatives
$X_L,-Y_L,Z_L$, respectively, with $Y_L=\sigma_2$.
Each representative is a Hermitian involution and
satisfies $i e^{-i\pi B_{\nu,L}/2}=B_{\nu,L}$.
The absolutely convergent correction series thus gives
$B_{\mu\nu}\to C_{\mu,L}^\dagger C_{\nu,L}$, where
$C_{\nu,L}=(\sigma_\nu^{\mathsf T})^\dagger$.
For the surviving branches $\nu=\nu_d$ and
$\mu=\nu_e$, the corrected overlap tends to
$T_{ed}^{\mu\nu}\to\zeta_e^*\zeta_d$.
Substituting into Eq.~\eqref{eq:gkp-recovery-choi}
and using Eq.~\eqref{eq:gkp-grouped-encoder-limit}
gives
\begin{align}
 \lim_{\Delta\downarrow0}J_i^{\mathrm{rec}}(\Delta,m)
 &=
 \frac{1}{16}\sum_{\mu,\nu=0}^3
 (\sigma_\mu\sigma_\nu)^{\mathsf T}
 \otimes\sigma_\nu\sigma_\mu \nonumber\\
 &=|\Phi^+\rangle\langle\Phi^+|.
\end{align}
Each Pauli occurs four times among the products
$\sigma_\mu\sigma_\nu$, up to phases that cancel
between the tensor factors. The branch terms admit a summable trace-norm majorant
proportional to $|a_d a_e|$, independent of $\Delta$
for fixed $m$. Dominated convergence therefore
justifies taking the limit termwise and establishes
Eq.~\eqref{eq:gkp-ideal-recovery-limit}.

For concealment, the fixed-displacement result implies
\begin{align}
 &(D_dW_\Delta-W_\Delta P_d)^\dagger
 (D_dW_\Delta-W_\Delta P_d)\nonumber\\
 &\qquad=2I_L-M_d^\dagger P_d-P_d^\dagger M_d
 \longrightarrow0 .
\end{align}
Together with $R_\Delta R_\Delta^\dagger\to I_L/2$,
this gives, for each $d,e$,
\begin{equation}
 \left\|D_d\sigma_\Delta D_e^\dagger
 -\tfrac12W_\Delta P_dP_e^\dagger W_\Delta^\dagger
 \right\|_1\longrightarrow0 .
\end{equation}
Also $t_{ed}\to
\zeta_e^*\zeta_d\delta_{\nu_e,\nu_d}$. Since $m\geq2$,
the unselected-signal trace suppresses terms with
distinct Pauli labels in the limiting sum. For
matching labels, the grouped weights sum to
$\sum_{\nu=0}^3|\chi_\nu/2|^2=1$. The resulting
comparison operator is $I_R/2\otimes P_\Delta/2$.
The termwise trace-norm differences are bounded
by a constant times $|a_d a_e|$, uniformly in
$\Delta$ for fixed $m$. Dominated convergence
therefore establishes
Eq.~\eqref{eq:gkp-ideal-concealment-limit}.
The uniform estimates in Sec.~\ref{subsec:gkp-ideal-limit} then
give Eq.~\eqref{eq:gkp-ideal-performance-limit}.

\subsection{Full recovered Choi operator and numerical evaluation}
\label{app:gkp-numerical-loss}

In the oscillator number basis, the regularized
grid states have coefficients
\begin{equation}
 \langle n|f_{\mu,\Delta}\rangle
 =
 \frac{e^{-\Delta^2 n}}{\|g_{\mu,\Delta}\|_2}
 \sum_{s\in\mathbb Z}\varphi_n(r_{s,\mu}),
 \label{eq:gkp-loss-fock-codewords}
\end{equation}
where $\varphi_n(q)=\langle n|q\rangle$ is the real
normalized oscillator wave function. The factor
$e^{-\Delta^2n}$ is the eigenvalue of the regulator
on $|n\rangle$. Equation~\eqref{eq:gkp-loss-channel}
gives the following action on matrix elements:
\begin{align}
 [\mathcal L_\eta(Y)]_{pq}
 &=
 \eta^{(p+q)/2}\sum_{\ell\geq0}(1-\eta)^\ell
 \nonumber\\
 &\quad\times
 \sqrt{\binom{p+\ell}{\ell}\binom{q+\ell}{\ell}}\,
 Y_{p+\ell,q+\ell},
\end{align}
with endpoint values defined by continuity.

For ket branch $d$ and bra branch $e$, define
\begin{align}
 X_{de}
 &=(D_d\otimes I)|\Phi_a(\Delta)\rangle
 \langle\Phi_a(\Delta)|(D_e^\dagger\otimes I),
 \nonumber\\
 X_{de}^{(\eta_S,\eta_N)}
 &=(\mathcal L_{\eta_S}\otimes\mathcal L_{\eta_N})(X_{de}),
 \nonumber\\
 K_{de}^{(\eta_N)}
 &=\mathcal L_{\eta_N}\!\left(\operatorname{Tr}_S X_{de}\right).
 \label{eq:gkp-loss-branches}
\end{align}
Here $\operatorname{Tr}_S$ traces out the signal of
one resource pair. Each unselected pair therefore
contributes a copy of $K_{de}^{(\eta_N)}$ on its key.
To include the complementary decoder sector, let
$\mathcal B=\{0,1,2,3,\perp\}$, with $C_\perp=I$
and $\chi_\perp=1$. The correction overlap is
\begin{equation}
 T_{ed}^{\mu\nu}(\eta_N)
 =
 \operatorname{Tr}\!\left[
 K_{de}^{(\eta_N)} C_\mu^\dagger C_\nu\right],
 \qquad \mu,\nu\in\mathcal B.
 \label{eq:gkp-loss-correction-moment}
\end{equation}
The reference contraction is $H_{ed}^{\mathsf T}/2$.
Applying the two control projectors to the selected
pair, tracing $N_i$, and contracting the unselected
keys gives
\begin{align}
 J_i^{\mathrm{out}}(\eta_S,\eta_N)
 &=
 \frac12\sum_{d,e}\sum_{\mu,\nu\in\mathcal B}
 a_da_e^*\chi_\nu^*\chi_\mu
 [T_{ed}^{\mu\nu}(\eta_N)]^{m-1}
 \nonumber\\
 &\quad\times H_{ed}^{\mathsf T}
 \otimes\operatorname{Tr}_{N_i}\!\left[
 \Pi_{\nu,\Delta}^{(i)}
 X_{de}^{(\eta_S,\eta_N)}
 \Pi_{\mu,\Delta}^{(i)}
 \right].
 \label{eq:gkp-loss-full-recovery-choi}
\end{align}
This expression includes coherences between the Bell
and complementary sectors. After signal compression,
the surviving complementary block has its selected
key outside the code. Orthogonality on that key
removes its cross terms with the Bell sector under
the key trace. At $\eta_S=\eta_N=1$, the expression
gives the full lossless recovered Choi state, whose
compression is Eq.~\eqref{eq:gkp-recovery-choi}.
The fidelity calculation uses the actual trace of the
compressed operator.

For the lossless fidelity and concealment calculations,
the lattice cutoff is $|v|,|w|\leq40$ and the encoder
Bessel cutoff is $|k|,|l|\leq10$. The fidelity calculation
retains correction harmonics $|n|\leq18$ and minimizes
over the logical Bloch ball. For concealment, an orthonormal
representation of the displaced signal states, including
components outside the code, is constructed by diagonalizing
their Gram matrix and retaining eigenvalues greater than
$10^{-12}$. The resulting finite-model witness intervals
bound the concealment error.

The lossless coherent-information calculation uses the
displacement Gram representation of the full physical output,
with lattice cutoff $40$, encoder Bessel cutoff $8$,
correction cutoff $18$, and Gram eigenvalue threshold
$10^{-12}$. The orthonormal code is embedded in this
representation, and the recovered Choi operator includes
the Bell and complementary sectors and their coherences.
The reference marginal is checked before normalizing the
full Choi operator for entropy evaluation in
Eq.~\eqref{eq:gkp-perf-direct-ic}; the code-compressed
operator is not separately renormalized for the fidelity.
Negative coherent-information values at $I_L/2$ are retained.

At $\Delta=0.10,0.20,0.30$ and $m=2,3,4$, reducing
the lattice, encoder and correction cutoffs to $32$, $8$
and $14$, respectively, changes the calculated fidelity
by less than $5\times10^{-10}$. Reducing the Gram
eigenvalue threshold for concealment to $10^{-14}$
changes the witness midpoint by less than $5\times10^{-13}$.

For the direct transmission calculations, the oscillator
dimension is $1152$ at $\Delta=0.10$ and $384$ at
$\Delta=0.20$, with lattice cutoff $40$ and encoder Bessel
cutoff $8$. The physical correction operators are evaluated in
the truncated oscillator representation. The loss Kraus sums are
truncated using the binomial upper-tail probabilities at the
largest retained photon number, with tail tolerances $10^{-13}$
for recovery and coherent information and $10^{-14}$ for
concealment. Across all $198$ recovery points, the independent
recovery and full-output entropy calculations agree to within
$6\times10^{-15}$ in fidelity; the computed coherent information
lies above its recovery-based bound at every point.
At $m=2$ and $100$ m, increasing the oscillator dimension from
$1152$ to $1408$ at $\Delta=0.10$ and from $384$ to $512$ at
$\Delta=0.20$ changes the recovery fidelity by at most
$8.2\times10^{-11}$ and $9.4\times10^{-13}$, respectively,
across the three loss scenarios.
The $66$ distinct matched-concealment witness intervals have
width less than $6\times10^{-10}$ in this finite model.
At $m=2$, $\Delta=0.10$ and zero distance, the difference
between the finite-Fock and displacement-Gram concealment
midpoints is approximately $6.3\times10^{-6}$, illustrating
that the witness interval alone is not a bound on the oscillator
representation error.

The reported concealment witness intervals bound
the optimum of the corresponding finite-dimensional
models, subject to numerical feasibility of the
SDP witnesses. The cutoff comparisons assess
the numerical sensitivity to the truncation
parameters but do not constitute rigorous
truncation-error certificates for the full
infinite-dimensional channels.

\subsection{Displacement and tomography cutoffs}
For real $z$ and $n\geq0$, the power series of $J_n$ gives
$|J_n(z)|\leq e^{z^2/4}(|z|/2)^n/n!$ and $|J_{-n}(z)|=|J_n(z)|$.
For $K+2>|z|/2$, the sum outside the retained indices obeys
\begin{equation}
 b_K(z):=\sum_{|n|>K}|J_n(z)|
 \leq\frac{2e^{z^2/4}(|z|/2)^{K+1}}
 {(K+1)![1-|z|/(2(K+2))]}.
 \label{eq:app-bessel-tail}
\end{equation}
The inequality follows by bounding the successive factorial ratios
by $|z|/[2(K+2)]$. Put $s(z)=\sum_n|J_n(z)|\leq2e^{z^2/4+|z|/2}$.
For the square encoder cutoff $|k|,|l|\leq K$, the omitted operator norm
is at most $2s(\pi/4)b_K(\pi/4)$, by the union bound on the coefficient
sum in Eq.~\eqref{eq:gkp-encoder-expansion}. For each truncated
correction the omitted norm is at most $b_K(\pi/2)$.
These are bounds on displacement-series truncation alone, not on the
lattice, oscillator or Gram spectral truncations.

If the exact normalized Choi state $J$ has output tail probability
$q_d=\operatorname{Tr}[(I_R\otimes(I-Q_d))J]$, then
$Q_d=\sum_{n<d}|n\rangle\langle n|$ implies
$q_d\leq\operatorname{Tr}(J[I_R\otimes\hat n])/d$. With
$\widehat J=(I_R\otimes Q_d)J(I_R\otimes Q_d)$,
\begin{equation}
 \|J-\widehat J\|_1\leq2\sqrt{q_d}.
 \label{eq:app-choi-tail}
\end{equation}
This follows by applying the projector to a purification of $J$ and
contracting the trace norm under partial trace. No renormalization is
used. If $\|J-\widetilde J\|_1\leq\delta_J$ is known including statistical
and truncation errors, then the normalized-Choi filter in
Eq.~\eqref{eq:recovery-canonical-purification} gives
$\|\mathcal M-\widetilde{\mathcal M}\|_\diamond\leq2\delta_J$
for Hermiticity-preserving differences (the input dimension is two).
In particular the error in a recovery fidelity is at most $2\delta_J$,
while the error in half diamond concealment is at most $\delta_J$
for an unchanged benchmark. These estimates describe how a certified
error budget can be propagated; the numerical cutoff comparisons in
Appendix~\ref{app:gkp-numerical-loss} alone do not supply $\delta_J$.

\section{Gaussian Bell instruments and channel evaluation}
\label{app:gaussian-calculations}

\subsection{Parity-resolved teleportation}
For $e=(a,b)$ define $s(x)=\operatorname{sgn}\cos(\sqrt\pi x)$.
The commuting observables $Q,P$ give the four projectors
\begin{equation}
 E_{ab}=\tfrac14[I+(-1)^a s(Q)][I+(-1)^b s(P)].
 \label{eq:gaussian-bell-effect}
\end{equation}
Boundary values are immaterial for the normalizable states.
Set $u_r=\sqrt\pi r$ and $w_a(0)=1$,
$w_a(r)=(-1)^a2\sin(\pi r/2)/(\pi r)$ for nonzero integer
$r$. These are the Fourier coefficients of $1+(-1)^a s(x)$
at frequencies $u_r$. Define
\begin{equation}
 A_\Delta(u,v)=W^\dagger e^{i(u\hat q+v\hat p)}W.
\end{equation}
The pure-loss Heisenberg action on Weyl operators gives
\begin{equation}
 A_\eta(u,v)=e^{-(1-\eta)(u^2+v^2)/4}
 A_\Delta(\sqrt\eta u,\sqrt\eta v).
 \label{eq:app-gaussian-loss-char}
\end{equation}
For loss followed by quantum-limited amplification to unit
gain replace this by
$e^{-(1-\eta)(u^2+v^2)/(2\eta)}A_\Delta(u,v)$.
The two-mode Weyl factorization of $e^{i(uQ+vP)}$
and contraction with the normalized logical Bell resource
give
\begin{align}
 J_{\mathcal M_{ab}^\eta}
 &=\frac1{16}\sum_{r,s\in\mathbb Z}w_a(r)w_b(s)
 A_\eta(u_r,u_s)^{\mathsf T}\nonumber\\
 &\qquad\otimes A_\Delta(-u_r,u_s)^{\mathsf T}.
 \label{eq:app-gaussian-instrument}
\end{align}
The factor $1/16$ contains the $1/4$ of the parity effect and
$1/2$ from each of the two normalized Bell states. Summing over
$a,b$ cancels all nonzero Fourier harmonics, giving
$\sum_e J_{\mathcal M_e^\eta}=I_R\otimes I_L/4$;
in particular the instrument is trace preserving on averaging.
The individual maps are completely positive by the measurement
construction.

For completeness, let $t=\Delta^2$, $w=\tanh t$,
$h=\sqrt\pi/\cosh t$, $\alpha=\pi w$.
The unnormalized grid wave functions are proportional to
$\sum_{l\equiv\mu\pmod2}
e^{-\alpha l^2/2}e^{-(q-hl)^2/(2w)}$.
Their Weyl matrix elements, up to a common positive
normalization factor, are
\begin{align}
 R_{\mu\nu}(u,v)
 &=e^{-wu^2/4}
 \sum_{\substack{l\equiv\mu\ (2)\\k\equiv\nu\ (2)}}
 e^{-\alpha(l^2+k^2)/2}\nonumber\\
 &\quad\times e^{-[v-h(k-l)]^2/(4w)}
 e^{iuh(l+k)/2}.
 \label{eq:app-gaussian-weyl}
\end{align}
Divide by $[R_{\mu\mu}(0,0)R_{\nu\nu}(0,0)]^{1/2}$
and apply $G_\Delta^{-1/2}$ on both sides to obtain
$A_\Delta$. Equation~\eqref{eq:app-gaussian-weyl} follows by
integrating two shifted Gaussian wave packets using the Weyl
ordering $e^{iu\hat q/2}e^{iv\hat p}e^{iu\hat q/2}$.
For fixed $t>0$ the positive quadratic form in $k,l,v$
bounds the sum by a constant times $e^{-c_t v^2}$ for
some $c_t>0$. The explicit Gaussian in $u$ then ensures
absolute convergence of Eq.~\eqref{eq:app-gaussian-instrument}.
Poisson summation over the lattice centre provides an efficient
evaluation of Eq.~\eqref{eq:app-gaussian-weyl}.

\subsection{Ideal-grid limit}
The embedded Bell wave functions have same-parity or
opposite-parity position grids according to $a$.
At small $t$, the packet width is $O(\sqrt t)$, typical
lattice indices are $O(1/\sqrt t)$, and the contraction
$1-1/\cosh t=O(t^2)$ does not move the occupied peaks
across modular boundaries. Gaussian tails outside these
typical ranges can be made arbitrarily small. Overlap
between distinct lattice packets and the difference between
the raw normalized and orthonormalized grid states vanish.
Thus the $Q$ parity is correct with probability tending
to one. Applying the Fourier transform, which commutes
with $e^{-t\hat n}$ and exchanges the ideal logical $X,Z$
grids, gives the analogous result for $P$ parity and $b$.
The wrong joint parity probability is bounded by the sum
of these two marginal errors because $Q,P$ commute.
Consequently the logical effects
$(W\otimes W)^\dagger E_{ab}(W\otimes W)$
converge to the corresponding Bell projectors, as used
in Proposition~\ref{prop:gaussian-convergence}.

\subsection{Evaluation of recovery and coherent information}
Let $V_{i,0}^\dagger(\sigma_r\otimes I)V_{i,0}
=s_r\bigotimes_{j=0}^{m}P_{r,j}$, where $s_r=\pm1$
and $P_{r,j}$ are single-qubit Paulis.
The output Pauli-frame contribution of input port $j$
is a linear binary map $f_j(h_j)$, so
$f(\mathbf h)=\bigoplus_j f_j(h_j)$.
For any fixed decoder frame $f$ the sum of the adjoint
operators in that frame can be evaluated as
\begin{align}
 O_{r,f}&=\frac{s_r}{4}\sum_{z\in\mathbb Z_2^2}
 (-1)^{z\cdot f}\nonumber\\
 &\quad\times\bigotimes_{j=0}^{m}
 \sum_{h_j}(-1)^{z\cdot f_j(h_j)}
 (\mathcal M_{h_j}^{\eta_j})^\dagger(P_{r,j}).
 \label{eq:app-gaussian-frame-sum}
\end{align}
Here $\eta_0=\eta_S$ and $\eta_j=\eta_N$ otherwise.
The identity follows from the Fourier representation of the
binary constraint $f=\bigoplus_j f_j(h_j)$.
Contracting these operators with
$J_{\mathcal N_{i,0}\circ\mathcal M_e^1}$
and setting $g=e\oplus f$ yields the Pauli expansion of
$J_g$ in Eq.~\eqref{eq:gaussian-grouped-choi}.
Thus the parity grouping avoids an explicit sum over
$4^{m+2}$ outcomes, although the underlying matrices
in this implementation still grow with $m$.

For the physical entropy, let $Z$ be the map with columns
$D_g W$ concatenated over all four $g$. Its $8\times8$
Gram matrix is $\mathcal G=Z^\dagger Z$.
The polar decomposition $Z=U\sqrt{\mathcal G}$ shows that
the two spectra needed for coherent information can be
obtained from
\begin{equation}
 \widetilde J=\sum_g(I_R\otimes\sqrt{\mathcal G}\,E_g)J_g
 (I_R\otimes E_g^\dagger\sqrt{\mathcal G}),
\end{equation}
where $E_g:\mathbb C^2\to\mathbb C^8$ inserts the two
columns for frame $g$ (distinct from the Bell projectors).
The nonzero spectra agree with those of $J_i^{\rm G}$ and
its physical marginal, respectively. For fidelity, compress
each branch using $W^\dagger D_gW$ and minimize the
quadratic in Eq.~\eqref{eq:exact-recovery-bloch-minimum}.
For the public encoder parity flag, let
$A_e=\operatorname{Tr}_{L}J_{\mathcal M_e^1}$ and
$B_e=A_e-\operatorname{Tr}(A_e)I_R/2$. The
block-diagonal flag Choi difference gives
\begin{equation}
 \frac12\sum_e\|B_e\|_1\leq\epsilon_{\rm flag}
 \leq\left\|\sum_e|B_e|\right\|_\infty.
\end{equation}
The numerical lower and upper bounds agree to the quoted
precision.

The Fourier harmonics were truncated at $|r|,|s|\leq61$;
repeating the lossless and joint-loss 2 km points at
cutoff 81 and at the alternative receiver $i=m$ changed
the tabulated fidelities and coherent information by less
than $10^{-11}$. Physical displacement overlaps were
evaluated by quadrature of the normalizable grid wave
functions. The code Gram error, Choi trace errors and
negative eigenvalues from numerical roundoff were checked.
For $m=2,3,4$ the lossless ideal logical decoder was also
checked directly against Eq.~\eqref{eq:ideal-reference-recovery}.
The explicit Clifford circuit agrees with the original decoder
for all tested locations up to $m=5$. For $m=2$, independently
enumerating all 256 encoder and decoder parity branches at
$\Delta=0.30$, $\eta_S=0.97$, $\eta_N=0.91$ agrees
with Eq.~\eqref{eq:app-gaussian-frame-sum} to within
$1.2\times10^{-16}$ per Choi matrix element.
These are numerical convergence checks, not experimentally
certified confidence intervals.

\section{Heralded finite-Fock reference construction}
\label{app:heralded-reference}

The direct finite-energy protocol of Sec.~\ref{sec:gkp-realization}
requires the physical gates of
Eqs.~\eqref{eq:gkp-physical-encoder} and~\eqref{eq:gkp-physical-decoder},
not merely their ideal logical Clifford actions. Propagating optical GKP states have been demonstrated at
telecommunication wavelengths~\cite{Konno2024}, and integrated
sources use squeezed light, interferometers and photon-number-resolving
(PNR) detection~\cite{Larsen2025}.
Measurement-induced optical gates and gate teleportation provide
established routes to non-Gaussian operations
\cite{GottesmanChuang1999,KnillLaflammeMilburn2001,
FiurasekMassarCerf2003}. We use these primitives to construct a
heralded realization of the specified finite-energy gates for every
fixed $m\geq2$. The contribution is their protocol-specific
decomposition, access-preserving routing and channel convergence,
rather than a new optical synthesis primitive.

\subsection{Collective-mode encoding and modular decoding}
\label{subsec:optical-modules}
Let $n=m+1$ and let $j$ run over $A,S_1,\ldots,S_m$.
Equation~\eqref{eq:gkp-physical-encoder} becomes
\begin{align}
 U_a(m)&=e^{-i\frac{\pi}{4}\cos(\sqrt{\pi}\sum_j\hat p_j)}
 \nonumber\\
 &\quad\times e^{-i\frac{\pi}{4}\cos(\sqrt{\pi}\sum_j\hat q_j)}.
 \label{eq:optical-cosine-encoder}
\end{align}
Define the canonical collective quadratures
$\hat q_c=n^{-1/2}\sum_j\hat q_j$ and
$\hat p_c=n^{-1/2}\sum_j\hat p_j$. A passive interferometer $B$
satisfying $B^\dagger\hat q_1 B=\hat q_c$ and
$B^\dagger\hat p_1 B=\hat p_c$ yields
\begin{equation}
 U_a(m)=B^\dagger(G_pG_q\otimes I)B,
 \label{eq:optical-collective-decomposition}
\end{equation}
where $G_x=\exp[-i(\pi/4)\cos(\sqrt{n\pi}\hat x_1)]$
for $x=p,q$. The collective mode is formed by $m$ beam splitters:
at step $k=1,\ldots,m$, combine the normalized sum of the first
$k$ modes with mode $k+1$ using amplitude coefficients
$\sqrt{k/(k+1)}$ and $1/\sqrt{k+1}$.
Such passive transformations are standard linear-optical operations
\cite{Reck1994}. Only the two single-mode cosine gates are
non-Gaussian; increasing $m$ changes their argument and the
interferometer length, not their arity.

For decoding, suppress the indices $i,\Delta$ on the control
projectors of Eq.~\eqref{eq:gkp-physical-decoder} and define
\begin{align}
 L_i&=\sum_{\nu=0}^3\chi_\nu^*\Pi_\nu+\Pi_\perp,
 \nonumber\\
 H_{ij}&=\sum_{\nu=0}^3\Pi_\nu\otimes(C_\nu)_{N_j}
          +\Pi_\perp\otimes I_{N_j},\quad j\ne i.
 \label{eq:optical-decoder-modules}
\end{align}
The mutually orthogonal sectors imply that these unitaries commute
and
\begin{equation}
 V_{i,a}(\Delta,m)=L_i\prod_{j\ne i}H_{ij}.
 \label{eq:optical-modular-decoder}
\end{equation}
Here $L_i$ acts on $S_iN_i$, and each $H_{ij}$ acts on
$S_iN_iN_j$. Thus one two-mode phase gate and $m-1$ three-mode
controlled corrections suffice. The control pair remains coherent;
measuring its Bell label would not implement this unitary.
The encoder and a selected decoder require $2m+2$ and $m$
modules, respectively, before optical resource synthesis. This
linear count and the maximum arity of three establish structural
scalability, not efficient heralding.

\subsection{Finite-Fock optical gate resources}
\label{subsec:optical-gate-resources}
Let $Q_d=\sum_{n=0}^{d-1}|n\rangle\langle n|$ and define
$W_{\Delta,d}=Q_dW_\Delta(W_\Delta^\dagger Q_dW_\Delta)^{-1/2}$
for sufficiently large $d$. The encoder accepts an arbitrary optical state in
$\operatorname{ran}W_{\Delta,d}$, including one entangled with an
external reference. Transfer of an external qubit into this code is
not part of the construction. The $m$ shared pairs are prepared in
the normalized projections of
Eq.~\eqref{eq:gkp-actual-pair} under $Q_d\otimes Q_d$. Both converge
in norm to their untruncated counterparts at fixed $\Delta>0$.
For a $k$-mode unitary $G$, let $G_d$ be a unitary polar factor
of $Q_d^{\otimes k}GQ_d^{\otimes k}$ on the truncated space;
a singular polar factor is completed to a unitary. In a direct
construction $G$ is the entire encoder or decoder ($k=n$).
Alternatively, apply this prescription separately to the modules
in Eqs.~\eqref{eq:optical-collective-decomposition}
and~\eqref{eq:optical-modular-decoder} ($k\leq3$), including the
beam splitters to preserve the local Fock cutoff. The resulting
product need not equal the polar factor of the full gate at
finite $d$. Both constructions retain the full physical output,
including population outside the code.

For each optical input mode $j$ of a gate, let
$\{|b_{j,t}\rangle\}_{t=0}^{r_j-1}$ be an orthonormal basis of its
supported input subspace. With $D=\prod_j r_j$, prepare the normalized
$(2k)$-mode state
\begin{equation}
 |\mathcal G_d\rangle_{HT}=
 \frac{1}{\sqrt D}\sum_{\mathbf t}|\mathbf t\rangle_H
 \otimes G_d|\mathbf b_{\mathbf t}\rangle_T,
 \label{eq:optical-gate-resource}
\end{equation}
where $|\mathbf t\rangle_H$ denotes $k$ Fock-basis heralding modes,
$|\mathbf b_{\mathbf t}\rangle=\bigotimes_j|b_{j,t_j}\rangle$,
and $T$ contains the $k$ gate-output modes. Arbitrary finite-Fock
multimode pure states can be synthesized probabilistically using
single photons, coherent displacements, passive interferometers and
conditional photodetection~\cite{FiurasekMassarCerf2003}. The resource can therefore be prepared off line without access to
the unknown input.

The heralding operation projects each input--heralding pair onto
\begin{equation}
 |\beta_j\rangle=\frac{1}{\sqrt{r_j}}
 \sum_{t=0}^{r_j-1}|b_{j,t}\rangle|t\rangle_H.
 \label{eq:optical-bell-projection}
\end{equation}
A heralded projection onto this finite-Fock state can be obtained by
reversing a fixed successful branch of its optical preparation circuit:
prepare the original detected ancillary states, reverse the optical
unitaries and project the original ancillary inputs. Displaced vacuum
projections and Fock projections are implemented by displacements and
PNR detection. The accepted effect is
$\gamma_j|\beta_j\rangle\langle\beta_j|$, with
$0<\gamma_j\leq1$ determined by the synthesis circuit. Contracting
Eq.~\eqref{eq:optical-gate-resource} with these Bell bras gives the
accepted Kraus operator on the supported input subspace,
\begin{equation}
 K_{G,d}=\frac{\prod_j\sqrt{\gamma_j}}{D}G_d,
 \qquad p_G=\frac{\prod_j\gamma_j}{D^2}.
 \label{eq:optical-gate-teleportation}
\end{equation}
Thus the successful gate implements $G_d$ exactly, including on inputs
entangled with an untouched reference. Its success probability is
independent of the input on the specified support. No corrections for
unaccepted Bell outcomes are assumed.

\subsection{Encoding, routing and alternative recovery}
\label{subsec:optical-routing}
\begin{figure*}[!tp]
\centering
\includegraphics[width=0.84\textwidth]{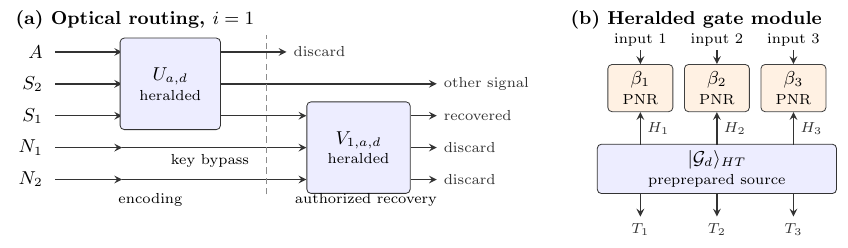}
\caption{\footnotesize Illustration of the direct all-optical architecture for $m=2$. The routing extends to $m\geq2$ by adding signal--key pairs; the modular decomposition in Eqs.~\eqref{eq:optical-collective-decomposition} and~\eqref{eq:optical-modular-decoder} uses gate resources of arity at most three. (a) The encoder acts on the input and two signals, with both keys bypassing it. The decoder accesses only the selected signal and both keys. The alternative location is tested by exchanging the signal routes on a fresh run. (b) A generic three-mode gate is teleported using a pre-heralded optical resource, three ancilla-assisted Bell projections with PNR detection and three unmeasured output modes $T_1,T_2,T_3$. Each measurement block accepts a prescribed PNR detection pattern. The Bell-projection blocks represent the inverse preparation circuits described in the text, not ordinary Gaussian Bell measurements. All three Bell heralds must succeed; failed trials are recorded as erasures.}
\label{fig:heralded-architecture}
\end{figure*}

There are $2m+1$ data modes: the input $A$, $m$ signals and
$m$ keys. Only $AS$ enters the encoder; the keys bypass it.
After successful encoding, the selected $S_i$ and all keys are
routed to the decoder, while $S_{\bar i}$ remains inaccessible
to it. The output signal is retained and all output keys are
discarded, as in Eq.~\eqref{eq:actual-decoding-channel}.
Alternative recovery locations are tested on independent runs.
Figure~\ref{fig:heralded-architecture} illustrates $m=2$.

For the direct lossless construction, the encoder input dimensions
are all two, whereas the decoder dimensions are $(d,2,\ldots,2)$.
Equation~\eqref{eq:optical-gate-teleportation} therefore gives
\begin{equation}
 p_{\rm E}p_{{\rm D},i}
 \leq\frac{1}{2^{4m+2}d^2},
 \label{eq:optical-success-upper-bound}
\end{equation}
conditional on the preprepared resources being available. For $m=2$
this reduces to $1/(1024d^2)$. Loss on the keys generally requires
enlarging their decoder input supports to dimension $d$.

In the modular construction, each gate resource involves at most
six modes, independent of $m$, excluding ancillary modes used in
its preparation. The gate modules are repeated with the same
optical primitives and individually heralded. For supported input
dimensions $r_{g,j}$ of module $g$, the joint heralding probability is
$\prod_g[(\prod_j\gamma_{g,j})/(\prod_j r_{g,j})^2]$.
A conservative implementation uses $r_{g,j}=d$ for every module
input. Its ceiling is $d^{-14m-2}$ (Appendix~\ref{app:optical-calculations}).
This bound describes one choice of supports, not an optimized
rate. The modular construction removes the need for progressively
higher-arity gate resources but does not remove the probability
cost of successive heralds. In an implementation using enlarged
Fock supports to accommodate photon redistribution, the passive
interferometers can instead be applied directly, avoiding their
heralding cost. The stated modular ceiling refers only to the
uniform local-cutoff construction.

\begin{proposition}[Consistency of the heralded optical realization]
\label{prop:optical-convergence}
For every fixed $m\geq2$ and $\Delta>0$, the successful encoding,
recovery and individual-signal channels of both the direct and
modular lossless constructions converge in diamond norm, as
$d\to\infty$, to the corresponding finite-energy channels of
Sec.~\ref{sec:gkp-realization}.
\end{proposition}
\begin{proof}---
For each target gate of arity $k$, write $Q=Q_d^{\otimes k}$ and $T_d=QGQ$. For $|x\rangle\in\operatorname{ran}Q$,
polar decomposition gives
\begin{align*}
 \|(G_d-T_d)|x\rangle\|^2
 &=\langle x|(Q-|T_d|)^2|x\rangle\\
 &\leq\langle x|(Q-T_d^\dagger T_d)|x\rangle\\
 &=\|(I-Q)G|x\rangle\|^2.
\end{align*}
Since $Q\to I$ strongly, extending $G_d$ by the identity on the
complement gives strong convergence to $G$. At fixed $m$, a
finite product of these uniformly bounded approximants converges
strongly to the corresponding module product. Together with
$W_{\Delta,d}\to W_\Delta$ and convergence of the resource states,
this gives norm convergence of the composed encoding and decoding
isometries on the finite-dimensional logical input. Partial traces
contract trace distance, and the diamond distance of channels induced
by two isometries is bounded by twice their operator-norm distance.
The claimed channel convergence follows.
\end{proof}

\subsection{Finite-cutoff performance}
\label{subsec:optical-finite-cutoff}
Convergence in Proposition~\ref{prop:optical-convergence} does not
specify the cutoff needed for a given recovery fidelity.
Define the code retention matrix
$M_d^{\rm cut}=W_\Delta^\dagger Q_dW_\Delta$.
For a pure logical input, every successful recovered state is
supported on $Q_d$, so its overlap with the untruncated target
$W_\Delta|\psi\rangle$ cannot exceed
$\langle\psi|M_d^{\rm cut}|\psi\rangle$. Hence
\begin{equation}
 f_i^{\rm succ}\leq\lambda_{\min}(M_d^{\rm cut}).
 \label{eq:optical-cutoff-fidelity-ceiling}
\end{equation}
This necessary cutoff test requires only a $2\times2$ matrix and
does not involve the gate synthesis.

For illustration, at $m=2$, $\Delta=0.30$ and $d=16$,
we evaluate the direct polar-factor encoder and decoder, rather than
projecting the channels of Sec.~\ref{sec:gkp-realization}.
For both recovery locations, symmetry gives the same performance:
\begin{align}
 \lambda_{\min}(M_d^{\rm cut})&\simeq 0.93072,\nonumber\\
 f_i^{\rm succ}&\simeq 0.77437,\nonumber\\
 0.2604\lesssim\epsilon_i^{\rm succ}&\lesssim 0.2610.
 \label{eq:optical-example-performance}
\end{align}
The concealment interval uses
Eq.~\eqref{eq:analytical-concealment-interval} with the untruncated
benchmark $P_\Delta/2$. The corresponding success ceiling
is $3.815\times10^{-6}$, conditional on resource availability.
The calculation is detailed in
Appendix~\ref{app:optical-finite-cutoff}. This example demonstrates
finite-cutoff performance of the direct circuit, not of the
modular circuit, and not high-fidelity or high-rate operation.

\subsection{Operational certification including failed events}
\label{subsec:optical-certification}
The conditional channels do not describe deterministic recovery.
For each input trial, let $p_{\rm E}$ and $p_{{\rm D},i}$ denote
the encoder and decoder success probabilities. Failed encodings
are aborted before distribution and failed decodings are assigned
orthogonal erasure flags. The successful output has input-independent
weight $p_{\rm E}p_{{\rm D},i}$. With the physical target embedded
in the success sector,
\begin{equation}
 f_i^{\rm attempt}=p_{\rm E}p_{{\rm D},i}f_i^{\rm succ},
 \label{eq:optical-unconditional-recovery}
\end{equation}
where $f_i^{\rm succ}$ is evaluated against $W_\Delta$, without
code-space postselection. The attempted physical recovery error is
$1-\min_i f_i^{\rm attempt}$; a logical decoder assigning a
qubit state to failure would instead define a different channel.

Before decoding, the flagged signal channel is
$p_{\rm E}\mathcal S_{i,d}^{\rm succ}\oplus
(1-p_{\rm E})\mathcal C_{\rm er}$, where $\mathcal C_{\rm er}$
outputs a fixed erasure state. With $\tau_i=P_\Delta/2$,
comparison to the erasure-matched replacement
$p_{\rm E}\tau_i\oplus(1-p_{\rm E})|\mathrm{er}\rangle\langle\mathrm{er}|$
gives concealment error $p_{\rm E}\epsilon_i^{\rm succ}$.
Relative to the replacement supported only on success, the error
lies in $[1-p_{\rm E},1-p_{\rm E}+p_{\rm E}\epsilon_i^{\rm succ}]$.
These relations assume that the receiver has access only to the
signal and its binary encoder flag; additional accessible detector
records must be included in the concealment channel.

The four embedded logical probes $|0\rangle$, $|1\rangle$,
$|+\rangle$ and $(|0\rangle+i|1\rangle)/\sqrt2$ suffice for
process tomography and can be prepared by finite-Fock synthesis.
Balanced homodyne tomography~\cite{LvovskyRaymer2009} of the
recovered output and each
pre-decoding signal reconstructs the physical Choi operators
$J_{\mathcal T_{i,d}^{\rm succ}}$ and
$J_{\mathcal S_{i,d}^{\rm succ}}$. Compression into the target
code and subtraction of the replacement benchmark then give the
operators in Eqs.~\eqref{eq:compressed-recovery-choi}
and~\eqref{eq:concealment-choi-difference}, respectively.
Heralding frequencies must also be measured for each probe.
If the accepted-map effect is not proportional to the identity,
the unnormalized accepted maps and failure outcomes must be
reconstructed as a flagged instrument.

For finite-data certification, write $d_{\rm tom}$ for the
tomography cutoff, independently of the gate cutoff $d$.
For a normalized physical Choi state $J$ and
$P_{\rm tom}=I_R\otimes Q_{d_{\rm tom}}$, an independently
certified upper bound $\bar n_J$ on the full mean photon number
gives
\begin{align}
 q_{\rm tom}&=\operatorname{Tr}[(I-P_{\rm tom})J]
 \leq\bar n_J/d_{\rm tom},\nonumber\\
 \|J-P_{\rm tom}JP_{\rm tom}\|_1&\leq2\sqrt{q_{\rm tom}}.
 \label{eq:optical-tomography-tail}
\end{align}
The energy bound cannot be inferred solely from the truncated
reconstruction. Together with statistical and detector errors,
this bound permits the use of
Corollary~\ref{cor:approximate-cloning-certification};
the relevant tail estimates follow from Eq.~\eqref{eq:app-choi-tail}.
The optical construction thus separates the operational errors of
approximate encrypted cloning from the probability of realizing
the required physical gates.

\subsection{Optical gate teleportation and success probability}
\label{app:optical-calculations}
In Eq.~\eqref{eq:optical-gate-resource}, the input basis
$|\mathbf b_{\mathbf t}\rangle$ is orthonormal and $G_d$ is unitary,
so the resource is normalized. For
$|\psi\rangle=\sum_{\mathbf s}c_{\mathbf s}|\mathbf b_{\mathbf s}\rangle$,
contracting the $k$ Bell bras gives
\begin{align}
 &(\otimes_j\langle\beta_j|)(|\psi\rangle\otimes|\mathcal G_d\rangle)\nonumber\\
 &=D^{-1}\sum_{\mathbf s,\mathbf t}c_{\mathbf s}
 \delta_{\mathbf s,\mathbf t}G_d|\mathbf b_{\mathbf t}\rangle
 =D^{-1}G_d|\psi\rangle.
\end{align}
The coefficients may themselves be vectors on an untouched reference,
so the identity holds for entangled inputs. If an optical preparation
branch with ancilla input $|a\rangle$ and detection output $|b\rangle$
satisfies $(I\otimes\langle b|)U|a\rangle=\sqrt\gamma|\beta\rangle$
(with the remaining output the prepared state), the reversed branch
$\langle a|U^\dagger(I\otimes|b\rangle)$ is its adjoint,
$\sqrt\gamma\langle\beta|$. For fixed normalized ancillas and a fixed
accepted detection pattern this gives the rank-one effect
$\gamma|\beta\rangle\langle\beta|$. Hence
$K_{G,d}^\dagger K_{G,d}=(\prod_j\gamma_j)I/D^2$ on the supported
input, proving Eq.~\eqref{eq:optical-gate-teleportation}.
For the direct lossless construction, $D_{\rm E}=2^{m+1}$ and
$D_{{\rm D},i}=d\,2^m$. Hence
\begin{equation}
 p_{\rm E}p_{{\rm D},i}=
 \frac{\prod_{j=1}^{m+1}\gamma_{{\rm E},j}\gamma_{{\rm D},i,j}}
 {2^{4m+2}d^2}.
 \label{eq:app-optical-exact-rate}
\end{equation}
For the modular circuit, the encoder comprises $2m$ two-mode
beam-splitter targets and two one-mode targets; the decoder comprises
one two-mode and $m-1$ three-mode targets. The sum of the arities
is $4m+2+2+3(m-1)=7m+1$. Using full local input support
$r_{g,j}=d$ and multiplying the conditional probabilities yields
\begin{equation}
 p_{\rm E}p_{{\rm D},i}=d^{-2(7m+1)}
 \prod_{g,j}\gamma_{g,j}.
 \label{eq:app-optical-modular-rate}
\end{equation}
Reduced supports may improve this conservative choice. Both
expressions exclude prior resource preparation and assume ideal
mode routing; they are not predictions of experimental count rates.

\subsection{Finite-Fock approximation of the physical gates}
For a target gate of arity $k$, let $Q=Q_d^{\otimes k}$, $T_d=QGQ$ on $\operatorname{ran}Q$ and
$T_d=G_d|T_d|$ with a unitary extension of the polar factor.
Since $0\preceq|T_d|\preceq Q$,
$(Q-|T_d|)^2\preceq Q-|T_d|^2$. For $x\in\operatorname{ran}Q$,
\begin{align}
 \|(G_d-T_d)x\|^2&\leq\|(I-Q)Gx\|^2,\nonumber\\
 \|(G_d-G)x\|^2&\leq2\|(I-Q)Gx\|^2.
 \label{eq:app-polar-error}
\end{align}
The second line uses orthogonality of the in-cutoff and out-of-cutoff
errors. Extending $G_d$ by identity outside $Q$, for arbitrary $x$,
$\|(G_d-G)x\|\leq\sqrt2\|(I-Q)GQx\|+2\|(I-Q)x\|\to0$.
Similarly $W_{\Delta,d}\to W_\Delta$ in operator norm because its
logical domain is finite-dimensional, and the normalized projected
pair resource converges in norm. For the modular route,
if $G_{\ell,d}\to G_\ell$ strongly, then
\begin{align}
 &\|(G_{\ell,d}\cdots G_{1,d}-G_\ell\cdots G_1)x\|
 \nonumber\\
 &\quad\leq\sum_{h=1}^{\ell}
 \|(G_{h,d}-G_h)G_{h-1}\cdots G_1x\|.
 \label{eq:app-optical-module-telescope}
\end{align}
For each fixed $m$ the finite sum tends to zero. The composed optical encoding and
recovery isometries therefore converge in norm on the logical domain
by telescoping their differences. If $V,V'$ are such isometries into a
common space then, for any pure reference--input state, the trace norm
of the difference of their output projectors is at most $2\|V-V'\|$.
Taking the supremum and tracing unused modes yields the diamond-norm
convergence in Proposition~\ref{prop:optical-convergence}. This is at
fixed $m$ and $\Delta>0$; it asserts neither uniformity in $m$,
nor a cutoff-independent success probability, nor convergence of
a deterministic optical channel.

\subsection{Failed heralds and channel reconstruction}
Write $p=p_{\rm E}p_{{\rm D},i}$ and include orthogonal success and
failure flags. The attempted recovered map is
$p\mathcal T_{i,d}^{\mathrm{succ}}\oplus(1-p)\mathcal F_i$ for a
normalized failure channel $\mathcal F_i$; the recovery target has
support only on success. Thus $F_i^{\mathrm{attempt}}(\Psi)=pF_i^{\mathrm{succ}}(\Psi)$
for every input, proving Eq.~\eqref{eq:optical-unconditional-recovery}
when $p$ is input independent. For concealment, the encoder erasure
flag is independent of the input. Matching the erasure weight in the
replacement channel cancels the failure block exactly, so the half
diamond distance is $p_{\rm E}\epsilon_i^{\mathrm{succ}}$. Comparing
instead with a success-only replacement gives a lower bound $1-p_{\rm E}$
from flag discrimination and an upper bound
$1-p_{\rm E}+p_{\rm E}\epsilon_i^{\mathrm{succ}}$ by the triangle inequality.

The four input states $\rho_0=|0\rangle\langle0|$, $\rho_1=|1\rangle\langle1|$,
$\rho_+=|+\rangle\langle+|$, $\rho_{+i}=|+i\rangle\langle+i|$
span the Hermitian logical operator space. If $M_s=\mathcal M(\rho_s)$,
then linearity gives
\begin{align}
 \mathcal M(|0\rangle\langle1|)&=M_+-\tfrac12(M_0+M_1)\nonumber\\
 &\quad+i[M_{+i}-\tfrac12(M_0+M_1)],\nonumber\\
 J_{\mathcal M}&=\tfrac12\sum_{j,k=0}^1|j\rangle\langle k|
 \otimes\mathcal M(|j\rangle\langle k|).
 \label{eq:app-optical-tomography}
\end{align}
The other off-diagonal block is the adjoint. For a heralded accepted
map the $M_s$ must be weighted by their measured success probabilities.
In particular, its success effect is $E=\mathcal M^\dagger(I)$ and
$\operatorname{Tr}\mathcal M(\rho)=\operatorname{Tr}(E\rho)$. The four
probabilities determine $E$; a constant probability is equivalent to
$E=pI_L$. If that condition fails, one must reconstruct the full
flagged instrument and optimize the attempted-run channel, rather
than normalizing the accepted outputs as a single CPTP map.

\subsection{Finite-cutoff operating point}
\label{app:optical-finite-cutoff}
The quantities in Eq.~\eqref{eq:optical-example-performance}
are evaluated for the lossless $m=2$ protocol using the
polar-factor gates defined in Appendix~\ref{subsec:optical-gate-resources}.
The Fock coefficients of the normalized grid states are obtained
from
\begin{equation}
 \langle n|g_{\mu,\Delta}\rangle
 =e^{-n\Delta^2}\sum_{s\in\mathbb Z}
 \varphi_n(r_{s,\mu}),
 \label{eq:app-optical-grid-fock}
\end{equation}
where $\varphi_n(q)=\langle q|n\rangle$ is the real normalized
harmonic-oscillator wave function. Its three-term recurrence
is used before applying the normalization and Gram
orthonormalization of Sec.~\ref{sec:gkp-realization}.
The truncated pair is obtained by projecting and normalizing
Eq.~\eqref{eq:gkp-actual-pair}, not by substituting a maximally
entangled pair in the truncated code.

To compress the physical displacements, set
$x=k\sqrt\pi$, $z=l\sqrt\pi$ and
$\alpha=(x+iz)/\sqrt2$. The Weyl relation gives
$D_{(k,l)}=e^{-ixz/2}e^{\alpha a^\dagger-\alpha^*a}$.
For $0\leq m,n<d$ and $m\geq n$,
\begin{align}
 \langle m|D_{(k,l)}|n\rangle
 &=e^{-ixz/2- |\alpha|^2/2}
 \sqrt{\frac{n!}{m!}}\alpha^{m-n}
 L_n^{(m-n)}(|\alpha|^2).
 \label{eq:app-optical-fock-displacement}
\end{align}
For $m<n$, replace $n!/m!$, $\alpha^{m-n}$ and
$L_n^{(m-n)}$ by $m!/n!$, $(-\alpha^*)^{n-m}$ and
$L_m^{(n-m)}$, respectively. Here $L_n^{(a)}$ are
associated Laguerre polynomials. These elements compress
the full Weyl displacements; exponentiating truncated quadratures
would implement different gates.
Using Eq.~\eqref{eq:gkp-encoder-expansion}, we form
\begin{equation}
 T_{\rm E,d}=\sum_{k,l}a_{kl}
 (Q_dD_{(k,l)}Q_d)^{\otimes3}.
\end{equation}
For the decoder, write
$|b_{\nu,d}\rangle=(Q_d\otimes Q_d)|\Phi_{\nu,\Delta}\rangle$.
Its compressed matrix is
\begin{align}
 T_{{\rm D},i,d}
 &=I_{d^3}+\sum_{\nu=0}^3
 |b_{\nu,d}\rangle\langle b_{\nu,d}|\nonumber\\
 &\qquad\otimes
 (\chi_\nu^*Q_d C_\nu Q_d-I_d).
 \label{eq:app-optical-decoder-compression}
\end{align}
The compressed Bell vectors need not be orthonormal.
Their span lies in
$\operatorname{ran}(W_{\Delta,d}\otimes W_{\Delta,d})$;
thus the decoder polar factor can be computed on a
$4d$-dimensional block and extended by identity on its
orthogonal complement. The encoder and decoder polar factors
are computed by singular-value decomposition. This accounts
for the full complementary sector of the physical decoder.

Applying these gates to the reference--input Bell state and
the two projected resource pairs gives the normalized physical
recovery and signal Choi states by partial trace.
For recovery, compression by the original $W_\Delta$
gives Eq.~\eqref{eq:compressed-recovery-choi}.
The quadratic minimum in Eq.~\eqref{eq:exact-recovery-bloch-minimum}
is evaluated over the entire Bloch ball.
For concealment, the support of the Choi difference is contained
in $R\otimes[\operatorname{ran}Q_d+\operatorname{ran}W_\Delta]$.
The out-of-cutoff target components can therefore be represented
exactly by at most two additional orthonormal directions.
This retains the untruncated benchmark when evaluating the
trace- and operator-norm bounds in
Eq.~\eqref{eq:analytical-concealment-interval}.

At $\Delta=0.30$ and $d=16$, the calculation gives
$\lambda_{\min}(M_d^{\rm cut})=0.930720$,
$f_i^{\rm succ}=0.774370$ and the concealment bounds
$0.260497$ and $0.260924$ (rounded).
The minimizing Bloch vector is approximately
$(0.07375,-0.00273,0.07834)$.
Using displacement-series cutoffs $K=7$ and $K=8$ changes the
reported quantities by less than $10^{-10}$.
Increasing the reference grid-state expansion from 320 to 480
Fock levels and the lattice range from $|s|\leq20$ to
$|s|\leq24$ leaves the retained code coefficients unchanged
to displayed precision; the norm of the additional Fock
components is $5.8\times10^{-13}$ or less.
Both physical Choi traces agree with unity to numerical precision.
These are numerical convergence checks, rather than a
statistical or rigorous experimental error certificate.

\subsection{Experimental limitations and network prospects}
\label{subsec:optical-outlook}
The present construction establishes optical implementability in
principle, not a practical transmission rate. General finite-Fock
state synthesis is probabilistic~\cite{FiurasekMassarCerf2003};
large photon-number support, imperfect sources, PNR efficiency,
mode mismatch, switching and storage losses further reduce the
usable rate. Optical approaches based on photon catalysis,
state breeding and conditional measurements
provide complementary strategies for grid-state
preparation~\cite{eaton2019catalysis,pizzimenti2024gkp,
erkilic2026resources}. Hybrid GKP entanglement
and finite-energy Bell resources offer further
possibilities for resource engineering~\cite{kiryu2026hybrid,
erkilic2026bell}. Even ideal projection efficiencies leave the
single-outcome ceilings above. Off-line multiplexing and buffering
can improve resource availability, but cannot by themselves remove
the Bell-projection penalty on an unknown input.
Accepting additional correctable outcomes requires a separate
analysis of the physical gates, including their leakage sectors.
Integrated GKP sources and multiplexed photonic architectures
\cite{Larsen2025,Bourassa2021} suggest routes to lower resource
overheads, without establishing such an improvement for these gates.

For long-distance operation, the loss analysis of
Sec.~\ref{sec:gkp-realization} identifies an additional constraint:
increasing grid-state energy alone need not improve recovery
after attenuation. GKP repeater proposals use loss compensation,
syndrome-based displacement correction, concatenated coding and
analog-assisted multiplexing to address this problem
\cite{Fukui2021,Rozpedek2021,Rozpedek2023}. Complementary approaches include GKP loss
correction~\cite{hastrup2023loss} and passive
environment-assisted quantum
communication~\cite{passive2025gkp}.
These communication schemes protect transmitted quantum information;
they do not implement encrypted cloning. Their primitives could
instead be used to protect the distributed signal and key modes
of our architecture. A network realization would require the
resulting transmission and heralding maps to be included in the
recovery and concealment criteria of Sec.~\ref{sec:approximate-framework},
with accessible herald and syndrome records included in the
unauthorized output. Improved source quality, low-loss routing,
more efficient non-Gaussian gates and repeater-assisted links
therefore provide a plausible route towards long-distance bosonic
encrypted cloning. Establishing an end-to-end rate, distance and
security certificate remains open; neither the lossless convergence
result nor the illustrative operating point establishes these.

\bibliography{ref}
\end{document}